\documentclass[
superscriptaddress,
preprint,
 amsmath,amssymb,
 aps,
prb,
]{revtex4-2}

\usepackage{graphicx}
\usepackage{dcolumn}
\usepackage{bm}

\begin{document}

\title{Photoluminescence Spectroscopy and Emission Channelling Investigations into Lead-Related Quantum Emitters in Diamond}

\author{Kirill Danilov}
\author{Brecht Biesmans}
\affiliation{KU Leuven, Quantum Solid-State Physics, Celestijnenlaan 200D, 3001 Leuven, Belgium}

\author{Afonso Lamelas}
\affiliation{CICECO- Instituto de Materiais de Aveiro, Universidade de Aveiro, 3810-193 Aveiro, Portugal}

\author{Aleksandr Seliverstov}
\affiliation{KU Leuven, Quantum Solid-State Physics, Celestijnenlaan 200D, 3001 Leuven, Belgium}

\author{\^Angelo Costa}
\affiliation{Centro de Ciências e Tecnologias Nucleares, Departamento de Engenharia e Ciências Nucleares, Instituto Superior Técnico, Universidade de Lisboa, Estrada Nacional 10, 2695-066 Bobadela, Portugal}

\author{Shandirai Malven Tunhuma}
\affiliation{KU Leuven, Quantum Solid-State Physics, Celestijnenlaan 200D, 3001 Leuven, Belgium}

\author{Vítor Amaral}
\affiliation{CICECO- Instituto de Materiais de Aveiro, Universidade de Aveiro, 3810-193 Aveiro, Portugal}

\author{André Vantomme}
\affiliation{KU Leuven, Quantum Solid-State Physics, Celestijnenlaan 200D, 3001 Leuven, Belgium}

\author{Jo\~ao Guilherme Correia}
\affiliation{Centro de Ciências e Tecnologias Nucleares, Departamento de Engenharia e Ciências Nucleares, Instituto Superior Técnico, Universidade de Lisboa, Estrada Nacional 10, 2695-066 Bobadela, Portugal}

\author{Ulrich Wahl}
\affiliation{Centro de Ciências e Tecnologias Nucleares, Departamento de Engenharia e Ciências Nucleares, Instituto Superior Técnico, Universidade de Lisboa, Estrada Nacional 10, 2695-066 Bobadela, Portugal}

\author{Lino M.C. Pereira}
\affiliation{KU Leuven, Quantum Solid-State Physics, Celestijnenlaan 200D, 3001 Leuven, Belgium}

\author{the ISOLDE Collaboration}

\date{\today}

\begin{abstract}
The Pb-vacancy (Pb\textit{V}) defect in diamond shows promise for quantum photonic systems, but its investigation is impeded by a lack of element-specific techniques. Following implantation of stable and radioactive Pb isotopes at ISOLDE, CERN, $\beta^-$ emission channelling demonstrates the formation of the split-vacancy configuration immediately upon implantation, while photoluminescence spectroscopy enables the categorisation of the Pb:diamond fluorescence spectrum. In addition to the characteristic line of the Pb\textit{V}$^{-}$ colour centre at 552.4~nm, a new line at $574.7$~nm becomes prominent after annealing at 1100~$^\circ$C. Radiotracer photoluminescence spectroscopy provides strong evidence for a Pb-related origin of this line and against its assignment to irradiation-induced N\textit{V}$^0$ centres. The energy and annealing behaviour of this line, together with the emission channelling results, support its tentative assignment to the neutral Pb\textit{V}$^0$ centre, which may exhibit longer spin coherence times than Pb\textit{V}$^-$.
\end{abstract}

\maketitle
\newpage
\section{Introduction}
\label{sec:10}
Over the last two decades, considerable progress has been made in the use of quantum emitters in solid-state materials as qubits for quantum computing and quantum information processing. Research into colour centres in optical crystals for use in quantum magnetometry, precision spectroscopy, quantum optical relays and quantum memories has expanded considerably with the discovery and characterisation of new point defects in wide-band-gap semiconductors and insulators such as hBN, Y$_2$SiO$_5$, CaF$_2$ and diamond~\cite{GottschollBV2021,RamachandranVutha2023YSO,Aoki2015,Schroder2016,Ruf2021,Majumder2026}. As qubit--photon interfaces, these point defects may offer advantages over other systems, such as ultracold atoms and superconducting resonators, in terms of the scalability of their fabrication and the robustness they inherit from their host crystals. In particular, the negatively charged nitrogen-vacancy (N\textit{V}$^-$) colour centre in diamond is already a leading candidate for numerous applications owing to its efficient optical spin polarisation and remarkably long spin coherence times at room temperature~\cite{Doherty2013}.

Although the N\textit{V}$^-$ centre is currently the most widely recognised quantum emitter in diamond, its low Debye-Waller factor ($<4 \%$) and broad emission linewidth have prompted searches for alternative point defects. Among these, the group-IV vacancy centres (Si\textit{V}, Ge\textit{V}, Sn\textit{V} and Pb\textit{V}) have been extensively investigated for applications in quantum nanophotonics owing to their high Debye-Waller factors and narrow emission linewidths~\cite{bradac2019quantum}. The split-vacancy configuration of these centres has $D_\text{3d}$ symmetry. The resulting inversion symmetry suppresses linear Stark shifts of the optical transitions. In comparison to N\textit{V}$^-$, a major limitation of the negatively charged group-IV colour centres is that long spin coherence times generally require cryogenic temperatures, owing to phonon-induced transitions between the orbital branches of the ground state~\cite{Pingault2017,Englund2024}. For the negatively charged silicon-vacancy centre (Si\textit{V}$^-$), for example, a spin relaxation time of only $T_1 = 350$~ns was measured at 3.5~K~\cite{Pingault2017}. Two factors may favour longer spin coherence times for group-IV colour centres. For the negatively charged centres, the zero-field splitting (ZFS) of the ground state due to spin-orbit coupling is larger for the heavier impurities Sn and Pb. Recently, a spin relaxation time of $T_1 = 12$~ms was measured for Pb\textit{V}$^{-}$ at 7.5~K~\cite{Iwasaki_chen2026}. In the neutral charge state, on the other hand, the ground state is expected to be an orbital singlet with spin $S = 1$~\cite{Gali2019}. In fact, for the neutral silicon-vacancy centre (Si\textit{V}$^0$), a spin relaxation time of $T_1 \simeq 25$~s has been reported at 15~K~\cite{Green2017}. These results have prompted further efforts to identify the neutral tin- and lead-vacancy centres (Sn\textit{V}$^0$ and Pb\textit{V}$^0$) in diamond and to investigate whether similarly long spin relaxation and coherence times can be obtained for these heavier group-IV impurities.

In recent literature, the characteristic zero-phonon line (ZPL) at 552 nm of the Pb\textit{V}$^-$ colour centre has been reported from photoluminescence spectroscopy (PL) after Pb ion implantation in diamond and annealing at 1200~$^\circ$C, with total yields for these centres estimated to be approximately 2$\%$, the lowest out of the group-IV defects \cite{Tchernij2018}. In Pb\textit{V}$^-$, spin-orbit coupling splits the orbitally degenerate ground ($^2E_g$) and excited ($^2E_u$) states into two Kramers doublets each. Ab initio density functional theory (DFT) calculations predict splittings of 4385~GHz and 6920~GHz, respectively~\cite{Gali2018}. This gives rise to four optical transitions (A, B, C and D), of which C and D have been unambiguously identified experimentally~\cite{Tchernij2021}. Based on the intensity of emissions into the ZPLs for these transitions and the intensity of emissions into the phonon sideband (PSB), the Debye-Waller factor of Pb\textit{V}$^-$ has been experimentally estimated to $30\%$ at room temperature~\cite{Wang2024}. This has served as indirect evidence that Pb\textit{V} retains the split-vacancy configuration of the lower-mass group-IV defects. Multiple predictions exist for the ZPL of the neutral Pb\textit{V}$^0$ defect in the regime 500-580~nm~\cite{Gali2019,Ciccarino2020,Qiu2026}, but it has not been directly reported as an observable in photoluminescence spectroscopy studies~\cite{Trusheim2019,bradac2019quantum}. Although not observed directly, the Pb\textit{V}$^0$ defect has been proposed as an intermediary dark state in laser-driven charge manipulation experiments on Pb\textit{V}$^-$~\cite{Iwasaki2025}.

However, literature on the Pb\textit{V} defect is limited both in detail and in scope, due in some part to the conventional nature of the utilised experimental methodologies and sample preparation processes. Firstly, as investigations into the Pb\textit{V} colour centre have been limited to optical spectroscopy, the structural formation of the split-vacancy configuration of Pb\textit{V} has not been verified independently of optical probing. The necessity of activation via annealing prior to optical probing of colour centres encourages the implementation of non-optical techniques to study the structural formation of impurity defects in the as-implanted state. Secondly, the optical activation of Pb\textit{V}$^-$ colour centres created through ion implantation has not been established for annealing temperatures below 900~$^\circ$C. Furthermore, much of the available annealing study data on the centre utilised samples with PbO$_2$$^-$ ion implantation \cite{Tchernij2018,Tchernij2021}, which introduced oxygen impurity-related peaks in the spectrum as well as potentially affecting the charge state preference of the defect. Lastly, due to the non-element specific nature of conventional optical probing, previously reported research has been unable to distinguish several of the spectral features in their results as being associated to lead-related quantum emitters. Fluorescent lines at $\sim$538-541~nm have only been tentatively attributed to Pb\textit{V}$^-$, and a second, highly distinct ZPL observed at $\sim$575~nm had been ambiguously attributed to neutral N\textit{V}$^0$ centres, purportedly generated by the recombination of native nitrogen impurities with ballistic vacancy defects following implantation and annealing~\cite{Tchernij2018,Tchernij2021,bradac2019quantum}. In order to overcome the challenge of discerning the origin of fluorescent lines observed in these spectra, element-specific techniques utilising radioactive ion implantation are useful to disentangle the lead-related emitters from possible ballistic defects and other sources of spectral contamination.

This work reports on an effort to complete the picture of the Pb\textit{V} point defect in terms of structural formation and optical activation, as well as a proposed assignment of the distinct $\sim$575~nm ZPL as being a potential Pb\textit{V}$^0$ candidate. First, previous emission channelling (EC) studies of group-IV point defects in diamond~\cite{wahl2024structural,wahl2020PRL} were extended to Pb. The EC measurements show that the Pb\textit{V} split-vacancy configuration, with Pb on a bond-centred site, forms immediately upon implantation and is retained upon annealing at 1100~$^\circ$C. Secondly, the comprehensive annealing and PL study shows that Pb\textit{V}$^-$ becomes optically active after annealing at 600~$^\circ$C and the Pb\textit{V}$^0$ candidate after annealing at $\sim$1100~$^\circ$C. Finally, utilising the recently developed technique of radiotracer photoluminescence spectroscopy (rPL)~\cite{biesmans2026}, fluorescence line measurements of diamond implanted with radioactive $^{209}$Pb ($t_{1/2} = 3.235\pm0.005 \text{~h}$ \cite{Kondev_2021}) allow the Pb\textit{V}$^0$ candidate to be classified as a lead-related quantum emitter, rather than the signature of ballistically generated N\textit{V}$^0$ defects as previously believed.

\section{Methods}
\label{sec:20}
The results obtained in this work required a combination of both traditional and novel approaches toward the determination of the structural formation yields of Pb\textit{V} point defects, alterations of Pb\textit{V} spectra as a result of high vacuum thermal annealing, and element-specific origin of observed fluorescence lines. A total of seven single-crystal diamond samples were used for this work: three optical grade samples LG1, LG2, LG3 (nitrogen concentration [N]$\leq$ 1 ppm) and four electronic grade samples HG1, HG2, HG3 and HG4 ([N]$\leq$ 5 ppb).

\subsection{Implantation and Annealing Parameters}
\label{sec:s22}
\begin{table}
\caption{\label{table:20} Parameters for single-crystal diamond samples with stable $^{208}$Pb, $^{207}$Pb, and radioactive $^{209}$Pb. Optical grade samples used for EC are listed first, followed by electronic grade samples used for PL and rPL. Pb ion beam implantation energy was either 50~keV or 30~keV depending on sample.\\}
\begin{ruledtabular}
\begin{tabular}{ccrrrrc}
 Sample & Sample \# & Size (mm$^3$) & $\Phi$ (ions cm$^{-2}$) & T$_\text{I}$ ($^\circ$C) & Energy (keV) & Isotope \\
 \hline
LG1 & \#530 & $3\times3\times0.25$ & 7 - 8$\times10^{11}$  & Varied & 50 & $^{209}$Pb \\
LG2 & \#581 & $3\times3\times0.25$ & 1.3$\times10^{13}$ & Varied & 30 & $^{209}$Pb \\
LG3 & \#586 & $3\times3\times0.25$ & 5$\times10^{12}$ & 30 & 30 & $^{209}$Pb \\
 \hline
 HG1 & \#537 & $2\times2\times0.5$ & 5$\times10^{12}$ & 30 & 50 &  $^{208}$Pb\\
 HG2 & \#539 & $4.7\times4.7\times0.5$ & Multiple\footnote{Sample HG2 was implanted with a total of 15 spots, with implantation conditions listed in Table~\ref{table:21}.} & Varied & 50 &  $^{208/207}$Pb\\
 HG3 & \#588 & $2\times2\times0.5$ & 5$\times10^{12}$ & 30 & 30 &  $^{209}$Pb\\
   HG4 & \#591 & $2\times2\times0.5$ & 5$\times10^{12}$ & 30 & 30 &  $^{209}$Pb\\

\end{tabular}
\end{ruledtabular}
\end{table}

Implantation parameters for all samples are listed in Table~\ref{table:20}. Optical grade samples LG1 and LG2 were implanted with radioactive $^{209}$Pb for EC studies in-situ on the on-line emission channelling setup. On sample LG1, room temperature implantation at 30~$^\circ$C with a fluence of 8$\times10^{11}$~ions~cm$^{-2}$ was performed on one implantation spot. Implantations at 600~$^\circ$C with a fluence of 4$\times10^{11}$~ions~cm$^{-2}$ and 900~$^\circ$C with a fluence of 3$\times10^{11}$~ions~cm$^{-2}$ for a total overall fluence of 7$\times10^{11}$~ions~cm$^{-2}$ was performed on a second LG1 implantation spot. In contrast, sample LG2 was implanted at 30~$^\circ$C with a fluence of 7.1$\times10^{12}$~ions~cm$^{-2}$ and later 800~$^\circ$C with a fluence of 5.9$\times10^{12}$~ions~cm$^{-2}$ for a higher overall total of 1.3$\times10^{13}$~ions~cm$^{-2}$ on a single beam spot. Annealing temperatures preceding EC measurements on these samples were varied up to the maximum of 900~$^\circ$C with annealing durations $t_\text{A}=$ 10~min. These samples were kept under 3$\times10^{-6}$~mbar pressure throughout the EC experiments. Optical grade sample LG3 was implanted separately and annealed in a quartz tube furnace at a temperature of 1100~$^\circ$C and pressure of 2$\times10^{-6}$~mbar for $t_\text{A}=20$~min.

Electronic grade sample HG1 was implanted with $^{208}$Pb, then annealed in a quartz tube furnace at a temperature of 1100~$^\circ$C and pressure of $\sim$10$^{-6}$~mbar for $t_{\text{A}}= 1$~h. The PL confirmation of the presence of Pb\textit{V}$^{-}$ signal and first observation of the Pb\textit{V}$^0$ candidate on sample HG1 is shown in Supplemental Materials Fig.~\ref{fig:s22_1}, complete with a limited-resolution depth scan diagnostic. Electronic grade sample HG2 was implanted with twelve $^{208}$Pb spots and three $^{207}$Pb spots at varied implantation temperatures and fluences. High temperature implantations at 800~$^\circ$C were performed first, followed by the 600~$^\circ$C implantations and near-room temperature implantations were performed during the subsequent cool-down phase. Sample HG2 was used for the PL annealing study, for which it was re-annealed at high vacuum (pressure $\sim$10$^{-7}$~mbar) for $t_\text{A}=10$~min durations at temperatures of 600~$^\circ$C, 900~$^\circ$C and for $t_\text{A}=15$~min at 1100~$^\circ$C. The full implantation parameters of all spots on sample HG2 are listed in Table~\ref{table:21}. The diameter of the implantation spot size was determined either by a collimator or nozzle in the implantation setup. All optical grade samples were implanted with 1-mm diameter beam spots, samples HG3 and HG4 were implanted with 2-mm diameter beam spots, sample HG2 was implanted with 0.4-mm diameter beam spots and sample HG1 was homogenously sweep-implanted across the entire surface. The three optical grade samples and sample HG2 were implanted at a 17$^\circ$ angle to the $\langle100\rangle$ crystal axis, the rest were implanted at a 10$^\circ$ angle to the $\langle100\rangle$ crystal axis..

\begin{table}[h]
\caption{\label{table:21} Lead implantation conditions by varied implantation temperature $\text{T}_\text{I}$, ion implantation fluence $\Phi$ and isotope mass of all spots on sample HG2.\\}
\begin{ruledtabular}
\begin{tabular}{crrc}
 Spot & $\text{T}_\text{I}$ ($^\circ$C) & $\Phi$\footnote{Values of $\Phi$ are approximate based on measured ion current rates and implantation duration.} (ions cm$^{-2}$)& Isotope Mass \\
\hline
1 & 800 & $8.3\times10^{11}$ & 208 \\
2 & 800 & $1\times10^{11}$ & 208 \\
3 & 600 & $1\times10^{13}$ & 208 \\
4 & 600 & $1\times10^{12}$ & 208 \\
5 & 107 & $1\times10^{13}$ & 208 \\
6 & 113 & $1\times10^{12}$& 208 \\
7 & 65 & $1\times10^{12}$& 207 \\
8 & 800 & $1\times10^{10}$ & 208 \\
9 & 600 & $1\times10^{10}$ & 208 \\
10 & 115 & $1\times10^{10}$ & 208 \\
11 & 72 & $1\times10^{10}$ & 207 \\
12\footnote{Pb-related fluorescence spectra could not be detected on spots 12-15.} & 800 & $1\times10^{9}$  & 208\\
13\footnotemark[2] & 600 & $1\times10^{9}$ & 208 \\
14\footnotemark[2] & 118 & $1\times10^{9}$ & 208 \\
15\footnotemark[2] & 75 & $1\times10^{9}$ & 207 \\
\end{tabular}
\end{ruledtabular}
\end{table}

For the rPL studies, electronic grade samples HG3 and HG4 were implanted with radioactive $^{209}$Pb, then subsequently annealed in a quartz tube furnace at a temperature of 1150~$^\circ$C and vacuum pressure of $\sim$1.6$\times10^{-6}$~mbar for $t_\text{A}=20$~min. Sample HG4 was annealed 8~hours after implantation while sample HG3 was annealed 1.5~hours after implantation.

\subsection{Experimental Procedures}

Electron emission channelling is a well-suited technique for the purpose of determining the structural formation of 100~\AA-scale implantation depth point defects in crystals, without the requirement of optical activation or probing. The working principle of EC is the formation of impurity point defects at high-symmetry lattice sites after implantation with radioactive isotopes, and the subsequent decay of these impurities generating $\beta^-$ electrons (as well as potentially conversion electrons from the daughter isotope), which are channelled along the crystallographic axes of the host material. The resulting angular dependence of the electron emission yield from the implanted crystal face is detected using a two-dimensional, position-sensitive Si-pad detector to form an EC pattern that characterises the lattice site locations of the radioactive impurities. These EC patterns are fitted with weighted combinations of simulated patterns corresponding to a parametrised set of lattice sites using a Levenberg-Marquardt $\chi^2$ minimisation algorithm, allowing for the quantitative extraction of the fractions of point defects formed per lattice site fitted, both after implantation and after subsequent annealing~\cite{BosneWahl}.

The EC studies reported in this work follow the methodologies outlined in previous studies on group-IV element Ge~\cite{wahl2024structural} and Sn~\cite{wahl2020PRL}, as well as Mg defects~\cite{uwahl2022ACS} in diamond, adapted to the determination of lattice site location of Pb impurities following $^{209}$Pb implantation in diamond. The short-lived isotope $^{209}$Pb decays as $^{209}$Pb→$^{209}$Bi via $\beta^-$ emission ($\beta^-$ endpoint energy 644~keV, average 197~keV) with a half-life of $t_{1/2} =$~3.235~h, and emits no conversion electrons after the decay. The study implements a custom-built on-line setup for in-situ EC measurements from decay electrons immediately after implantation~\cite{wahl2013}, complemented by a similar off-line setup for measurement following the $\text{T}_\text{A}=$~1100~$^\circ$C annealing step. For all annealing steps, EC patterns are measured along the $\langle 110 \rangle$, $\langle 211 \rangle$, $\langle 100 \rangle$  and $\langle 111 \rangle$ crystal axes by rotating the mounted sample with a high-precision goniometer. Because the results of emission channelling are not expected to be affected by the native nitrogen content of diamond at optical grade concentrations, optical grade samples LG1, LG2 and LG3 were selected for the EC experiments.

\begin{figure}[h]
    \centering
    \includegraphics[width=\textwidth]{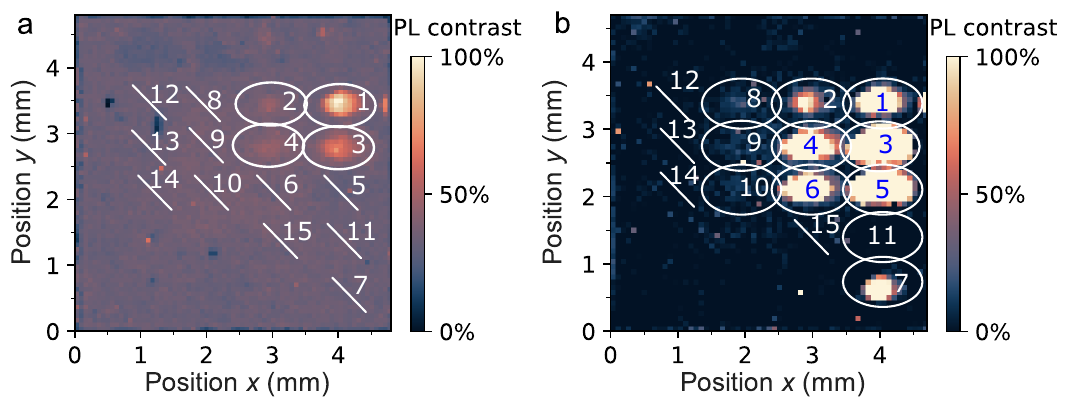}
    \caption{PL $xy$ contrast map of sample HG2 (a) after implantation and (b) after 1100~$^\circ$C annealing. Normalised colour contrast is determined by signal-to-background ratio at $\sim$552~nm and shows the location of implanted spots. Rings signify spots where Pb\textit{V} fluorescence was observed, slashes signify implanted spots where fluorescence was not detected. Implantation conditions are summarised in Table~\ref{table:21}. The implantation spots inherit a $\sim$0.6$\times0.4$~mm$^{2}$ elliptic profile as a consequence of ion beam divergence past the 0.4-mm diameter nozzle.}
    \label{fig:21}
\end{figure}

As a method for the observation of fluorescence lines from colour centres in diamond, photoluminescence spectroscopy relies on the excitation of optically active colour centres with lasers of photonic energy at or above the absorption band of the colour centre, and the subsequent collection and spectrometry of fluorescence from the emission band~\cite{GreenPL}. For PL and rPL measurements, two nearly-identical home-built PL setups equipped with 457~nm lasers and submicron-precision motor-driven $xyz$ positioning sample platforms were used; the designs of these setups are described in Supplemental Materials section~\ref{sec:s12}. To explore the parameter space of implantation and thermal treatments required to produce optically active Pb\textit{V} colour centres, an annealing study was performed on electronic grade sample HG2 with multiple stable Pb isotope implantation spots varied by fluence and implantation temperature given in Table~\ref{table:21}. Fluorescence spectra were measured on the implantation spots located by an $xy$ PL contrast map shown in Fig.~\ref{fig:21}, thereafter re-measured after re-annealing at successively increasing temperatures in an effort to determine the conditions necessary for the emergence of new fluorescence lines.  High numerical aperture (NA) microscope objectives were used in these setups, with the rPL experiments using a 0.95~NA objective and the annealing study using a 0.90~NA objective. An additional set of measurements was performed on the annealing study sample with the 0.95~NA objective, which allowed the measurement of Pb:diamond spectra on the $\Phi=10^{10}$~ions~cm$^{-2}$ spots and the acquisition of significantly greater signal intensities for the purpose of spectral line analysis.

Combining the implementation of radioactive ion implantation with photoluminescence spectroscopy yields the element-specific technique of radiotracer photoluminescence spectroscopy. Specifics of the rPL method utilised in this work build on the procedure and working principles outlined in a previous experiment on the Ge\textit{V}$^{-}$ colour centre in diamond~\cite{biesmans2026}. The key element-specific advantage of the rPL technique is owed to the implantation of radioactive isotopes as impurities for colour centres; these impurities transmute into a different element over a fixed timescale determined by the half-life of the implanted isotope, leading to a diminishing fluorescence intensity as the associated colour centres are gradually depleted. The correlation of the fluorescent emission signal halving time with the half-life of the implanted isotope produces the essential result that the observed spectral features are specifically generated by impurity defects from the same element as the implanted isotope. In order to determine the lead-related nature of the observed features of the Pb:diamond fluorescent spectrum, electronic grade samples HG3 and HG4 were implanted with radioactive $^{209}$Pb and annealed to 1150~$^\circ$C for 20~min, then measured through a PL time-series over a duration lasting several half-lives of $^{209}$Pb. The possible impact of the $\beta^-$ emission of $^{209}$Pb decay on the Pb\textit{V} colour centre charge states, and subsequent effect on the halving time of the fluorescent emission intensity, was assessed by varying the effective fluence and radioactivity in near-identically implanted samples. This was done through a delayed measurement started when the activity of the implanted $^{209}$Pb would be expected to be substantially lower and have less potential impact on the rPL. Sample HG4 was annealed 8~hours after implantation ($t_\text{I}\simeq-8$~h), in contrast to sample HG3 which was annealed 1.5~hours ($t_\text{I}\simeq-1.5$~h) after implantation; in both cases, the measurements were started after annealing and performed under otherwise carefully reproduced conditions.

\section{Results}
\label{sec:30}
The following section presents experimental results obtained in this work that address the primary research questions within the scope of this publication. First, results from the EC experiments serve to demonstrate the structural formation of the simplest lead-impurity defects, the pure substitutional and split-vacancy configurations, in diamond after 30~keV or 50~keV Pb ion implantation and their retention after 1100~$^\circ$C annealing. Second, PL measurements from an extensive annealing study on 50~keV $^{208}$Pb ion implanted diamond serves to broaden the phase-space of known annealing and implantation fluence conditions for which the Pb\textit{V} colour centres can be observed, as well as to demonstrate the emergence of a new ZPL at 574.7~nm after 1100~$^\circ$C annealing. Lastly, results from rPL time-series taken on 30~keV $^{209}$Pb ion implanted diamond after 1150~$^\circ$C annealing show unequivocally that this new ZPL as well as multiple tentative peaks of the Pb\textit{V}$^-$ spectrum are generated by lead-related impurity emitters.

\begin{figure}[h]
    \centering
    \includegraphics[width=\textwidth]{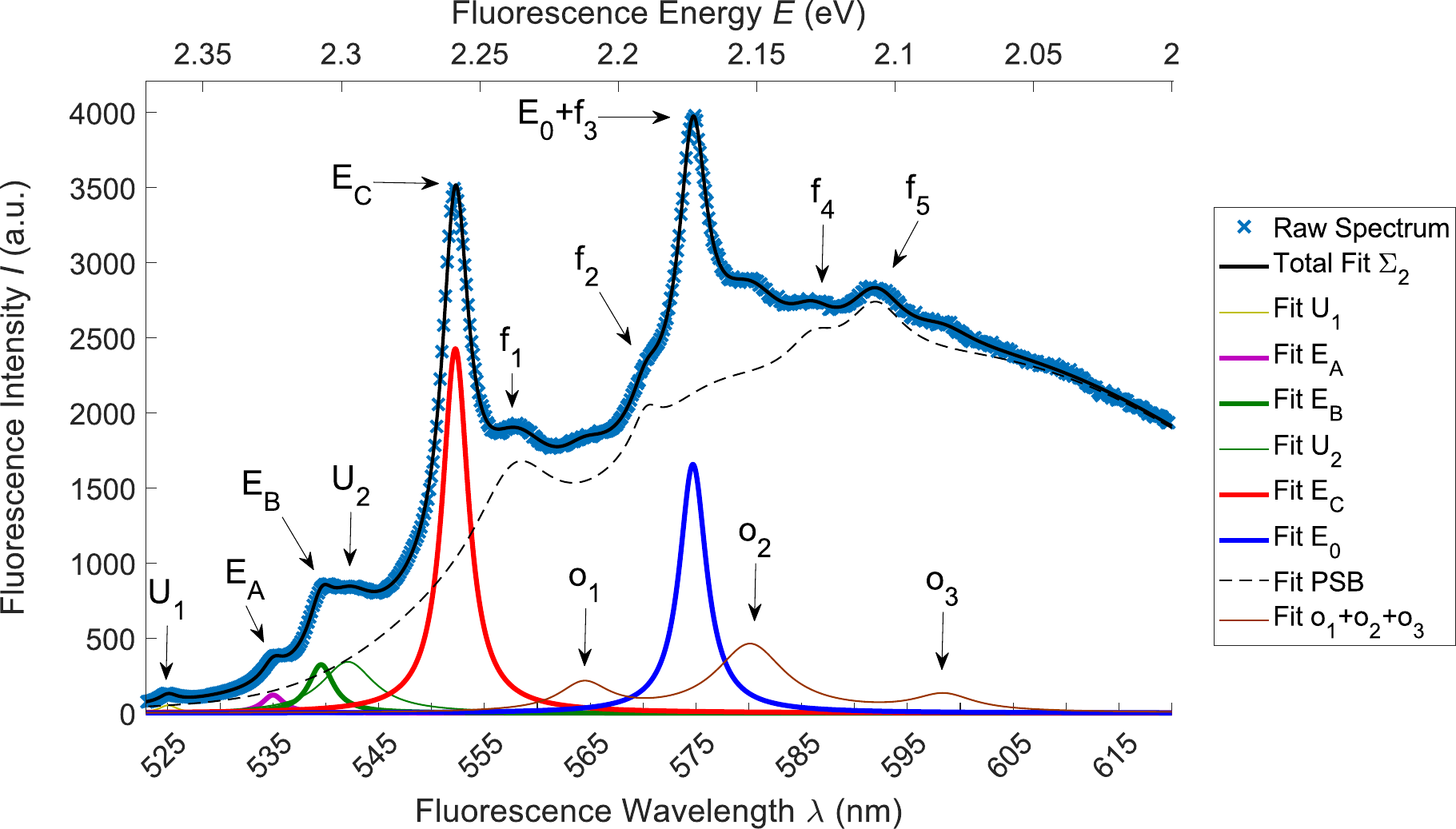}
    \caption{Room temperature fluorescent emission spectrum $\Lambda_2$ of T$_\text{A}=1100$~$^\circ$C annealed Pb:diamond with fluence $\Phi=10^{13}$~ions~cm$^{-2}$ under 457~nm laser excitation, collected with a 0.95~NA microscope objective. Spectral line parameters from fit $\Sigma_2$ are provided in Table~\ref{table:30}. Details on fitting procedure are described in Supplemental Materials section~\ref{sec:s52}.}\label{fig:30}
\end{figure}

In order to best facilitate the contextualisation of these results, categorisation of the features for the post-1100~$^\circ$C annealing step Pb:diamond fluorescent spectrum obtained in this work is shown in Fig.~\ref{fig:30} and Table~\ref{table:30}. The E-category peaks denote the likely ZPLs and are tentatively attributed to the primary optical transitions of Pb\textit{V} colour centres. The f-category peaks are Lorentzian-fitted contributions to the spectrum which may be the single-phonon modes of the PSB. Complementing the f-category peaks with the Gaussian-fitted approximation of multiphonon contributions produces the fit of the total PSB. The U-category peaks are lead-related emitters with behaviours that suggest a separate origin from the Pb\textit{V} colour centres, such as a distinct response to annealing or centroid energy values well above the ZPLs of the Pb\textit{V}$^-$ spectrum. The o-category peaks are confirmed to be unrelated to lead impurities in diamond by their persistence after the depletion of implanted radioactive $^{209}$Pb in rPL experiments.

This categorisation draws on the results from a combination of the PL annealing study and rPL measurements presented in this section. The approximate centroid positions of the Lorentzian peaks are taken from observations on the Pb:diamond emission spectra after 900~$^\circ$C and 1100~$^\circ$C annealing steps. Initially, Lorentzian peaks E$_\text{A}$, E$_\text{B}$, E$_\text{C}$, f$_1$-f$_4$, U$_1$-U$_2$, o$_1$-o$_3$ and a multiphonon PSB fitted as two Gaussians are identified on the fluorescent emission spectrum of Pb:diamond annealed at 900~$^\circ$C. These peaks are re-fitted with the addition of Lorentzian peaks E$_0$ and f$_5$, which are identified on the fluorescent emission spectrum after the 1100~$^\circ$C annealing step. In contrast to the annealing study measurements, which are collected with a 0.90~NA objective, this post-T$_{\text{A}}=1100$~$^\circ$C step fitted spectrum is collected with a 0.95~NA objective for a significantly stronger fluorescence intensity. Consequentially, this spectrum ($\Lambda_2$) after the 1100~$^\circ$C annealing step yields the fit ($\Sigma_2$) of all categorically identified peaks with the greatest available precision. The detailed procedure of this analysis is described in Supplemental Materials section~\ref{sec:s50} and interpretations discussed in section~\ref{sec:41}.

\begin{table}[h]
    \caption{\label{table:30} Spectral line designation of the Pb:diamond room temperature fluorescent emission after 1100~$^\circ$C annealing shown in Fig.~\ref{fig:30}, and associated fit parameters for centroid energies $E$ / peak wavelengths $\lambda$ and linewidths $\Delta_{\text{FWHM}}$. For the Pb-related lines, the uncertainties in the centroid energies and linewidths take into account both the uncertainties obtained from the fit and the resolution of the spectrometer.\\}
\begin{ruledtabular}
\begin{tabular}{ccccll}
 &$\lambda$ (nm) &$E$ (eV)&$\Delta_{\text{FWHM}}$ (eV)\footnote{ $\Delta_{\text{FWHM}}$ for PSB features are approximate, as f-category peaks are not comprehensive of the entire PSB.}&
Origin & Type \\
\hline
$\text{U}_1$& 525.1 & 2.361$\pm$0.001 & 0.010$\pm$0.002
& Pb & Unknown  \\
$\text{E}_{\text{A}}$ & 535.1 & 2.317$\pm$0.001 & 0.011$\pm$0.002
& Pb\textit{V}$^-$ & A Transition ZPL \\
$\text{E}_{\text{B}}$ & 539.6 & 2.298$\pm$0.001 & 0.012$\pm$0.001
& Pb\textit{V}$^-$ & B Transition ZPL\\
$\text{U}_{\text{2}}$ & 542.3 & 2.287$\pm$0.002 & 0.026$\pm$0.003
& Pb & Unknown\\
$\text{E}_{\text{C}}$ & 552.3& 2.245$\pm$0.001 & 0.012$\pm$0.002
& Pb\textit{V}$^-$ & C Transition ZPL \\
$\text{f}_{\text{1}}$& 558.2 & 2.223$\pm$0.001 & 0.036$\pm$0.005
&  Pb\textit{V}$^-$ & PSB Feature and/or D Transition\\
$\text{o}_{\text{1}}$& 564 & 2.197$^{+0.016}_{-0.002}$\footnote{For $\text{o}_{\text{1}}$, $\text{o}_{\text{2}}$ and $\text{o}_{\text{3}}$, the uncertainties were estimated from the spread of the fitted values obtained for the different spectra (Supplemental Materials section~\ref{sec:s51}).} & 0.02$\pm$0.01& Ballistic Defect & Unknown \\
f$_{\text{2}}$& 570.3 & 2.174$\pm$0.002 & 0.012$\pm$0.002
&  Pb\textit{V}$^-$ & PSB Feature \\
$\text{E}_{\text{0}}$ & 574.7 & 2.157$\pm$0.001 & 0.012$\pm$0.002
& Pb\textit{V}$^0$ Candidate & ZPL \\
f$_{\text{3}}$& 575.4 & 2.155$\pm$0.002 & 0.08$\pm$0.01
&  Pb\textit{V}$^-$ & PSB Feature \\
$\text{o}_{\text{2}}$& 580 & 2.137$^{+0.002}_{-0.008}$\footnotemark[2] & 0.029$\pm$0.004
& Ballistic Defect & Unknown\\
$\text{f}_{\text{4}}$& 585.9 & 2.116$\pm$0.001 & 0.020$\pm$0.004
&  Pb\textit{V}$^-$ & PSB Feature\\
$\text{f}_{\text{5}}$& 592.1 & 2.094$\pm$0.001 & 0.024$\pm$0.003
& Unassigned & Possible PSB Feature \\
$\text{o}_{\text{3}}$& 599 & 2.071$^{+0.004}_{-0.010}$\footnotemark[2] & 0.02$\pm$0.01
&  Ballistic Defect  & Unknown \\
\end{tabular}
\end{ruledtabular}
\end{table}

\subsection{Structural Formation of Split-Vacancy Pb Impurity Defects in Diamond}
\label{sec:31}
\begin{figure}
    \centering
    \includegraphics[width=1\linewidth]{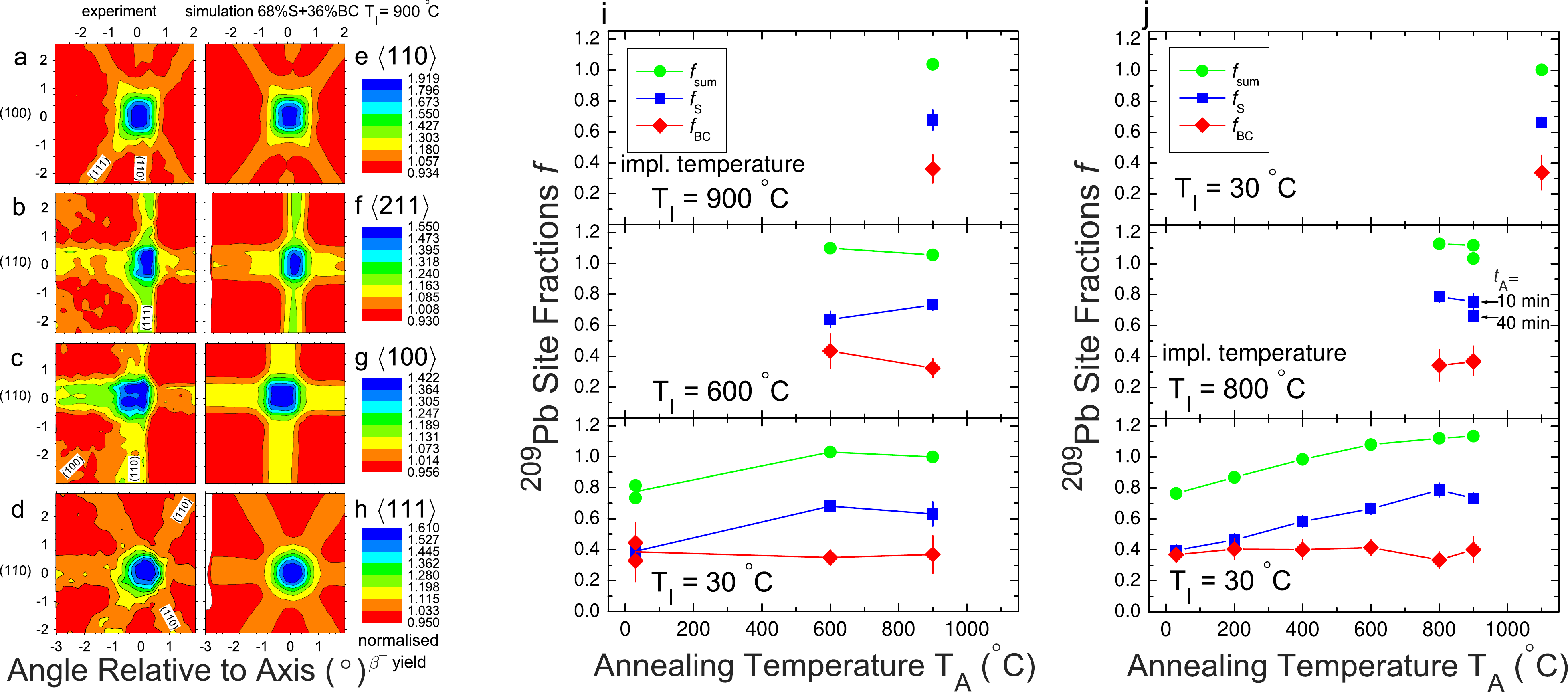}
    \caption{(a)-(d): Experimental $\beta^-$ EC patterns from $^{209}$Pb implanted in diamond at T$_{\text{I}}=$~900~$^\circ$C, 50~keV implantation in sample LG1 measured for crystal axis directions $\langle 110 \rangle$, $\langle 211 \rangle$, $\langle 100 \rangle$  and $\langle 111 \rangle$. Relative electron emission yields are shown as a function of the angle relative to measurement axis with normalisation indicated by the colour scales. (e)-(h): Corresponding plots of best fitted combinations of theoretical patterns for ideal substitutional (S) and bond-centred (BC) sites using the two-site S$+$BC model. S site fractions $f_\text{S}$, BC site fractions $f_\text{BC}$ and fraction totals $f_\text{sum}$ given as functions of annealing temperature $\text{T}_\text{A}$ and implantation temperature $\text{T}_\text{I}$ are shown for (i) 50~keV implantation in sample LG1 and (j) 30~keV implantation in sample LG2. Additionally, (j) shows site fractions for 30~keV implanted sample LG3 following 1100~$^\circ$C annealing. }
    \label{fig:31}
\end{figure}

Emission channelling measurements and analysis is performed in order to quantify the structural formation of Pb impurity defects after implantation in diamond. The results for the combination of substitutional (S) site and bond-centred (BC) site yields are shown in Fig.~\ref{fig:31}. The model for fitting the fraction-weighted site combination S$+$BC reflects a primarily two-site structural formation yield. Within this model, the ideal S and BC sites are subject to the thermal root-mean square displacement value $u_{\text{rms}
} = 0.04$~\AA, and the fraction of probe atoms on each site is derived from the weights in the theoretical pattern combination with the lowest $\chi^2$. The weights are fitted for EC patterns measured along directions $\langle 110 \rangle$, $\langle 211 \rangle$ and $\langle 100 \rangle$ and the extracted fractions $f_{\text{S}}$ and $f_{\text{BC}}$ of the ideal S and BC sites, respectively, are averages of these weights. The fractions $f_{\text{BC}}$ show that the split-vacancy configuration of the Pb\textit{V} defects after room temperature implantation without annealing yields $f_{\text{BC}}=32$\%~-~$43$\%, with an absolute error of $13\%$. The BC sites are consistently retained to this range as the diamond is annealed to T$_{\text{A}}=$~1100~$^\circ$C. The S sites appear to constitute $f_{\text{S}}\approx40\%$ upon implantation, but this fraction steadily increases to $63$\%~-~$79$\% as the diamond is annealed up to T$_{\text{A}}=$~800 - 900~$^\circ$C in response to the restoration of crystal anisotropy by thermal treatment. There is no apparent distinction between the outcomes of thermal annealing at temperatures $\text{T}_\text{A}$ and equivalent implantation temperatures $\text{T}_\text{I}$ for the fractions $f_{\text{S}}$ and $f_{\text{BC}}$, which is consistent with previously reported results for Ge\textit{V}. The total implantation fluence in LG2 was more than one order of magnitude higher than in LG1. Nevertheless, very similar values of $f_{\text{S}}$ and $f_{\text{BC}}$ are obtained for the two samples. The overlap of implantation cascades appears therefore to have little effect on the incorporation of Pb on substitutional and bond-centred sites, at least for the range of fluences investigated here, which is also of relevance for the PL and rPL measurements.

In attempts to test alternatives to the two-site S$+$BC model, implementing additional sites in order to identify the presence of higher-order vacancy complexes (such as Pb\textit{V}$_2$ and Pb\textit{V}$_3$) does not reduce $\chi^2$ values in the fits for any temperature, including the experimental patterns measured after annealing at T$_{\text{A}}=$~1100~$^\circ$C. Moreover, models replacing either the S or BC site with any higher order configuration defect site generally increase the $\chi^2$ values in the fits. Therefore the possibility that $\text{E}_{\text{A}}$, $\text{E}_{\text{B}}$ and $\text{E}_{\text{0}}$ are fluorescent lines of Pb-related vacancy complexes other than the split-vacancy configuration is not supported by the EC findings in this work.

\subsection{Optical Activation of Pb\textit{V}$^-$ and Pb\textit{V}$^{0}$ Candidate by Vacuum Annealing}
\label{sec:32}

\begin{figure}[h]
    \centering
    \includegraphics[width=1\linewidth]{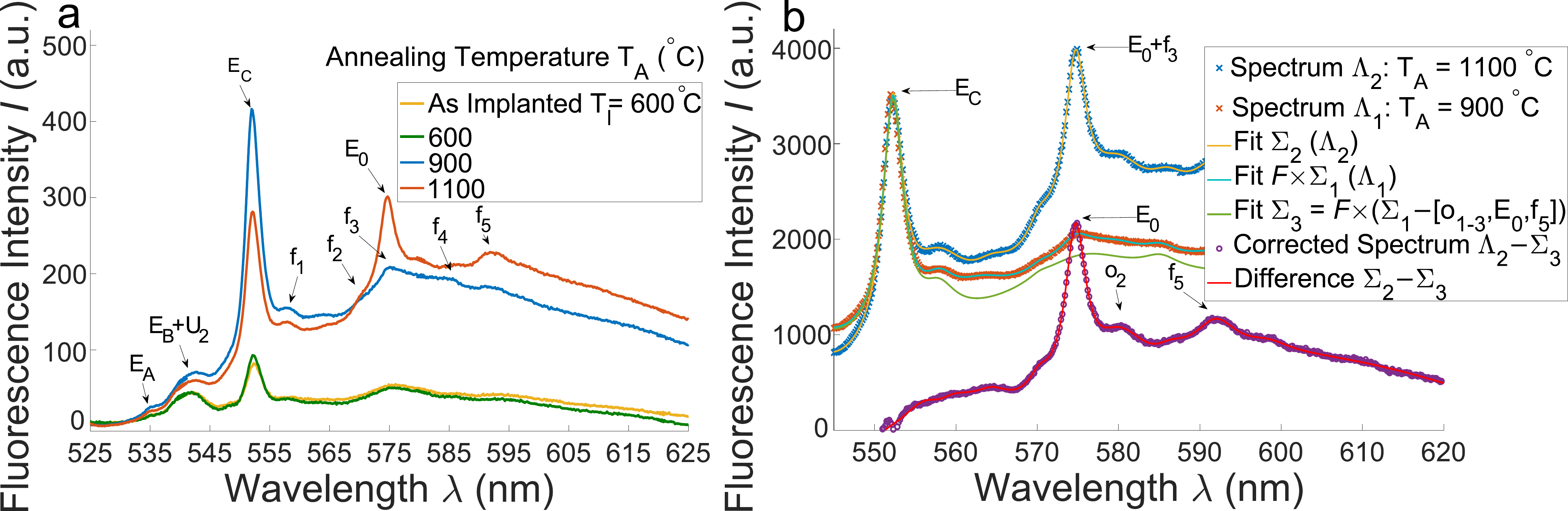}
    \caption{(a) Fluorescence spectra of $\Phi=10^{13}$~ions~cm$^{-2}$ spot 3 on sample HG2 as a function of annealing temperature T$_{\text{A}}$, collected with  a 0.90~NA microscope objective. (b) Estimated spectrum of Pb\textit{V}$^{0}$ candidate colour centre based on correction of $\Lambda_2$ by Pb\textit{V}$^{-}$ spectrum at T$_{\text{A}}=900$~$^\circ$C.}
    \label{fig:32_1}
\end{figure}

\begin{figure}[h]
    \centering
    \includegraphics[width=1.0\linewidth]{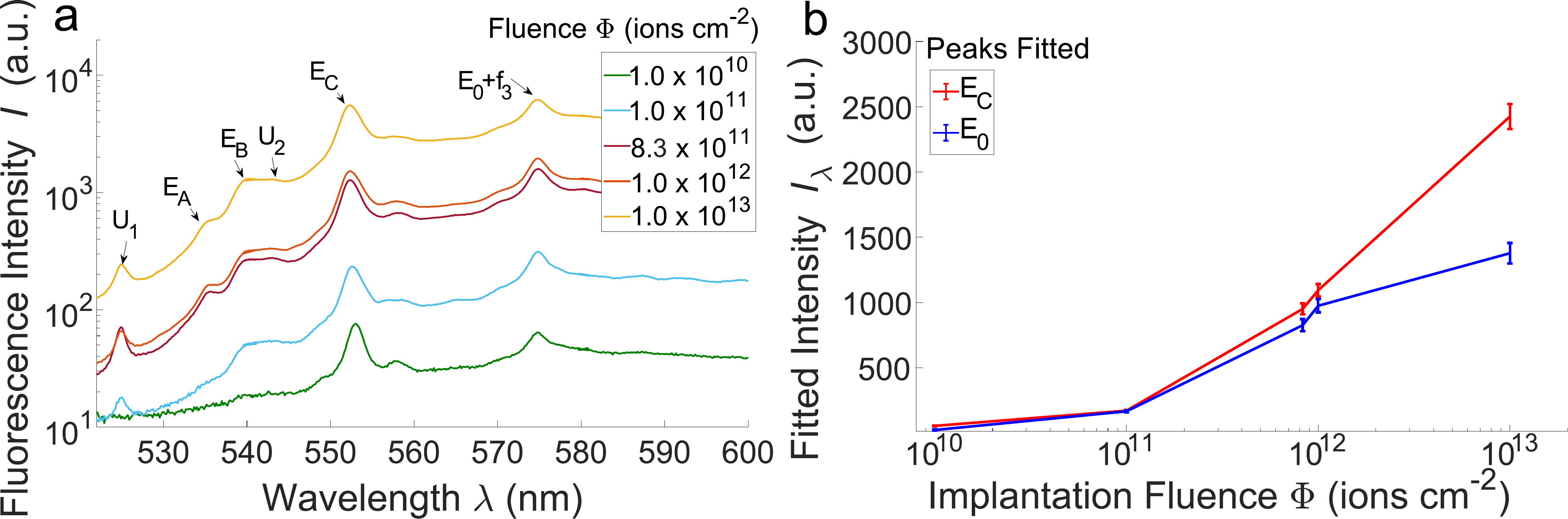}
    \caption{(a) Fluorescence spectra comparison on implantation spots 1, 2, 3, 4 and 8 of sample HG2 varied by fluence $\Phi$ after T$_{\text{A}}=$~1100~$^\circ$C annealing. (b) Lorentzian-fitted peak intensity $I_\lambda$ as a function of implantation fluence $\Phi$, showing a lower relative increase in the fluorescence intensity of E$_0$ compared to E$_\text{C}$ at the highest implantation fluence.}
    \label{fig:32_2}
\end{figure}

Photoluminescence spectroscopy measurements are performed in an annealing study to determine the optical activation properties of the known Pb\textit{V}$^-$ colour centre and the possible Pb\textit{V}$^0$ candidate. The results for this annealing study, performed on sample HG2, are shown in Fig.~\ref{fig:32_1} and Fig.~\ref{fig:32_2}. The established fluorescent spectrum of the Pb\textit{V}$^-$ colour centre is identified on spots 1-4 without additional annealing, which shows the optical activation of this defect can be achieved at thermal treatments as low as 600~$^\circ$C. After T$_{\text{A}}=$~900~$^\circ$C annealing, the Pb\textit{V}$^-$ ZPL $\text{E}_{\text{C}}$ and PSB feature $\text{f}_{\text{3}}$ attain maximal intensity at all spots, with a negligible contribution from the ZPL of the new Pb\textit{V}$^0$ candidate $\text{E}_{\text{0}}$. No significant or consistent differences between annealing temperature T$_{\text{A}}$ and equivalent implantation temperature T$_{\text{I}}$ were determined for measured fluorescence spectra, including the noteworthy observation of the optical activation of the Pb\textit{V}$^-$ colour centres implanted at room temperature on spots 5, 6 and 7 after annealing at T$_{\text{A}}=$~600~$^\circ$C.

After annealing at T$_{\text{A}}=$~1100~$^\circ$C, the intensity of E$_\text{C}$ decreases by $\sim$30\%, while that of E$_0$ increases by a comparable number of counts. This complementary behaviour suggests a possible charge state conversion of the Pb\textit{V} defect. This annealing-induced emergence of the $\text{E}_{\text{0}}$ spectral line and its associated PSB is confirmed on all 11 of the spots where the Pb\textit{V}$^-$ spectrum is observed, including for $\Phi = 10^{10}$~ions~cm$^{-2}$. The Debye-Waller factor of Pb\textit{V}$^-$ estimated from the spectrum measured after annealing at 900~$^\circ$C ($\Lambda_1$) is approximately 9\% (Supplemental Materials section~\ref{sec:s52}). For the Pb\textit{V}$^0$ candidate, the estimation of the Debye-Waller factor is complicated by the considerable overlap of its emission spectrum with that of Pb\textit{V}$^-$. An approximate correction for the latter was made using the spectrum measured after annealing at 900~$^\circ$C, scaled to match the intensity of E$_\text{C}$ after annealing at 1100~$^\circ$C. The resulting spectrum, shown in Fig.~\ref{fig:32_1}b, still contains contributions from the o-category peaks and from the phonon sideband of Pb\textit{V}$^-$. Depending on how much of the remaining emission is attributed to the phonon sideband of the Pb\textit{V}$^0$ candidate, estimates of its Debye-Waller factor range from 8\% to 40\% (Supplemental Materials section~\ref{sec:s53}). Both the Pb\textit{V}$^-$ and Pb\textit{V}$^0$ candidate fluorescence emissions remained detectable throughout the hours-long PL measurements performed at a laser output power of 5~mW on the stable Pb isotope-implanted spots of sample HG2. This suggests that complete photobleaching is unlikely during the rPL measurements, for which a lower laser output power (2~mW) and intermittent excitation (3~min on, 7~min off) were used.

{\emergencystretch=1em With increasing implantation fluence, the intensities of both E$_\text{C}$ and E$_0$ increase sublinearly (Fig.~\ref{fig:32_2}b), that of E$_0$ increasing less rapidly than that of E$_\text{C}$. For an increase in fluence from $10^{12}$ to $10^{13}$~ions~cm$^{-2}$, the ratio $I_{\text{E}_\text{0}}/I_{\text{E}_\text{C}}$ decreases by as much as $\sim$36\%. The decrease shown in Fig.~\ref{fig:32_2}b for spots 4 and 3 is also observed for spots 6 and 5, despite the different implantation temperatures of the two pairs (Table~\ref{table:21}). The same tendency can in fact be observed within individual implantation spots (Fig.~\ref{fig:s31a}). The relative intensity of E$_0$ is generally higher towards the periphery of the spot, where one expects a lower implantation fluence. This behaviour could be related to implantation-induced changes in the Fermi level affecting the relative populations of the two proposed charge states.\par}

\subsection{Element-Specific Identification of Pb-Related Emitters with Radiotracer Photoluminescence Spectroscopy}
\label{sec:34}

\begin{figure}
    \begin{minipage}{0.5\linewidth}
        \includegraphics[width=\linewidth]{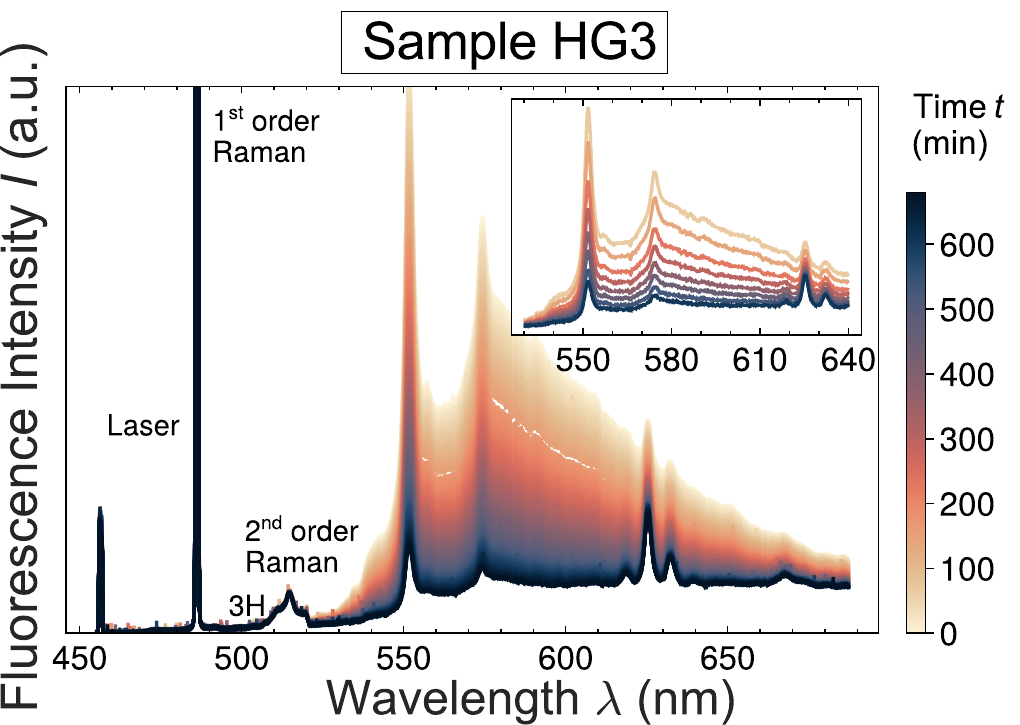}
	\end{minipage}%
	\begin{minipage}{0.5\linewidth}
        \includegraphics[width=\linewidth]{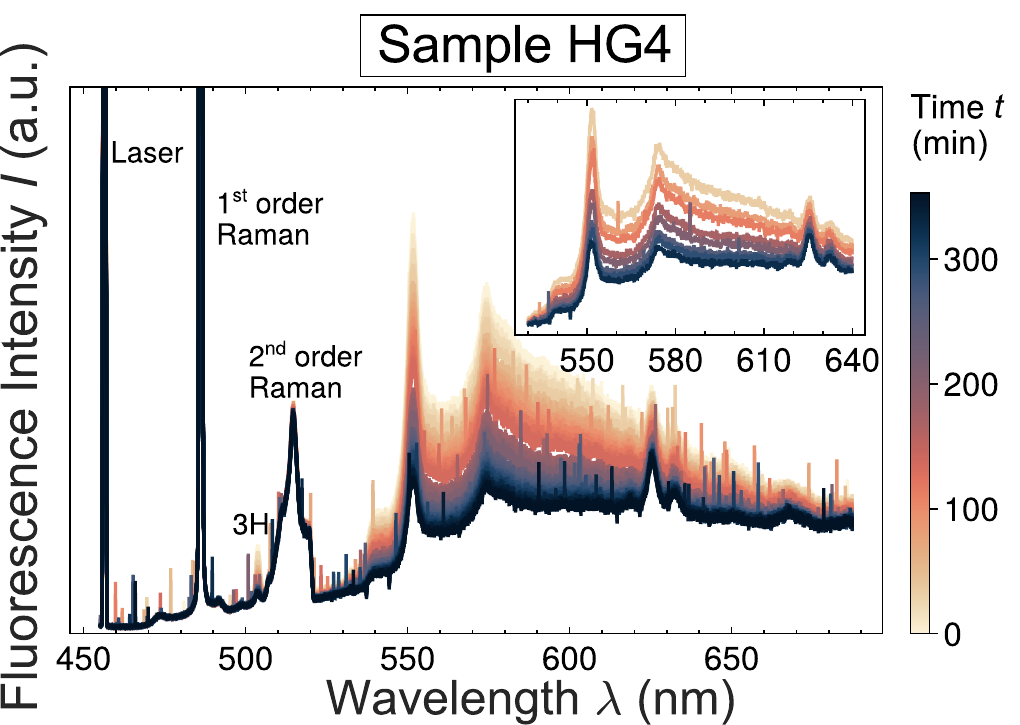}
	\end{minipage}
	\caption{Measured spectra as a function of elapsed time. Peaks are observed at 552.4~nm, 557.5~nm, 574.7~nm, 619.0~nm, 625.4~nm, 632.3~nm, 639.8~nm and 667.6~nm. Additionally, a broad band starts from $\sim$550~nm. The insets show an expanded view of the spectral region containing the 552.4 and 574.7~nm lines.}
	\label{fig:pb_spectra}
\end{figure}

Radiotracer photoluminescence spectroscopy time-series are used to determine the lead-specific nature of the emitters responsible for the observed Pb:diamond spectrum. Results from the rPL time-series for samples HG3 and HG4 are shown in Fig.~\ref{fig:pb_spectra}, with decreasing fluorescence intensities as a function of the elapsed time since the start of the measurement sequence. The expected C transition ZPL of Pb\textit{V}$^{-}$ is observed at 552.4~nm, consistent with peak E$_\text{C}$. As in the case of the stable-implanted sample HG2, it is accompanied by a broad band towards longer wavelengths which can be attributed to a combination of the PSB and other emitters.
Clear peaks are present at 557.5~nm $\approx\text{f}_1$, 574.7~nm $\approx\text{E}_{0}$, 619.0~nm, 625.4~nm, 632.3~nm, 639.8~nm and 667.6~nm. The presence of the peak at 574.7~nm confirms the reproduction of the Pb\textit{V}$^0$ candidate in these samples. Relative to the Raman lines, the decreasing fluorescence signal is considerably stronger in HG3 than in HG4. This is consistent with the higher activity of $^{209}$Pb expected at the start of the measurements on HG3, owing to the shorter delay between implantation and measurement.

\begin{figure}
\includegraphics[width=1\linewidth]{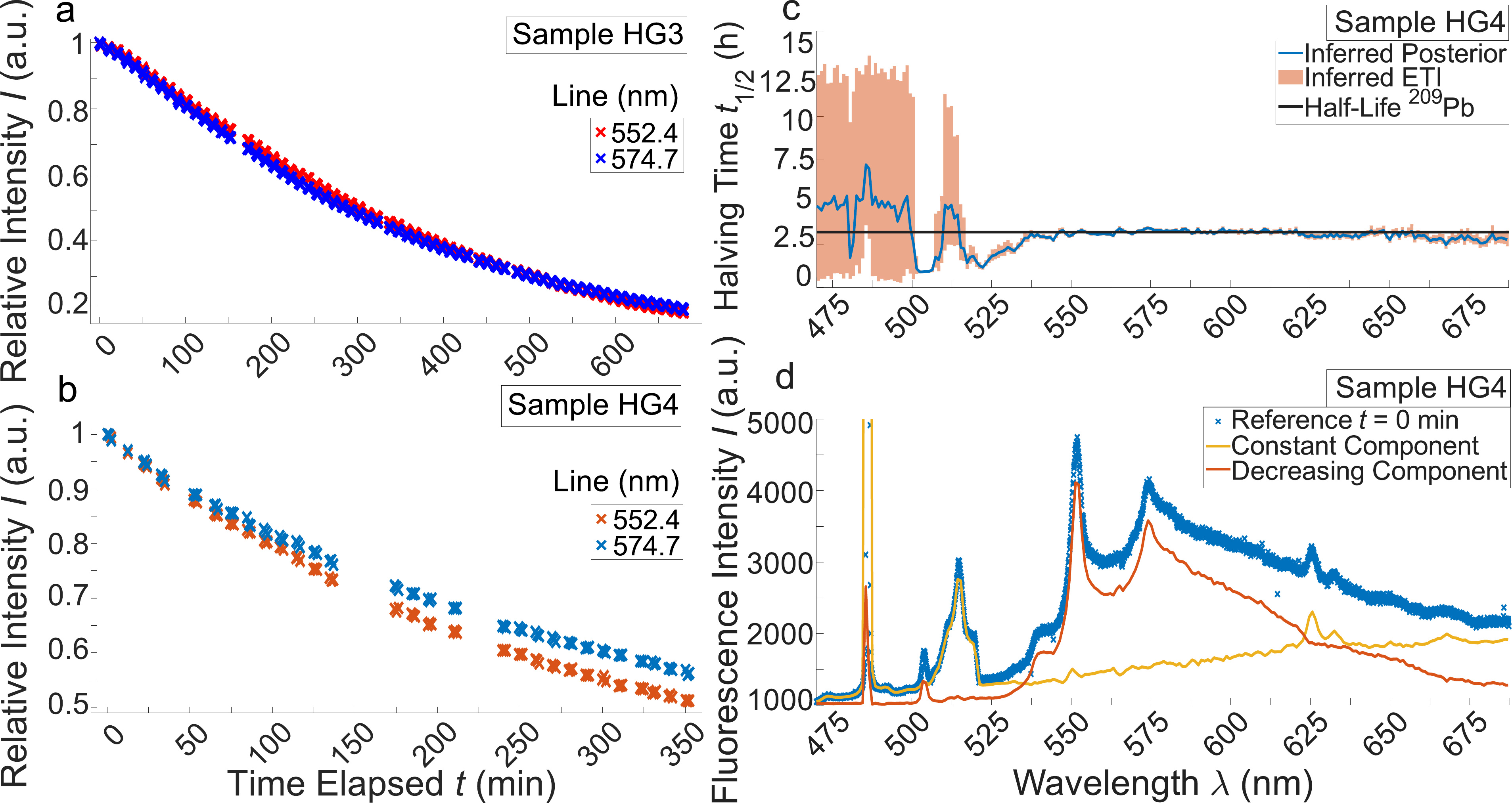}
	\caption{Intensity relative to initial measurement as a function of elapsed time of the 552.4~nm and 574.7~nm lines for (a) sample HG3 and (b) sample HG4. (c) Median posterior halving time ($t_{1/2}$) of the decreasing fluorescence emission as a function of wavelength and (d) decomposition of the first measurement into the components that are constant over time and decreasing for sample HG4. In (c), the band represents the 89\% equal-tailed credible interval of the halving time and the horizontal line represents the halving time expected from the half-life of $^{209}$Pb, 3.235~h. The decreasing component in (d) is offset vertically for clarity.}
	\label{fig:pb_decrease}
\end{figure}

In Fig.~\ref{fig:pb_decrease}a and Fig.~\ref{fig:pb_decrease}b, the intensity as a function of time for the two samples is shown for the 552.4~nm and 574.7~nm peaks. These results show that the behaviour for sample HG3 is not purely exponential closer to the start of the measurement, with a slower and more linear decrease of fluorescence intensity. In contrast, sample HG4 does not display this behaviour and matches an exponential decay throughout the duration of the time-series. The samples and their preparations are nominally identical, with the exception of the delay between implantation and annealing, which is not expected to fundamentally alter the results.

For sample HG4, to determine the halving times of the Pb\textit{V} spectral features, Bayesian inference is performed following methods outlined in previous rPL work on Ge\textit{V}$^-$~\cite{biesmans2026}. The decreasing signal intensity is modelled as an exponential decay plus a constant term such that $I_{\lambda}(t)=A\exp\left(-\frac{\ln(2)t}{t_{1/2}}\right)+C$. The same priors of reference~\cite{biesmans2026} are considered, with the exception of the prior standard deviation of the halving time, for which 6~h is used given the longer half-life of $^{209}$Pb. The results are robust to this choice by prior sensitivity analysis as shown in Supplemental Materials section~\ref{sec:s60}, and the model is well calibrated as determined from simulation-based calibration~\cite{talts2020,modrak2025}. Inference is performed independently for wavelength bins of 1~nm width, and the posterior halving time is shown in Fig.~\ref{fig:pb_decrease}c. The first (reference) measurement, as well as the intensity attributed to its exponentially decreasing and constant components, are presented in Fig.~\ref{fig:pb_decrease}d. Starting from approximately 535~nm, the PL signal decreases with a halving time in good agreement with the half-life of $^{209}$Pb, $3.235\pm0.005$~h. For the peak at 552~nm, the halving time was estimated to be $3.21^{+0.09}_{-0.08}$~h, where the margin of error indicates the 89\% equal-tailed credible interval (ETI) to the value presented. This is in excellent agreement with the expected value. Likewise, the fluorescence intensity in the 574~nm wavelength bin decreases with a halving time of $3.47^{+0.11}_{-0.10}$~h, only slightly longer than the half-life of $^{209}$Pb.

The wide band starting from $\sim$554~nm also decreases over time with a halving time close to that of the peaks, although it tends toward approximately 2.8~h at the tail of the band (Fig.~\ref{fig:pb_decrease}c). Therefore this band is also considered to be Pb-related, and is predominantly owed to the combination of the PSB of both centres. The intensities of E$_\text{A}$ at 535.1~nm and of the overlapping E$_\text{B}$ and U$_2$ peaks at $\sim$541~nm also decrease over time, indicating a Pb-related origin of E$_\text{A}$ and a Pb-related contribution to the emission at $\sim$541~nm. In contrast, the lines at 619.0~nm, 625.4~nm, 632.3~nm, 639.8~nm and 667.6~nm maintain a constant intensity over time. While hidden toward the start of the experiment, peaks at 560~nm, 580~nm and 599~nm are discernible once the lead-emitter spectrum is diminished. The constant component also exhibits a broad fluorescence background increasing towards longer wavelengths.

\begin{figure}
   \centering   \includegraphics[width=1\linewidth]{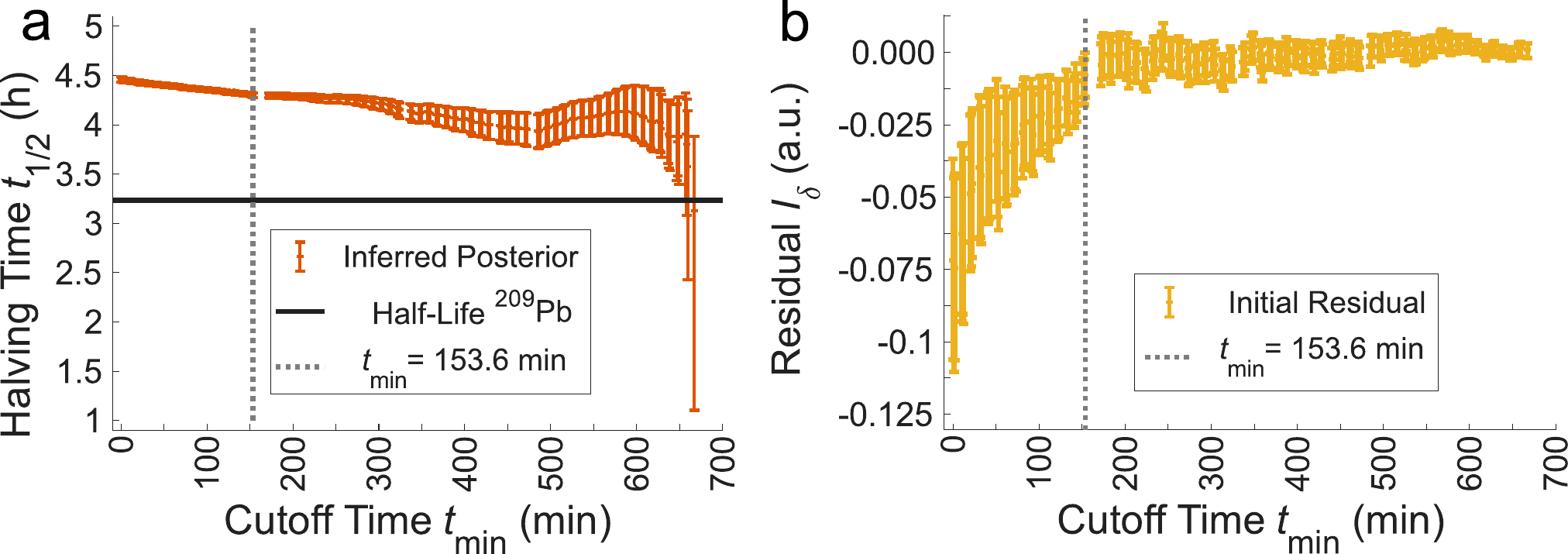}
   \caption{Inferred posterior halving time  (a) and initial residual of exponential decay model (b) as function of cutoff time $t_{\text{min}}$ for the 552.4~nm line measured on sample HG3. The error bars show the 89\% equal-tailed credible intervals of the halving time in (a) and initial residual in (b).}
   \label{fig:pb_partial}
\end{figure}

Because of the non-exponential behaviour observed on the rPL of sample HG3, the analysis of this data set requires an adjusted approach. Assuming the non-exponential behaviour to be transient, the initial transient phase can be disregarded and the parameters of the Bayesian model can be inferred in the tail. The sensitivity to this choice can be evaluated by varying different cutoff times. In Fig.~\ref{fig:pb_partial}a, the estimated halving time of the 552.4~nm line is shown as a function of the tested value of cutoff time $t_{\min}$; measurements before this time are discarded. Fig.~\ref{fig:pb_partial}b shows the initial residual of the exponential decay model $I_\delta(t_\text{min}):=I(t_\text{min})-I_{\lambda}(t_\text{min}$), applied to the relative intensity in Fig.~\ref{fig:pb_decrease}a. This residual stabilises for  $t_{\text{min}}\approx153.6$~min, and the 552.4~nm line intensity measured after this cutoff follows a time-correlation approximate to an exponential decay. However, the estimated halving time is significantly larger than the half-life of $^{209}$Pb. The inferred posterior exceeds the half-life regardless of the choice of $t_\text{min}$, with the exception of $t_\text{min}>677$~min, for which the insufficient number of remaining data points allows the prior to bias the estimates toward a mean of 0~h. The halving time therefore remains significantly longer than the half-life of $^{209}$Pb even after excluding the initial non-exponential transient. Regardless of this discrepancy between samples HG3 and HG4, the spectral lines at 552.4~nm, 574.7~nm and the wide emission attributed to the PSB are not retained in the constant component of either sample's rPL time-dependence decomposition.

\begin{figure}
    \centering
    \includegraphics[width=1\linewidth]{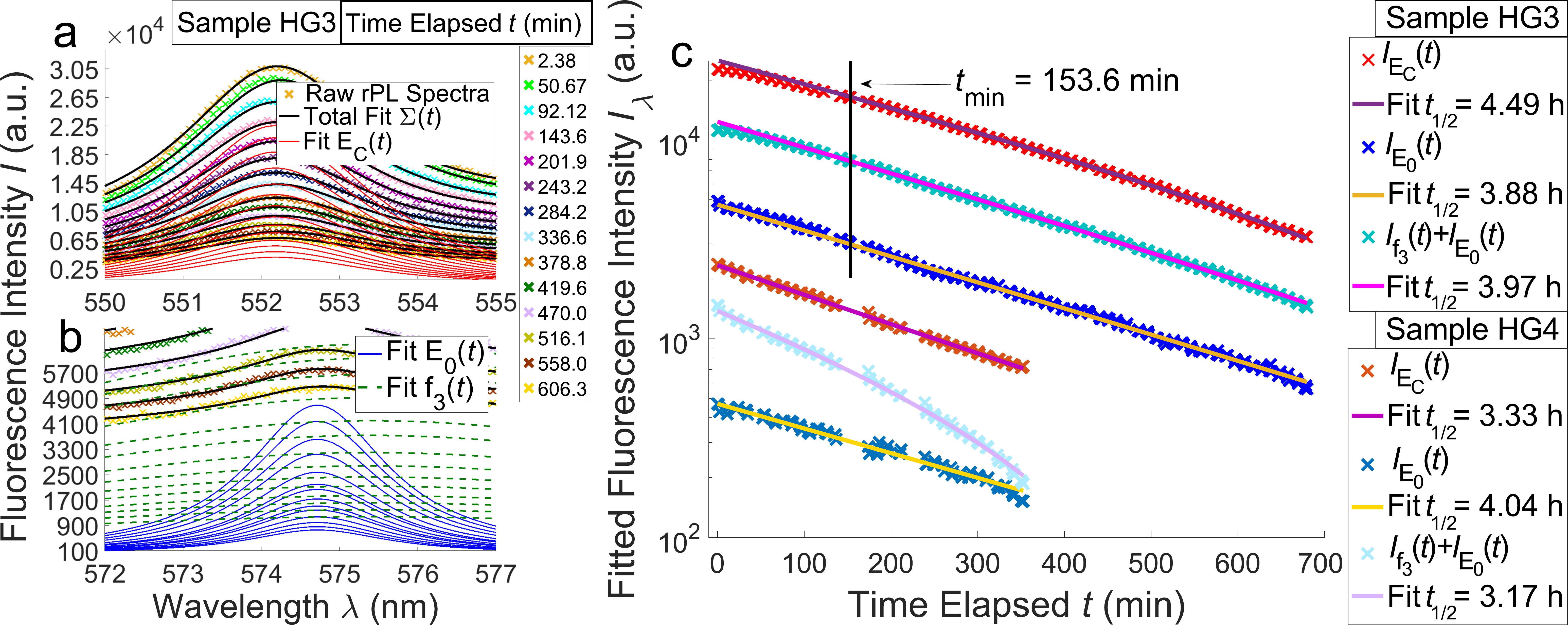}
    \caption{(a) Demonstration of iterative peak fitting for rPL measurements on sample HG3, showing the decreasing total fit $\Sigma$ (black) and the constituent E$_\text{C}$ component (red). In this wavelength region, the difference between total fit $\Sigma$ and E$_\text{C}$ is owed to nearby f$_1$ peak as well as one of the Gaussian-fitted multiphonon components of the PSB. (b) Decreasing fit of the separated E$_\text{0}$ (blue) and f$_3$ (green) components. Difference between $\text{E}_\text{0}+\text{f}_3$ and total fit $\Sigma$ in this wavelength region is owed primarily to peak f$_4$ and both Gaussian PSB components. (c) Peak intensity parameters $I_\lambda$ as functions of time, with sample HG4 treated analogously to HG3 as in (a) and (b).}
    \label{fig:34_3}
\end{figure}

Based on the responses to annealing shown in section~\ref{sec:32}, the Pb\textit{V}$^-$ colour centre and the Pb\textit{V}$^0$ candidate observed at 552.4~nm~$\approx$~E$_\text{C}$ and 574.7~nm~$\approx$~E$_\text{0}$, respectively, should be considered as the signatures of two distinct lead emitters. However, the PSB of Pb\textit{V}$^-$ accounts for more than half of the intensity in the $\sim$570-580~nm region. It is therefore appropriate to evaluate the halving time of the Pb\textit{V}$^0$ candidate ZPL without contribution from the overlapping PSB. Relying on the spectral analysis shown in Fig.~\ref{fig:30}, all identified spectral lines are fitted on the spectra acquired during the rPL measurements through a process of iterative peak fitting described in detail in Supplemental Materials section~\ref{sec:s54}. The decreases in the fitted intensities of E$_\text{C}$ and E$_{0}$ for sample HG3 are shown in Fig.~\ref{fig:34_3}a and Fig.~\ref{fig:34_3}b, the least-squares fitted intensity parameters $I_\lambda$ as functions of time for both samples are shown in Fig.~\ref{fig:34_3}c. The functions for $I_\lambda$ are fitted with decay model $A\exp\left(-\frac{\ln(2)t}{t_{1/2}}\right)+C$ to determine the halving times $t_{1/2}$ of peaks E$_\text{C}$ and E$_0$ independently of f$_3$, thereby distinguishing the Pb\textit{V}$^0$ candidate ZPL from the Pb\textit{V}$^-$ PSB. As in the Bayesian analysis, only measurements acquired at $t\geq153.6$~min are included in the decay fit for HG3 to exclude the initial non-exponential transient. The halving times of the fluorescence intensity for $\text{E}_{\text{C}}$ and $\text{E}_{\text{0}}$ evaluate as $t_{1/2} = 4.49^{+0.06}_{-0.06}$~h and $t_{1/2} = 3.88^{+0.17}_{-0.17}$~h, respectively, for sample HG3, $t_{1/2} = 3.33^{+0.16}_{-0.16}$ and $t_{1/2} = 4.04^{+0.86}_{-0.86}$~h for sample HG4. The halving times obtained in this way for E$_0$ have larger uncertainties than those obtained by Bayesian inference for the 574~nm bin. In both samples the halving time of E$_0$ exceeds the half-life of $^{209}$Pb, although for HG4 the difference is within the quoted uncertainty. Even for a constant intensity of E$_0$ one would measure a decrease in the 574~nm bin, owing to the overlap with the phonon sideband of Pb\textit{V}$^-$. By fitting the two contributions separately, it is determined that the intensity of E$_0$ itself decreases as well. This provides strong evidence for a Pb-related origin of the 574.7~nm line and against its assignment to irradiation-induced N\textit{V}$^0$ centres.

For comparison with the radioactive decay of $^{209}$Pb, the difference between the decay constants is expressed in terms of the exponential shift $K := \frac{\ln(2)}{3.235\text{~h}}-\frac{\ln(2)}{t_{1/2}}$, where $t_{1/2}$ is the measured fluorescence halving time. $K$ is thus positive when the fluorescence intensity decreases more slowly than the number of $^{209}$Pb atoms in the sample. Table~\ref{table:34_1} compares the values of $K$ obtained by Bayesian inference and by iterative peak fitting.

The largest value of $K$ is obtained for E$_\text{C}$ in HG3 ($\simeq 1.0\times10^{-3}$~min$^{-1}$ from the iterative peak fitting). Even in this case, $K$ is less than one third of the decay constant of $^{209}$Pb ($\simeq 3.6\times10^{-3}$~min$^{-1}$). For HG3, the value of $K$ obtained by Bayesian inference for the 552~nm wavelength bin is larger than that for the 574~nm bin. The difference is more pronounced when the intensities of E$_\text{C}$ and E$_0$ are determined by fitting the individual spectral components. Possible origins of these deviations are discussed in section~\ref{sec:42}.
\begin{table}
\caption{\label{table:34_1} Discrepancies between observed halving times for Pb\textit{V}$^{-}$ C transition ZPL and Pb\textit{V}$^{0}$ candidate ZPL to the half-life of $^{209}$Pb evaluated as exponential shift $K$. Bayesian inference was applied to the intensity in 1~nm wavelength bins (Fig.~\ref{fig:pb_decrease}), whereas the second analysis used the intensities extracted by iterative peak fitting (Fig.~\ref{fig:34_3}).}
\begin{ruledtabular}
\begin{tabular}{rcccc}
$K$ ($10^{-3}$~min$^{-1}$) & HG3 Pb\textit{V}$^-$ & HG3 Pb\textit{V}$^0$ C. & HG4 Pb\textit{V}$^-$& HG4 Pb\textit{V}$^0$ C. \\
 \hline
Bayesian inference & $0.887^{+0.012}_{-0.016}$ & $0.767\pm0.027$& $-0.028^{+0.092}_{-0.098}$ &$0.242^{+0.099}_{-0.102}$\\
Iterative peak fitting & $0.998^{+0.034}_{-0.035}$ &$0.60^{+0.13}_{-0.14}$ &$0.10^{+0.16}_{-0.18}$ &$0.71^{+0.50}_{-0.77}$

\end{tabular}
\end{ruledtabular}
\end{table}

Measurements after the depletion of the majority of implanted $^{209}$Pb impurities are included in Supplemental Materials section~\ref{sec:s51}. These confirm that the remaining lines $\text{o}_{\text{1}}$ at $\sim$560~nm, $\text{o}_{\text{2}}$ at $\sim$580~nm and $\text{o}_{\text{3}}$ at $\sim$599~nm are part of the constant component and therefore not related to Pb impurity emitters, while the five peaks between 619 and 668~nm are observed both within and outside of the ion implantation area. It is probable that the o-category peaks are signatures of defects created by ballistic damage to the diamond lattice following implantation, while the high wavelength quintuplet is a side-effect of the furnace annealing process at temperatures exceeding 1100~$^\circ$C modifying the surface of the diamond.

\section{Discussion}
\label{sec:40}
The following discussion assesses the interpretation of the fluorescent lines in Fig.~\ref{fig:30} and Table~\ref{table:30}. Several properties of the fluorescence lines $\text{E}_\text{0}$, $\text{E}_\text{A}$, $\text{E}_\text{B}$,  $\text{U}_\text{1}$, and $\text{U}_\text{2}$ in Table~\ref{table:30} are compared for the assignment of their origins. The rPL measurements show a decrease in the intensities of E$_\text{A}$, E$_\text{C}$ and E$_0$ and of the broad band containing the f-category peaks as the implanted $^{209}$Pb decays. A decrease is also observed in the spectral region where E$_\text{B}$ and U$_2$ overlap. The interpretations are substantiated by considerations drawn from the structural formation yields observed in EC, the estimation of the Debye-Waller factors based on PL measurements, and consideration of the generally reported properties of group-IV defects in literature.

This discussion is complemented by detailed secondary observations regarding important methodologies in this work, specifically the preparation of diamond samples with Pb\textit{V}$^0$ candidate fluorescence, the interpretation of changing site fraction yields, and the possible causes of inconsistencies in the rPL series measurements on sample HG3.

\subsection{Classification of Fluorescent Lines in Pb:Diamond Spectrum}
\label{sec:41}

Comparing observations to the available literature, $\text{E}_\text{0}$ should be considered for further investigation as a potential ZPL of the Pb\textit{V}$^0$ colour centre. Most significant are the energy values of the optical transitions found in the PL experiments and their correspondence to a number of DFT predictions. Assessment of the contribution of the Jahn-Teller effect in DFT calculations for the neutral group-IV colour centres by Ciccarino and Englund et al. placed the ZPL of Pb\textit{V}$^0$ at $E=2.216$~eV and the spin-orbit corrected ZPL of Pb\textit{V}$^0$ at $E=2.170$~eV \cite{Ciccarino2020}, values within $0.07$~eV of the observed peak $E_{\text{E}_\text{0}}=2.157$~eV. A study by Qui et al. also predicted an approximate red-shift between the Pb\textit{V}$^-$ and Pb\textit{V}$^0$ ZPL to be $\sim$0.05~eV~\cite{Qiu2026}, which is comparable to the observed $\Delta_{\text{RS}} E = E_{\text{E}_\text{C}}-E_{\text{E}_\text{0}} = 0.088\pm0.004$~eV.

On the other hand, following ab initio calculations for the Pb\textit{V}$^-$ state and Jahn-Teller calculations for the Pb\textit{V}$^0$ state by Thiering and Gali, the corresponding red-shift between their predicted ZPL energies evaluates to $\Delta_{\text{RS}} E=2.40-2.21=0.19$~eV~\cite{Gali2018,Gali2019}, a considerably larger value than the red-shift between the Pb\textit{V}$^-$ ZPL and that of the Pb\textit{V}$^0$ candidate. Such a red-shift from the Pb\textit{V}$^-$ C transition would place a line at $\sim$603.3~nm, but the only peak observed near this value is the ballistic defect o$_3$. Furthermore, the Englund and Gali groups independently estimated the ZPL of the Pb\textit{V}$^-$ C transition at roughly $520$~nm, rather than at $\sim$552 nm as typically reported~\cite{Trusheim2019,Gali2018}, while the Qui group estimated this ZPL at $\sim$495~nm~\cite{Qiu2026}. These irregularities between predictions are likely owed to variations in the methodologies used by these authors, and the natural limitations of DFT may have led to inconsistencies with the experimental observations. Nonetheless, the energy of the E$_0$ peak is well within the range determined by the margin of error for these predictions.

Regarding the structural properties of the emitter, literature on the neutral Si\textit{V}$^0$ has suggested that the Debye-Waller factor of the neutral group-IV colour centres would be as high or even higher than that of the negatively charged states, as could possibly be expected from the retention of the $D_\text{3d}$ symmetry~\cite{Green2017,Edmonds2008}. The EC measurements show that a substantial fraction of the implanted Pb occupies bond-centred sites. Including additional sites corresponding to higher-order vacancy complexes, such as Pb\textit{V}$_2$ or Pb\textit{V}$_3$, does not improve the fits. Upon annealing at 1100~$^\circ$C, the intensity of E$_\text{C}$ decreases by approximately 30\%, while that of E$_0$ increases by a comparable number of counts (Fig.~\ref{fig:32_1}a). One could thus envisage a conversion of Pb\textit{V}$^-$ to Pb\textit{V}$^0$. Since such a change in charge state would leave the Pb atom on the same bond-centred site, one would expect little or no change in $f_{\text{BC}}$, in agreement with the EC results. The PL and EC results therefore favour this interpretation. There is, however, no simple way of estimating from the intensity of E$_0$ what fraction of the implanted Pb would have to form another complex to account for this line. Depending on the relative brightness and optical activation efficiencies of the two emitters, which are unknown, this fraction could be below the detection limit of EC.

The rPL results also support a Pb-related origin of E$_\text{A}$. In the case of E$_\text{B}$, the overlap with U$_2$ makes it difficult to establish to what extent each of the two peaks contributes to the decrease in intensity observed around 541~nm. The relatively low intensities of E$_\text{A}$ and E$_\text{B}$ also make it difficult to establish whether they originate from the same defect as E$_\text{C}$. These peaks are plausibly attributable to the A and B transitions of Pb\textit{V}$^-$, as the linewidths $\Delta_{\text{FWHM}}$ of $\text{E}_\text{A}$, $\text{E}_\text{B}$ and $\text{E}_\text{C}$ are in close agreement at $\sim$0.013~eV. Additionally, they are not classified as single-phonon components of the PSB because of the high anti-Stokes effects which would be required to place them at energies greater than $E_{\text{E}_\text{C}}$. If E$_\text{A}$ and E$_\text{B}$ correspond to the A and B transitions of Pb\textit{V}$^-$, their energy separation should equal the ground-state splitting, whereas the separation between E$_\text{A}$ and E$_\text{C}$ should equal the excited-state splitting~\cite{bradac2019quantum}. The former, $0.019\pm0.002$~eV, is in good agreement with the calculated ground-state splitting of 0.0181~eV (4385~GHz). The latter, $0.072\pm0.004$~eV, is considerably larger than the calculated excited-state splitting of 0.0286~eV (6920~GHz)~\cite{Gali2018}. From the ground-state splitting $\Delta E_{g2}$ one would expect the D transition of Pb\textit{V}$^-$ at about 557~nm, i.e.~well within the width of f$_1$, which is centred at 558.2~nm and is about three times as broad as E$_\text{C}$.

Measurements on single emitters have shown that one and the same defect can emit at 552.1 and 556.8~nm, very close to E$_\text{C}$ and f$_1$, respectively~\cite{Tchernij2018}. This supports the association of f$_1$ with Pb\textit{V}$^-$. A common origin with E$_\text{C}$ is expected for a phonon replica, but equally so for the D transition, which may thus contribute to f$_1$ in addition to the phonon sideband. Emission at about 539~nm, close to E$_\text{B}$, has also been suggested to originate from the same defect, lending support to the tentative assignment of E$_\text{B}$ to the B transition of Pb\textit{V}$^-$~\cite{Tchernij2018,Tchernij2021}.

The estimate of the Debye-Waller factor of Pb\textit{V}$^-$ given in section~\ref{sec:32} is subject to some uncertainty, in particular regarding the integrated intensity of the broad multiphonon band. Given the relatively large linewidths at room temperature, possibly further increased by implantation-induced strain~\cite{VANWIJK2025119928}, overlap with other lines may also affect this estimate.

The peaks f$_1$ to f$_5$ are considered as possible single-phonon contributions to the sideband. Other Pb-related defects, e.g.~those giving rise to the U-category lines, may also contribute. The amplitude of f$_5$ also increases upon annealing from 900 to 1100~$^\circ$C, although considerably less than that of E$_0$. Normalising both amplitudes to that of E$_\text{C}$ yields an increase by a factor of about 2 for f$_5$ and 11 for E$_0$ (Table~\ref{table:s5}). The assignment of f$_5$ to the phonon sideband of the Pb\textit{V}$^0$ candidate is therefore tentative.

U$_1$ (525.1~nm) is close to some of the calculated positions of the C transition of Pb\textit{V}$^-$ discussed above, but was too weak to investigate further. U$_2$ (542.3~nm) is already quite prominent relative to E$_\text{C}$ after annealing at 600~$^\circ$C. Its intensity relative to that of the neighbouring E$_\text{B}$ line, however, decreases considerably on increasing the annealing temperature from 900 to 1100~$^\circ$C. This difference in annealing behaviour, together with the energy separations discussed above, makes an assignment of U$_2$ to the A or B transition of Pb\textit{V}$^-$ unlikely and suggests that U$_2$ is due to another Pb-related defect.

A weak line at about 718~nm in HG2 (Fig.~\ref{fig:s40b}) under 532~nm excitation is observed, close to the 715~nm line previously reported in Pb-implanted diamond~\cite{Tchernij2021,Iwasaki2025}. Whether the 718~nm line is itself related to Pb remains open.

\subsection{Optical Activation, Lattice Site Fractions and rPL Halving Times}
\label{sec:42}

First, the most prominent $\text{E}_\text{0}$ emission was observed in sample HG2 after annealing at 1100~$^\circ$C. However, E$_0$ was also observed in samples HG1, HG3 and HG4 annealed in a quartz tube furnace.
Differences in surface termination may affect the charge state of near-surface colour centres, as reported for Si\textit{V}$^0$~\cite{Zhang2023,li2025}.
Such effects may be particularly relevant for samples HG3 and HG4, in which the Pb atoms were implanted at a lower energy and are therefore closer to the surface (Fig.~\ref{fig:s23_1}).

Secondly, if the increase in $f_{\text{S}}$ upon annealing were mainly due to Pb atoms moving from bond-centred to substitutional sites, one would expect a corresponding decrease in $f_{\text{BC}}$. As can be seen in Fig.~\ref{fig:31}i-j, $f_{\text{BC}}$ changes comparatively little. The fitted site fractions depend, however, on the anisotropy of the $\beta^-$ emission. A defect in the immediate vicinity of a Pb atom may displace it from the ideal substitutional site. Even a defect much further away, between the Pb atom and the surface, may reduce the anisotropy by dechannelling the emitted electron. Annealing out the implantation damage may thus increase the fitted substitutional fraction even if the actual fraction of substitutional Pb remains unchanged.

For comparison, in Ge-implanted diamond the bond-centred fraction was found to decrease substantially already upon annealing at 300~$^\circ$C~\cite{wahl2024structural}. In the case of Pb, this fraction changes little even up to 1100~$^\circ$C. The higher thermal stability of Pb\textit{V} is consistent with recent calculations favouring the split-vacancy configuration for the heavier group-IV impurities~\cite{Gali2026}.

Finally, the results from the rPL series show non-negligible discrepancies between the intensity halving times of the fitted peaks and that of the well-established $^{209}$Pb half-life $t_{1/2} = 3.235$~h, as well as some variation between the peaks themselves. In Table~\ref{table:34_1}, these discrepancies are quantified as exponential shifts $K$; values of $K\approx1\times10^{-3}$~min$^{-1}$ correspond to a significantly reduced rate at which the fluorescent intensity of the Pb\textit{V}$^{-}$ C transition is observed to decrease. The effect of continuous mW-scale power laser exposure of the colour centres, demonstrated in other cases with group-IV defects \cite{Pugliese2025,Cheng2025}, could induce the optical activation of lead emitters over the course of these PL measurements and is possibly responsible for some of the observed $K$ shift. However, for the rPL series of HG3 and HG4, measures were taken to lower laser exposure by spacing out shorter continuous measurements (as described in Supplemental Materials section~\ref{sec:s12}). The smaller value of $K$ for E$_\text{C}$ in HG4 may also be related to the lower activity of $^{209}$Pb at the start of the rPL measurements. As the $^{209}$Pb impurities undergo radioactive decay, either the emitted $\beta^{-}$ electrons or the Cherenkov radiation from these electrons may affect the fluorescence of the remaining lead emitters. In HG3, the difference in $K$ between E$_\text{C}$ and E$_0$ is observed for two lines measured at the same position on the sample and hence for the same implantation fluence. If E$_0$ is indeed the ZPL of Pb\textit{V}$^0$, one could expect the two charge states to respond differently to such changes in the local environment. An increase in the fraction of Pb\textit{V}$^-$ relative to that of Pb\textit{V}$^0$ in the course of the rPL measurements would, in fact, give rise to a larger $K$ for E$_\text{C}$ than for E$_0$, as observed for HG3.

One should, however, be somewhat cautious in interpreting this difference in $K$. In the case of E$_\text{C}$ in HG3, the fit in Fig.~\ref{fig:34_3}c yields a negative value for the constant term ($C\simeq-1430$~a.u.). Requiring $C\geq 0$ gives a considerably poorer fit. It is possible that, even after excluding the initial transient, the decrease in intensity is not strictly exponential. Part of this deviation may then be accommodated in the fit by a negative value of $C$, which in turn may affect the fitted halving time and hence the difference in $K$ between the two lines.

Although the delay $t_{I}$ is the main distinction between samples HG3 and HG4, differences in impurity concentration at the measured locations are still possible between the samples because of two factors. Firstly, some differences in fluence are expected owing to variations in the ion beam conditions between implantations. Secondly, the optimal sample position for measurement, determined by fast $xy$ scans, would not be exactly identical. As a result, the effective implantation fluence or the relative fraction of optically inactive defects at the measurement spot on sample HG3 may have been greater than on sample HG4. In HG4 the activity was already considerably lower at the start of the rPL measurements. This, together with a possibly lower concentration of Pb\textit{V} centres at the position where the PL was measured, may explain a smaller $K$ for E$_\text{C}$ and why a pronounced initial transient in this sample is not observed.

\section{Conclusion}
This work characterises the negatively charged lead-vacancy centre Pb\textit{V}$^{-}$ in diamond and a candidate for the neutral centre Pb\textit{V}$^0$. Already upon implantation at room temperature, a substantial fraction of the Pb atoms occupy bond-centred sites, as determined by electron emission channelling. This indicates that Pb\textit{V} forms in the split-vacancy configuration prior to annealing. Pb\textit{V}$^-$ emission is detectable after thermal treatment at temperatures as low as 600~$^\circ$C, whereas the 574.7~nm line (E$_0$) becomes prominent upon annealing at 1100~$^\circ$C. Both emissions are observed down to a fluence of $10^{10}$~ions~cm$^{-2}$. Radiotracer photoluminescence spectroscopy indicates that several lines whose assignment was previously tentative or disputed are due to Pb-related defects. The spectral lines observed at $\sim$535~nm and $\sim$539~nm have been tentatively assigned to the A and B transitions of the Pb\textit{V}$^-$ colour centre. The EC and rPL results, together with the annealing dependence of the PL, support the tentative assignment of E$_0$ to the ZPL of Pb\textit{V}$^0$.

The proximity of the 574.7~nm line to the ZPL of N\textit{V}$^0$ illustrates the usefulness of radiotracer photoluminescence spectroscopy in this particular case. The time dependence of the PL intensity as the implanted $^{209}$Pb decays provides strong evidence for a Pb-related origin of the 574.7 and 535.1~nm lines. A Pb-related contribution is also observed around 541~nm, where the 539.6 and 542.3~nm lines overlap. In particular, the results point against the previously proposed assignment of the 574.7~nm emission to irradiation-induced N\textit{V}$^0$ centres. With the same isotope one can determine in situ, by electron emission channelling, the lattice sites occupied by Pb at depths of the order of 10~nm, irrespective of whether the defects are optically active.

In view of the opposite changes in the intensities of E$_\text{C}$ and E$_0$ upon annealing, it would be particularly interesting to see whether one can induce such changes reversibly by controlling the charge state of Pb\textit{V}. This would allow more definitive tests of the assignment of E$_0$ to Pb\textit{V}$^0$. High-resolution optical spectroscopy and magnetic resonance could give further insight into the electronic and spin properties of Pb\textit{V}.

\begin{acknowledgments}

We appreciate the support of the ISOLDE Collaboration and technical teams. This work was funded by the Fonds voor Wetenschappelijk Onderzoek, Vlaanderen (FWO, Flanders, G039624N, G089622N, I002619N), by the KU Leuven (IBOF/23/065), by the Portuguese Foundation for Science and Technology (FCT,
2024.00223.CERN (DOI 10.54499/\allowbreak{}2024.00223.CERN), UID/04349/2025 (DOI 10.54499/\allowbreak{}UID/\allowbreak{}04349/\allowbreak{}2025), BD/11398/2022, UIDB/50011/2020 (DOI 10.54499/\allowbreak{}UIDB/\allowbreak{}50011/\allowbreak{}2020), LA/P/0006/2020 (DOI 10.54499/\allowbreak{}LA/\allowbreak{}P/\allowbreak{}0006/\allowbreak{}2020)). The EU Horizon Europe Framework supported ISOLDE beam times through Grant Agreement 101057511 (EURO-LABS).

Project no. 2024.00223.CERN, funded by measure RE-C06-I06nm02 - "Strengthening the funding of International Partnerships in Science, Technology and Innovation" of the Recovery and Resilience Plan (PRR), under the agreement between the Recovery Portugal Mission Structure (EMRP) and the Foundation for Science and Technology (FCT), as intermediate beneficiary.

\end{acknowledgments}

\bibliography{bib}

\clearpage
\onecolumngrid
\setcounter{page}{1}

\renewcommand{\thepage}{\arabic{page}}
\setcounter{section}{0}
\renewcommand{\thefigure}{S\arabic{figure}}
\setcounter{figure}{0}
\renewcommand{\thetable}{S\arabic{table}}
\setcounter{table}{0}
\renewcommand{\thesection}{S\arabic{section}}
\setcounter{section}{0}

\begin{center}
    \large\textbf{Supplemental Materials for: \\ Photoluminescence Spectroscopy and Emission Channelling Investigations into Lead-Related Quantum Emitters in Diamond}
\end{center}

\section{Experimental Setups}
\label{sec:s10}
\subsection{Emission Channelling}
\label{sec:s11}

\begin{figure}[h]
    \centering
    \includegraphics[width=1\linewidth]{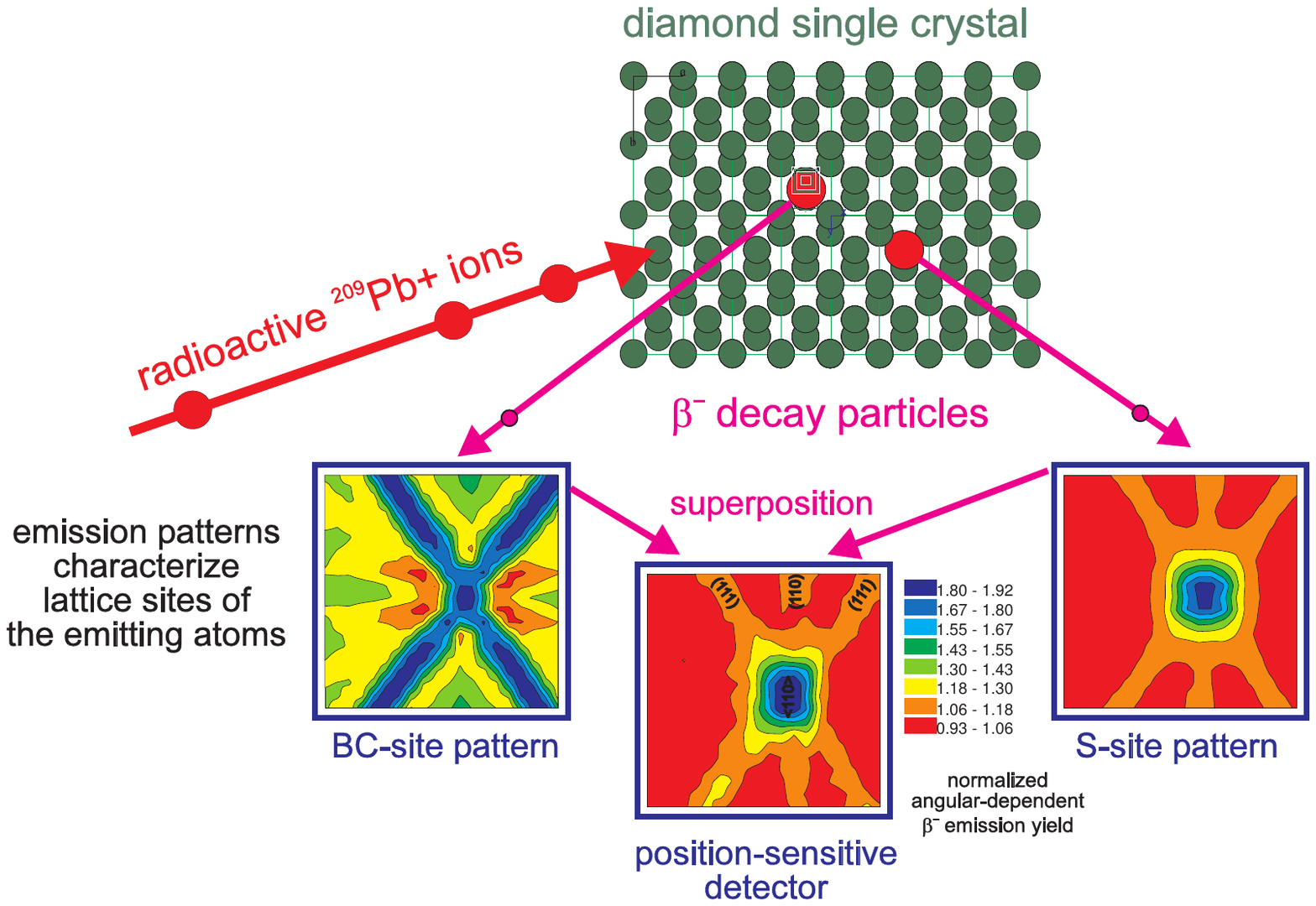}
    \caption{Schematic demonstration of the EC procedure. Radioactive $^{209}$Pb ions are implanted at a 200~\AA~scale depth into the diamond substrate, where they form substitutional and interstitial defects. The $\beta^-$ electrons from the radioactive decay of $^{209}$Pb are channelled along crystallographic axes of the diamond. These electrons are captured on a PSD detector, with the produced channelling pattern being a superposition of the channelled electron yields from distinct defect sites. Rotation of the sample relative to the detector allows for measurements on multiple crystallographic axes, each yielding a distinct set of site patterns for the determination of site fraction yields.}
    \label{fig:s01}
\end{figure}

The principle of EC operation is shown in Fig.~\ref{fig:s01}. The design of the Si-pad detector EC setups used in this work are described in detail in reference~\cite{wahl2013} and their first utilisation in reference~\cite{wahl1997old}. The function of these setups is to provide precise crystallographic axis direction control for the capture of $\beta^-$ electrons emitted from the implanted sample on an Si-pad position-sensitive detector (PSD). The PSD measures the patterns of the detector counts as a function of the angle relative to the axis along which the sample is directed toward the detector. Angular resolution of 0.1$^\circ$ in a $\pm$2.7$^\circ$ range is achieved by the design and placement geometry of the Si-pad detector, which consists of $1.3\times1.3$~mm$^2$ pixels arranged in a 22$\times$22 array and is placed at a distance of 301~mm from the sample. The precise axial direction control of the sample surface is implemented by means of mounting the sample on a high-precision PANMURE goniometer.
The on-line EC setup implements in-situ annealing of the sample by means of a contact heating finger. During implantation, annealing, and measurement of the samples, low pressure of $3\times10^{-6}$~mbar within this setup is maintained by external pumps.

\subsection{Photoluminescence Spectroscopy}
\label{sec:s12}
\begin{figure}[h]
    \centering
    \includegraphics[width=1\linewidth]{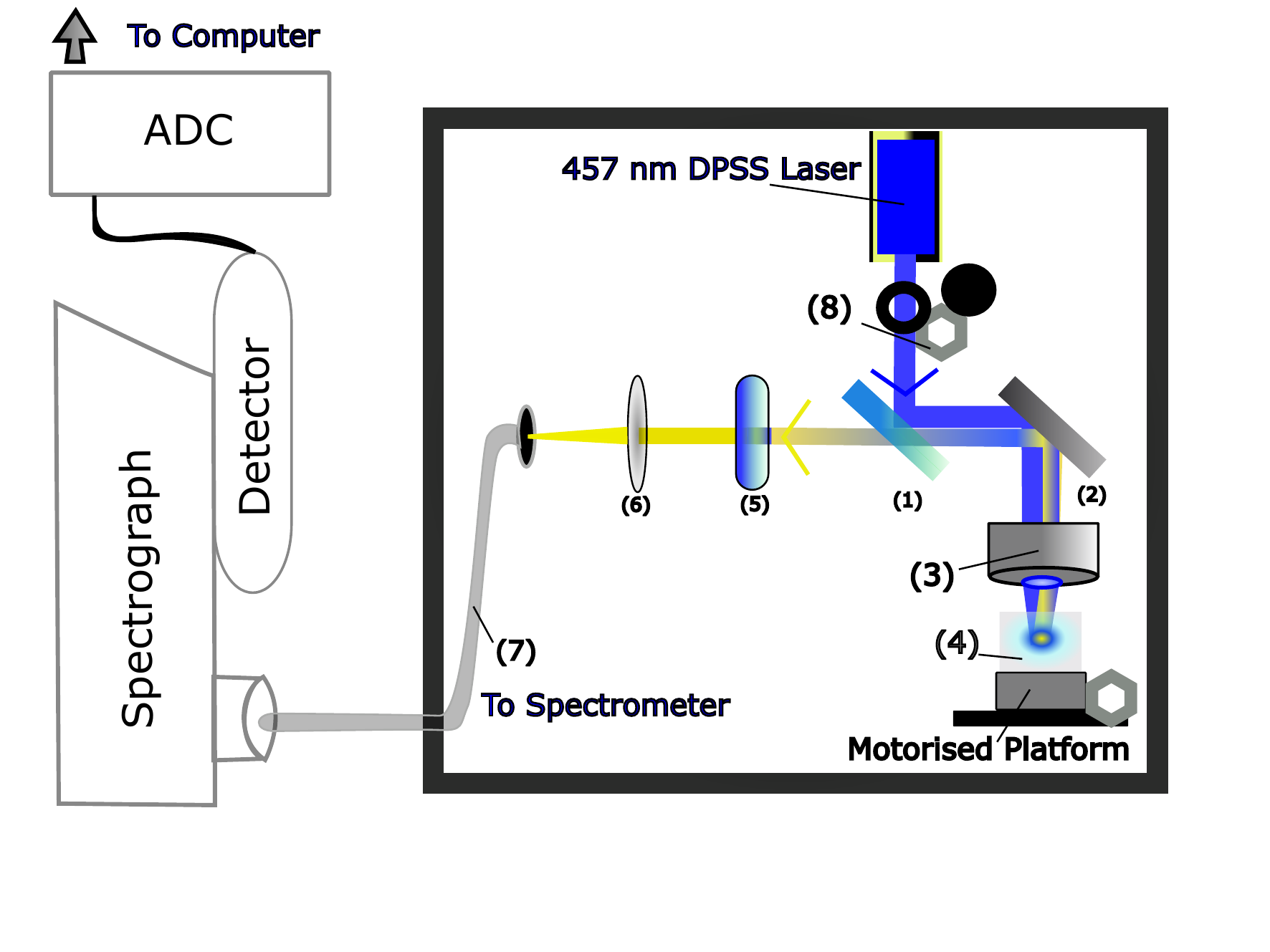}
    \caption{Home-built PL setup with 457~nm excitation wavelength laser. Monochromatic laser light is directed by (1) 470~nm longpass dichroic mirror and (2) dielectric mirror toward (3) high NA microscope objective which focuses the beam to a $\sim$7~$\mu$m diameter spot on the (4) sample, mounted on a combined motorised $xyz$ platform. Fluorescence is collected by (3), separated from reflected laser light by (1) and (5) 460~nm longpass filter, then focused by a (6) chromatically corrected plano-convex doublet lens on the entrance of a (7) multimode optical fibre. Laser excitation during an rPL series is paused by closing the (8) motorised shutter when measurements are not taken.}
    \label{fig:22_1}
\end{figure}

Conventional PL was performed using a setup shown in Fig.~\ref{fig:22_1} equipped with an Andor Solis Shamrock 303i spectrograph and iXon 897 EMCCD camera, while rPL was performed using a setup at the ISOLDE Quantum Photonics Laboratory equipped with a Horiba IHR550 spectrograph and a LN$_2$-cooled Horiba Spectrum ONE CCD3000 detector. Most annealing PL study measurements were done with an Olympus MPLFLN100X, 0.9~NA AIR semiapochromatic microscope objective, and were complemented by PL and rPL measurements performed with an Olympus MPLAPON100X, 0.95~NA AIR apochromatic microscope objective. In other regards, the setups were nearly identical, using a Cobolt 08-DPL 457~nm laser for excitation and combined Thorlabs M30XY/M XY-stage with Thorlabs PDXZ1/M Z-stage for sample position control. The T470lpxr Chroma dichroic mirror was optimally suited for reflection of 457~nm laser light and transmission of fluorescence in the 500:650~nm region, but would create small distortions in the spectra for longer wavelengths. Measurements were taken with operational settings allowing for diffraction-limited spectrometry with a 60~$\mu$m entrance slit, $600$ lines/mm diffraction grating on the spectrograph and 5~mW excitation laser output power. Diagnostics with a power sensor showed that approximately 84\% of the laser beam power is retained from laser aperture to sample.

The rPL methodology and setup were identical to those used in a previous rPL study~\cite{biesmans2026}, with one notable exception. In order to control for the possibility of laser-induced charge state conversion of the Pb\textit{V}$^-$ colour centre as well as other possible increases of optical activity, such as the phenomena observed in other group-IV related defects~\cite{Pugliese2025,Cheng2025}, laser output power was set to 2~mW while continuous exposure was limited to 30\% of the total rPL series duration. This was accomplished by intermittently stopping the laser excitation and fluorescence collection for $T_{\|}=7$~min long pausing periods after each $T=3$~min measurement period with the use of a mechanical shutter, while maintaining the laser at constant power and thereby reducing associated systematic errors. Spectrographic measurements were taken as an average of two measurements at an integration time of $10$~s each, and had to be repeated for three grating positions to cover the entire desired spectral range and through three cycles to ensure experimental fidelity (reduce the impact of sudden outliers, mitigate the consequence of accidental miss-measurements, so forth). In comparison to the conventional PL experiments in the annealing study, acquisition sensitivity was increased at the expense of diffraction-limited spectral resolution by opening the spectrograph entrance slit to 420~$\mu$m. These settings were carefully balanced toward the multiple conflicting needs of the experiment, such as the requirements for strong signals even for the low colour centre concentrations expected at the end-stage of an rPL time-series, desirable spectral resolution, low laser excitation exposure of the defects and sufficient time-resolution for an informative time-correlation fit.

\subsection{Indirect Non-Irradiative Electron-Beam Induced Thermal Annealing}
\label{sec:s13}
For the annealing PL study, an adapted version of the electron-beam annealing method was utilised to safely anneal multiple lead ion-implantation spot sample HG2 to temperatures of 600~$^\circ$C, 900~$^\circ$C and 1100~$^\circ$C. Although most other annealing procedures used in this work were done with either quartz tube furnace annealing or with thermal contact resistive annealing, the e-beam technique utilised here was deemed more appropriate for this sample as it provided significantly higher vacuum conditions than the other methods, reliably reaching chamber pressures of $5\times10^{-7}$~mbar or lower during the annealing process. However, the technique required some adaptation for the purposes of annealing impurity-implanted colour centres for PL studies. Most significantly of all, reliable temperature readout of the annealed sample required reproducible and stable thermal contact to a thermocouple throughout the annealing process. This presented multiple complications, as most conductive materials which are sufficiently malleable to be formed into a low-thermal loss sample container, such as Ta foil, would at such temperatures fuse with diamond to form surfaces of TaC~\cite{Gusev_1996}, and the thermocouple itself would deposit residues on the diamond surface. Not only does this present a significant risk of destruction for the diamond sample during annealing, it reduces the viable interpretation of PL measurements from the sample. Furthermore, the heated electron-producing filament produces vaporised metal particles which could add to the contamination, and though the electrons used by an e-beam annealing technique are not of sufficient energy (typically reaching 1~keV energies at most) to generate defects in diamond, the irradiation by these electrons could cause charge accumulation on the sample surface and affect the charge states of the colour centres as they are annealed.

\begin{figure}
    \centering
    \includegraphics[width=1\linewidth]{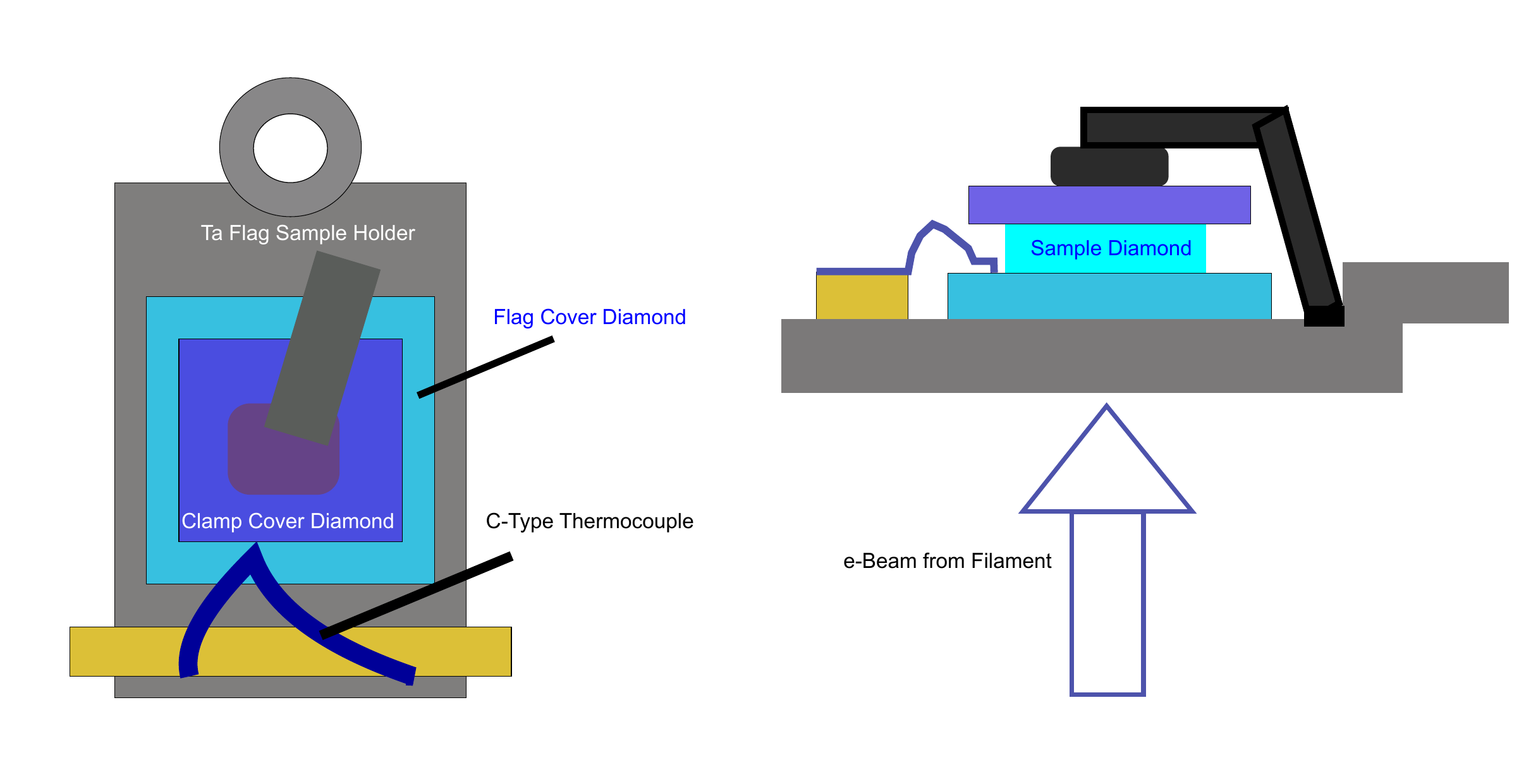}
    \caption{Diagram of top and side-view of annealing sample holder with diamond stack. E-beam is incident on the Ta flag from the opposite side to the diamond stack. The implanted face (and therefore the side where annealing is intended) of the sample diamond is in contact with the flag-side cover diamond, to which the C-type thermocouple is affixed at a point near the sample.}
    \label{fig:s13}
\end{figure}

To solve these potential issues, a non-irradiative, indirect annealing modification was introduced to the technique by creating the annealing diamond stack, shown in Fig.~\ref{fig:s13}. The sample diamond is placed between two other diamonds so that the diamond's face surfaces are completely covered, with the polished faces of the covering diamonds matched to the polished faces of the sample. The diamond stack is placed on a Ta flag sample holder with the diamond covering the implanted face of the sample in contact with the flag, and clamped to prevent any movement. The C-type thermocouple is affixed to this flag cover diamond on the face that is in contact with the sample to provide the optimal accuracy on temperature readouts without direct contact to the sample surface. During operation, the e-beam is directed toward the Ta flag from the opposite side respective to the mounted diamond stack. This configuration, while sacrificing some accuracy to the annealing readout at high temperatures by introducing additional thermal mass and radiative losses, stabilises the thermal contact considerably. Provided the sample diamond is clean and only polished faces between diamonds are in contact, there is no fusing between the diamond layers, and the flag cover diamond becomes part of the flag during formation of the TaC layer, in fact improving thermal contact until it is deemed necessary for replacement. Most importantly, this modification eliminates the deposition of any residues from the filament, blocks all beam electrons from irradiating the sample surface, and provides the complete protection necessary to anneal the diamond sample through thermal induction at high vacuum without any surface contamination.
\section{Sample Preparation}
\label{sec:s20}
The diamond samples in this work were CVD-grown single crystal $\{100\}$ face diamonds purchased from Element Six. Electronic-grade diamond plate samples with low $[N] < 5$~ppb. were used for the PL and rPL studies, where low native N\textit{V} content was crucial to acquire a clean Pb\textit{V} signal. For the EC studies, where native impurity content is not a factor, $[N]<1$~ppm. diamond samples were used instead.
\subsection{Implantation Beam}
\label{sec:s21}
All Pb ion beam production was performed at the general high mass (GHM) and general low mass (GLM) stations, ISOLDE-CERN. For all samples excluding HG2, the process utilised synchrotron 2~Ge\textit{V} proton bombardment of a UC$_\text{x}$ target, followed by laser-induced Pb-resonant ionisation of source products. During implantation of $^{209}$Pb, the proton beam is set at zero current in order to reduce the production of short-lived contaminants, which can otherwise travel with the beam owing to their low surface ionisation energy. In the case of sample HG2, a heated liquid/plasma of stable Pb was used as an ion source instead. The Pb ion beam is passed through electromagnetic mass separation with a resolution of $M/\Delta M \sim 2400$ and directed to the sample through either a narrow-diameter nozzle or collimator ensuring finite-sized monoisotopic Pb implantation spots. Beam incidence angle and spot position on the on-line setup is controlled through mounted sample rotation with a high-precision goniometer, and consistently set to direct the beam incident on a high-surface area face at $17^\circ$ to the $\langle 100\rangle$ plane direction during implantation.

\subsection{SRIM Implantation Depth Profile}
\label{sec:s24}
\begin{figure}
    \centering
    \includegraphics[width=1\linewidth]{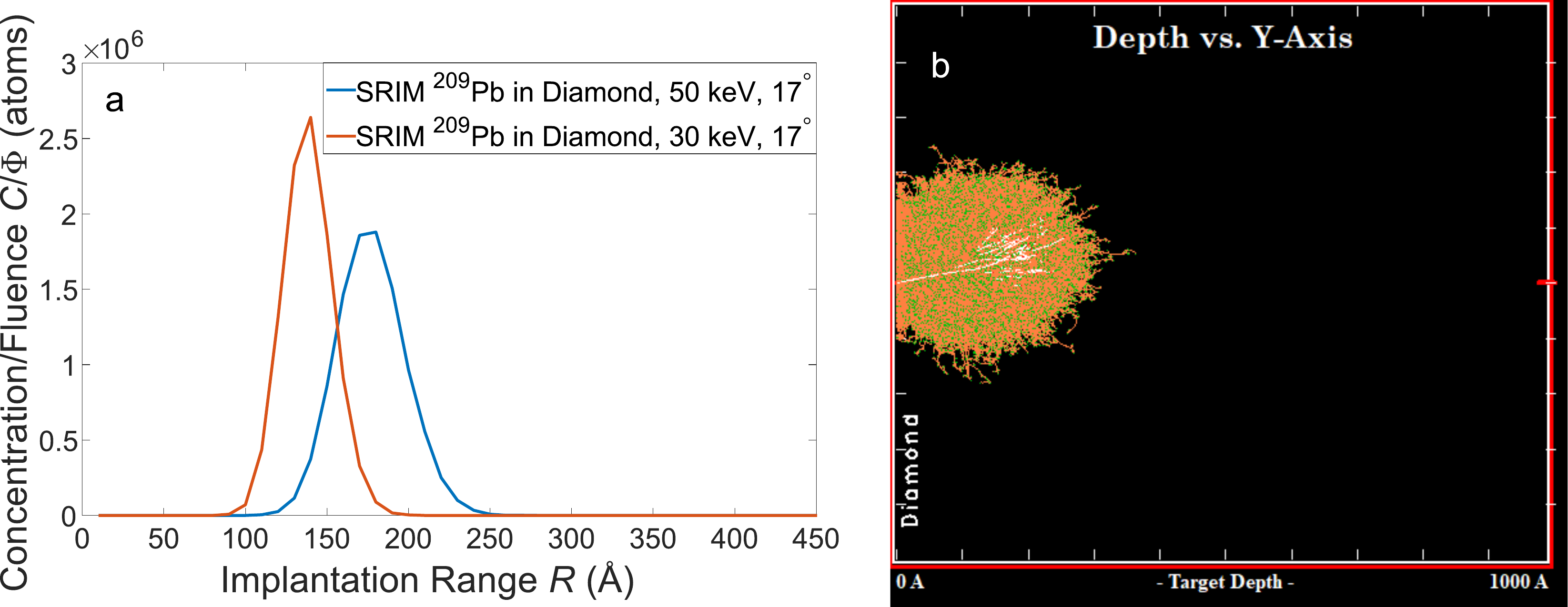}
    \caption{SRIM simulations of $^{209}$Pb ion implantation in diamond at 17$^\circ$ angle as (a) ion implantation range for 30~keV and 50~keV and (b) lateral straggling in the 50~keV case.}
    \label{fig:s23_1}
\end{figure}

Full-cascade Stopping Range of Ions in Matter 2011, version 2011.00.0069~\cite{SRIMZIEGLER} simulations of the typical 30~keV and 50~keV Pb implantation profiles are available in Fig.~\ref{fig:s23_1}. The implantation range $R$ for these cases were 134~\AA~with a straggle of 15~\AA~ and 172~\AA~with a straggle of 24~\AA, respectively. It is possible that as the rPL samples were implanted at 30~keV, in contrast to the annealing study sample at 50~keV, the shallower implantation depth has affected the relative content of the Pb\textit{V}$^0$ candidate colour centre.

\section{Photoluminescence Spectroscopy Contrast Maps}
\label{sec:s30}
The procedure of PL $xy$ contrast maps such as Fig.~\ref{fig:21} allows for the localisation of colour centre implantation spots on samples where the areas of implantation are significantly smaller than the dimensions of the sample, to consistently measure on comparable points between multiple spots, and even on comparable points on the same spot between multiple annealing steps, for the sake of the most informative exploration of the effect of varying implantation conditions and annealing temperatures.

\begin{figure}
    \centering
    \includegraphics[width=1\linewidth]{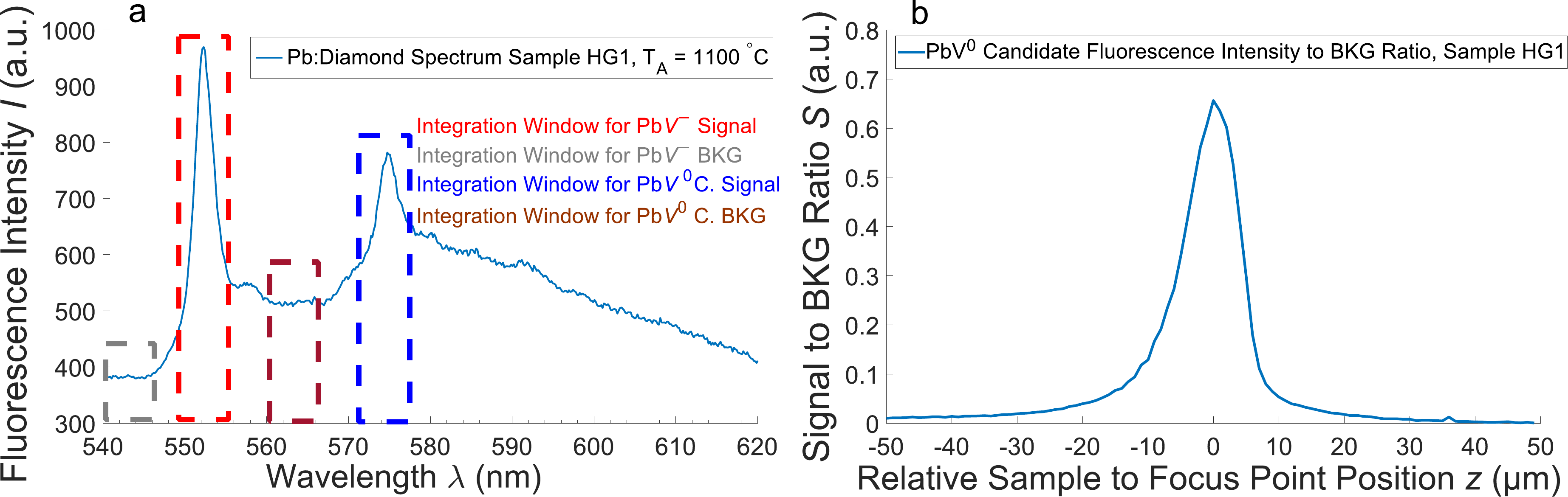}
    \caption{(a) Confirmation of the presence of Pb\textit{V}$^-$ and Pb\textit{V}$^0$ candidate on sample HG1 after T$_\text{A}=1100$~$^\circ$C annealing in quartz tube furnace for $t_\text{A}=1$~h. For the purposes of $xy$ contrast maps and $z$ depth scans, example integration windows for signals and backgrounds are shown, however typical background integration for Pb\textit{V}$^-$ scans is taken at lower wavelengths without the presence of the U$_2$ spectral line. (b) Depth scan indicating the binned intensity of the Pb\textit{V}$^0$ candidate signal at 574.7~nm in ratio to the background, evaluated as $S=(I_{\text{peak}}-I_\text{BKG})/I_\text{BKG}$ as a function of the sample position $z$ coordinate relative to the focal point at $z=0$. The sharp peak of the signal-to-background ratio at the focal point demonstrates the ion-implanted property of the corresponding quantum emitter.}
    \label{fig:s22_1}
\end{figure}

To produce such an $xy$ map, a raster PL scan of the entire surface of the sample is performed during which two intensity values are calculated from binning over two distinct wavelength ranges: $I_{\text{peak}}$, the intensity measured in the wavelength range of the chosen colour centre, and $I_{\text{BKG}}$, the intensity measured in a wavelength range lower than the chosen peak, where the selected colour centre fluorescence is not observed. To a close estimation, the difference $I_{\text{peak}}-I_{\text{BKG}}$ constitutes the signal of the colour centre and the value $S=(I_{\text{peak}}-I_{\text{BKG}})/I_{\text{BKG}}$ is a close approximation of the colour centre signal to fluorescent background ratio. The value of $S$ is plotted on each point of the raster scan, and the resulting heat map shows the contrast between sites where the colour centres can be located versus the non-implanted regions of the substrate. For the sake of accuracy, the raster scan is automatically corrected in focus to adjust for the $yz$ gradient of the sample, while the $xz$ gradient was determined to be negligible. This procedure can also be performed in a stepping scan on the piezo Z-stage, producing a depth scan that signifies the near-surface implanted nature of the emitter. Fig.~\ref{fig:s22_1} demonstrates the evaluation of $S$ on the Pb:diamond spectrum measured on sample HG1 together with a depth scan diagnostic of $S$ as a function of the $z$ position of the sample surface relative to the point of laser spot focus.

\begin{figure}
    \centering
   \includegraphics[width=1\linewidth]{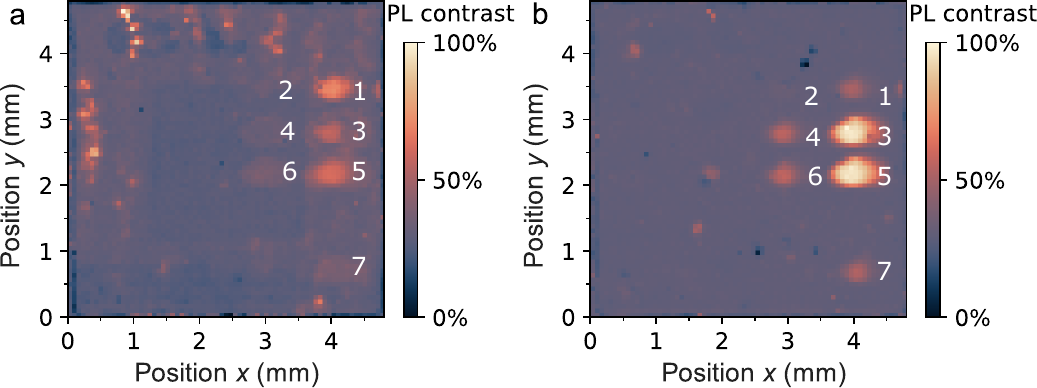}
  \caption{Intermediate PL $xy$ contrast maps ($S(\frac{\text{549 - 555 nm}}{\text{527 - 533 nm}})$) of sample HG2 (a) after 600~$^\circ$C annealing and (b) after 900~$^\circ$C annealing. The emergence of room-temperature implanted spots 5-7 is observed at T$_\text{A}=600$~$^\circ$C. Annealing at T$_\text{A}=900$~$^\circ$C increases the signal at $\Phi=10^{13}$~ions~cm$^{-2}$ spots 3 and 5 above that of the T$_\text{I}=800$~$^\circ$C implanted $\Phi=8.3\times10^{11}$~ions~cm$^{-2}$ spot 1.}
    \label{fig:s30}
\end{figure}

Throughout the annealing study, PL $xy$ contrast maps on sample HG2 were taken before and after each annealing step in order to determine the location of the Pb implantation spots and to ascertain their optical activation. These $xy$ maps set the wavelength binning range for $I_{\text{peak}}$ as 549~-~555~nm to integrate the signal of the Pb\textit{V}$^-$ C transition ZPL and for $I_{\text{BKG}}$ as 527~-~533~nm to evaluate the background at wavelengths before the presumed A transition ZPL. The first and last maps are shown in Fig.~\ref{fig:21}, while the intermediate annealing step maps are shown in Fig.~\ref{fig:s30}. The first and intermediate maps were obtained with microscope objective Olympus MPLFLN100X, identifying fluorescence on high-temperature implantation spots 1-4 before additional annealing and 5-7 after annealing to 600~$^\circ$C. The final map, shown in Fig.~\ref{fig:21}b, was measured with microscope objective Olympus MPLAPON100X, as this change was necessary to locate and measure low fluence ($\Phi=10^{10}$~ions~cm$^{-2}$) spots 8, 9 and 10. Though spot 11 is not clearly visible on this map, a weak Pb\textit{V} spectrum was observed there as well. Maps in Fig.~\ref{fig:21}a and Fig.~\ref{fig:s30} were measured with 5~mW input laser power at 10~s exposure time with step-width determined map resolution of $67.6$~$\mu$m in a 71$\times$71 raster grid covering the entire 4.7$\times$4.7~mm$^2$ area of the surface of sample HG2. Map Fig.~\ref{fig:21}b was measured with the same input laser power and exposure time with a resolution of $77.7$~$\mu$m in a 61$\times$61 raster grid.

\begin{figure}
    \centering
    \includegraphics[width=1\linewidth]{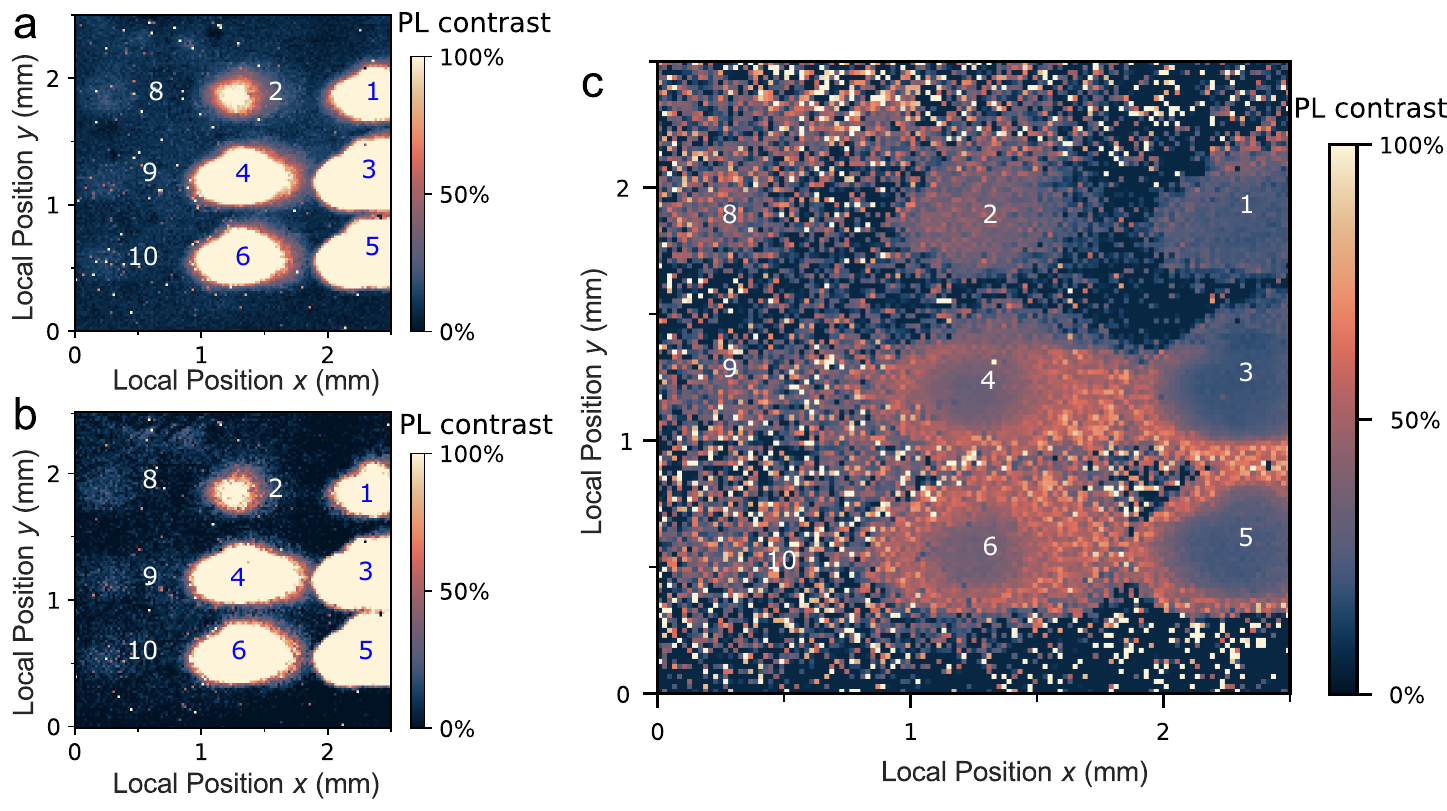}
    \caption{PL $xy$ contrast maps measured with increased resolution on a subregion of sample HG2 covering spots 1-6 and 8-10, with (a) Pb\textit{V}$^-$ scan and (b) Pb\textit{V}$^0$ candidate scan. The implantation locations of these colour centres are identical to micron precision. (c) Point by point ratio between Pb\textit{V}$^0$ candidate and Pb\textit{V}$^-$ contrast maps. Indication of higher Pb\textit{V}$^0$ candidate intensity relative to Pb\textit{V}$^-$ intensity on the outer areas of implantation of high-fluence spots, where colour centre concentration is expected to be lower, but relative optical activation may be higher.}
    \label{fig:s31a}
\end{figure}

It was also noted in the results of the annealing study and the effect of the variation of fluence on the ratio of Pb\textit{V}$^0$ candidate ZPL intensity to Pb\textit{V}$^-$ C transition ZPL intensity that the Pb\textit{V}$^0$ candidate appeared to be less pronounced relative to Pb\textit{V}$^-$ in the case of implantation spots with fluences of $\Phi=$10$^{13}$~ions~cm$^{-2}$. To assess this further, two PL $xy$ contrast maps were obtained on $2.5\times2.5$~mm$^2$ area subregion of the sample which include spots 1-6 and 8-10. The first of these maps uses the same binned wavelength ranges as the maps in Fig.~\ref{fig:s30} to show the signal-to-background ratio $S$ of the Pb\textit{V}$^-$ colour centres, but the second instead uses a signal wavelength range of 571~-~577~nm and background wavelength range of 557~-~563~nm to calculate $S$ of the Pb\textit{V}$^0$ candidate. When these maps are adjusted to a common $S=0$ floor and a point-by-point ratio of $S(\text{Pb\textit{V}}^0)/S(\text{Pb\textit{V}}^-)$ is evaluated, the result shown in Fig.~\ref{fig:s31a} yields the higher ratios on the outer areas of implantation on spots 1, 3, 4, 5 and 6 compared to the inner region, and generally higher ratios for spots 1, 4 and 6, with implantation fluences of approximately $10^{12}$~ions~cm$^{-2}$, than for the 10$^{13}$~ions~cm$^{-2}$ fluence spots 3, 5. The sole $10^{11}$~ions~cm$^{-2}$ fluence spot 2 appears to have slightly higher contrast in the inner region of implantation. The ratio on the low fluence $10^{10}$~ions~cm$^{-2}$ spots 8-10 could not be determined distinctly, as the fluctuations in $S$ are comparable to the values of $S$ themselves.

\section{Dependence of Fluorescence Emission on Laser Excitation Wavelength}
\label{sec:s40}
\begin{figure}
    \centering
    \includegraphics[width=0.8\linewidth]{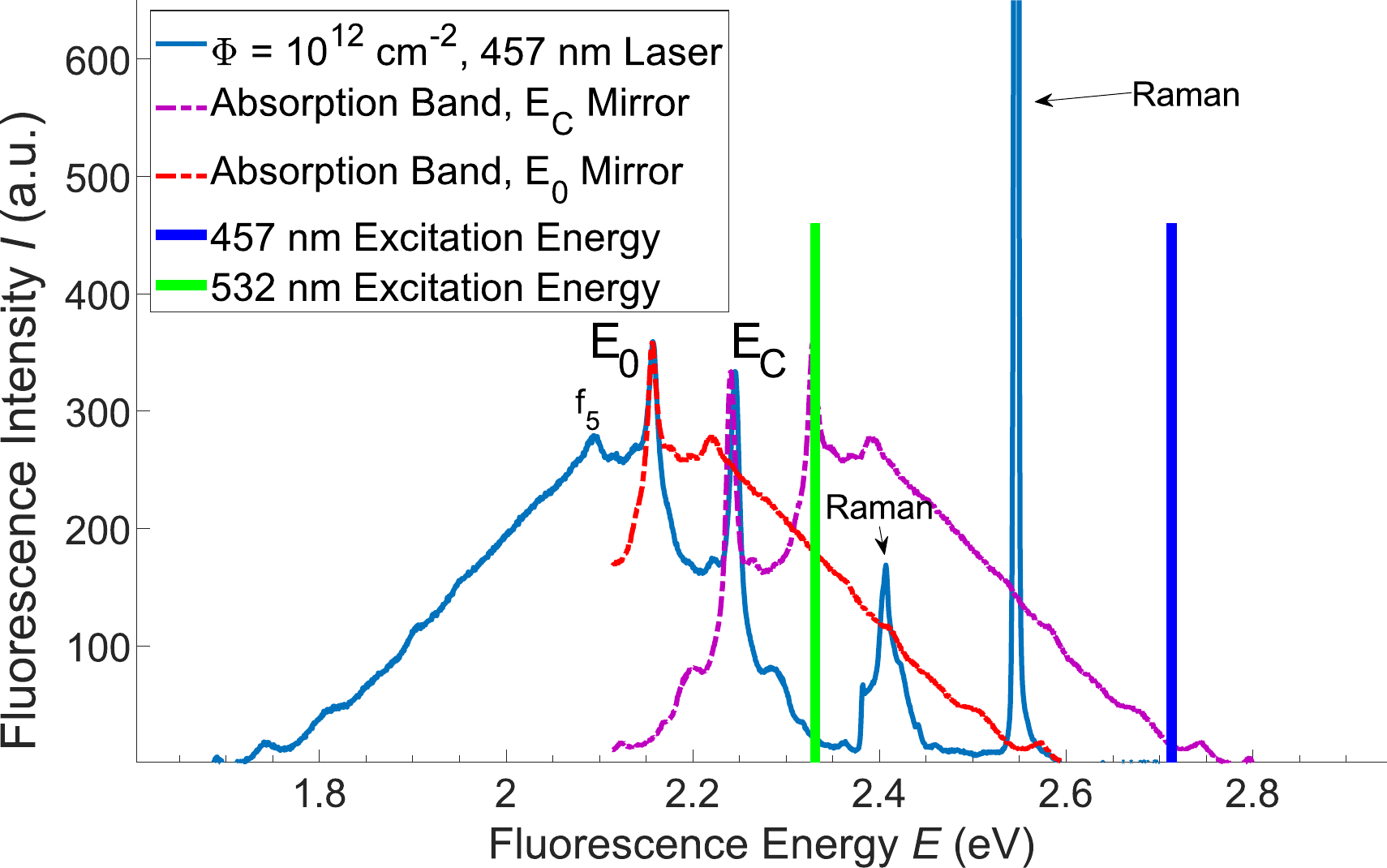}
    \caption{Projected absorption band of the Pb\textit{V} spectrum measured with 457~nm laser wavelength, naively mirrored to peaks E$_\text{C}$ and E$_\text{0}$ without partial separation. 1st order Raman lines have been removed for visual clarity. The energy of the 457~nm wavelength laser falls outside the range of the projected absorption bands. Measurements were performed with 5~mW input laser power.}
    \label{fig:s40a}
\end{figure}

\begin{figure}
    \centering
    \includegraphics[width=0.8\linewidth]{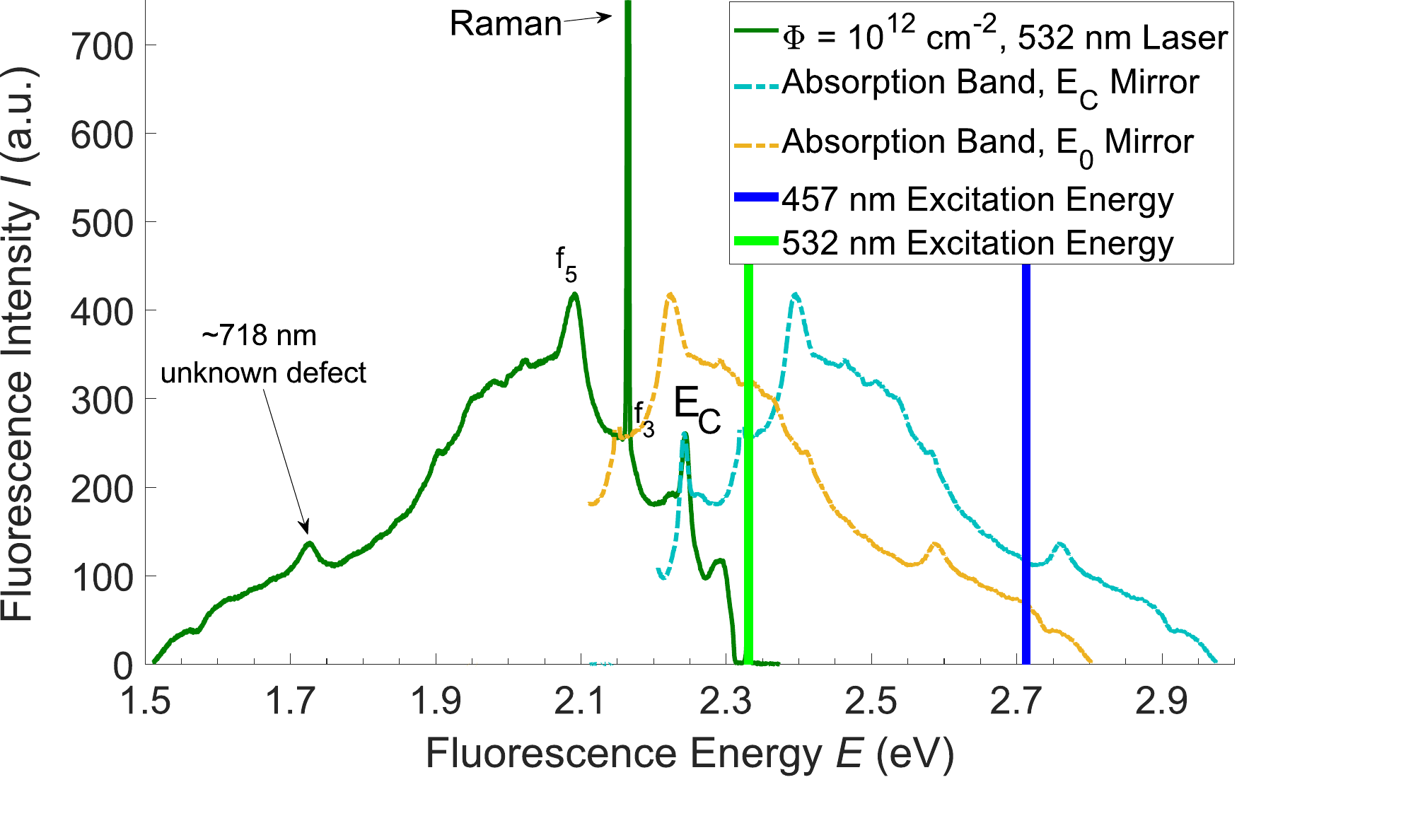}
    \caption{Projected absorption band of the Pb\textit{V} spectrum measured with 532~nm laser wavelength, naively mirrored to peaks E$_\text{C}$ and E$_\text{0}$ without partial separation. Relative to the ZPLs, the PSBs and the prominent features at 2.221~eV, 2.154~eV and 2.094~eV appear to be significantly more intense while the Pb\textit{V}$^0$ candidate ZPL at 2.157~eV cannot be distinguished. The higher intensity compared to Fig.~\ref{fig:s40a} is partly due to the higher laser power used in this measurement (12~mW).}
    \label{fig:s40b}
\end{figure}

On the basis of the known Franck-Condon principle, the laser excitation wavelength used for the PL and rPL experiments in this work appears to be well outside the absorption band of the observed Pb\textit{V} spectrum. This is demonstrated in Fig.~\ref{fig:s40a}, where the excitation laser wavelengths 457~nm (at 2.713~eV) and 532~nm (at 2.331~eV) are overlaid on the hypothetical absorption bands for the observed spectrum measured with 457~nm wavelength laser excitation. The expected absorption spectra are shown as mirrors in the eV axis to the energy values of the Pb\textit{V}$^-$ and Pb\textit{V}$^0$ candidate ZPLs, though for the sake of simplicity the absorption spectrum is not partitioned by colour centre origins. Accepting that energy ranges exceeding the mirrored E$_\text{0}$ peak are valid estimates of the Pb\textit{V}$^0$ candidate's absorption band, the 532~nm laser should be in an acceptable region for absorption, in contrast to the 457~nm laser which would seem to be in a region where the absorption band is at its weakest. This observation is even more valid for the Pb\textit{V}$^-$ mirror band, where the 532~nm laser wavelength matches the f$_3$ PSB feature of the Pb\textit{V}$^-$ spectrum; it's worth repeating that this PSB feature, which is likely a single-phonon mode, is observed without the Pb\textit{V}$^0$ candidate at lower annealing temperatures. However, comparing these spectra with those measured using 532~nm wavelength laser excitation presents a surprising alteration of the spectral composition. Reviewing Fig.~\ref{fig:s40b}, it appears that the laser wavelength more closely matching the presumed absorption sideband increases emission to the PSB, while the emission into the ZPLs appears to be diminished.

\begin{figure}
    \centering
    \includegraphics[width=1\linewidth]{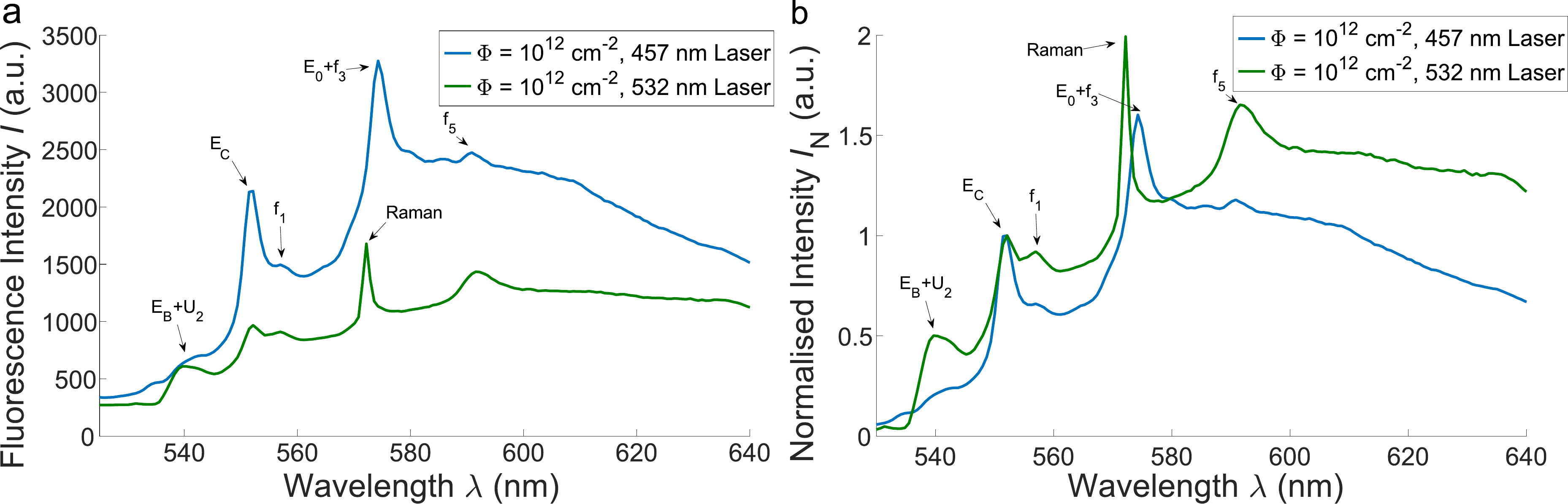}
    \caption{Comparison of spectra taken with 457~nm to 532~nm wavelength laser excitation on a $\Phi=10^{12}$~ions~cm$^{-2}$ implantation fluence spot with input laser power at 5~mW. Approximate losses from laser aperture to sample were 17\% for both lasers. a.) Direct comparison of the spectra measured. b.) Spectra normalised by the intensity of the E$_\text{C}$ peak at 552.4~nm.}
    \label{fig:s40c}
\end{figure}

In order to carefully compare the selection of the excitation wavelength, the measurements were repeated in conditions where the laser power on sample would be maximally similar between the two lasers. The result of this comparison on a $10^{12}$~ions~cm$^{-2}$ implantation fluence spot is seen in Fig.~\ref{fig:s40c}, where it is nonetheless observed that the total intensity of the fluorescence emission is significantly weaker in the case of the 532~nm wavelength laser than in the case of the 457~nm wavelength laser. Moreover, normalising the emission spectra by the intensity of the E$_\text{C}$ peak presents a very clear contrast between the E$_\text{0}$ peaks in these measurements: while prominent in the case of the 457~nm laser measurement, it is completely indiscernible in the 532~nm laser measurement beneath the PSB and the first order Raman scattering line, the latter having been deliberately reduced with the use of a linear polariser in these PL measurements for the sake of this comparison.

The greatly increased relative intensity of the f$_1$, f$_5$ and surprisingly E$_\text{B}+\text{U}_\text{2}$ peaks is also noteworthy, though in the case of the latter it is difficult to ascertain which contribution is affected. As there are other indications that U$_\text{2}$ originates from another lead-related emitter, it is possible that this defect couples with 532~nm excitation more strongly than with 457~nm excitation. In Fig.~\ref{fig:s40c}b, both spectra are normalised to the intensity of E$_\text{C}$. The fact that f$_1$ and f$_5$ are then more prominent for 532~nm excitation may likewise be due to contributions from other optical transitions or other Pb-related defects.

The overall PL intensity, on the other hand, is higher for 457~nm excitation, even for comparable laser powers at the sample (Fig.~\ref{fig:s40c}a). At the higher photon energy one may also excite the centres via bound exciton states, as proposed for Si\textit{V}$^0$~\cite{Zhang2020}.

\section{Details on Emission Channelling Analysis}
\label{sec:s80}
\begin{figure}
    \centering
    \includegraphics[width=0.5\linewidth]{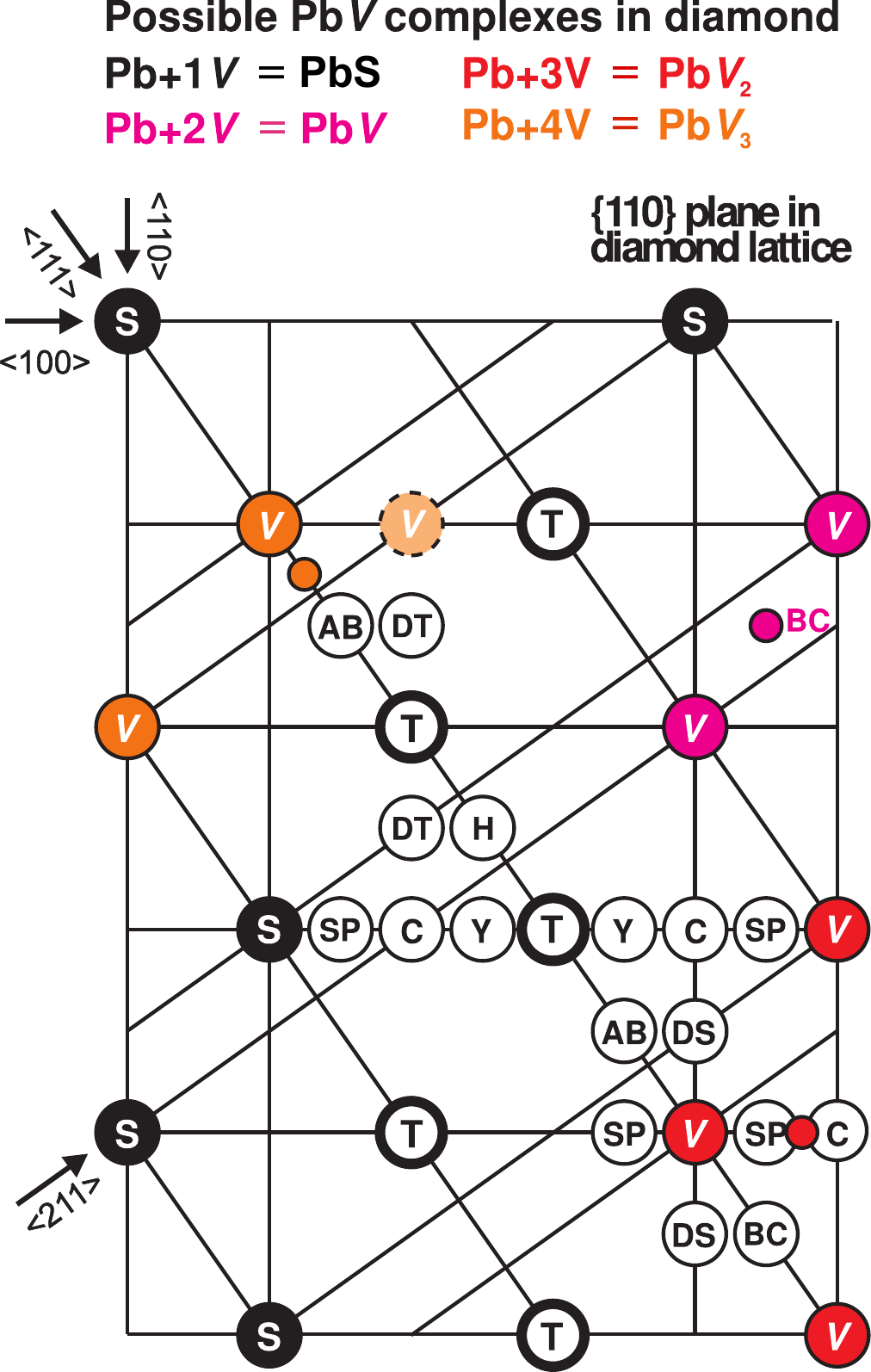}
    \caption{Major lattice sites and possible structures of Pb-vacancy complexes in diamond. The lattice sites shown are: substitutional (S), bond-centred (BC), anti-bonding (AB), tetrahedral interstitial (T), hexagonal interstitial (H), split-$\langle100\rangle$ (SP), split-$\langle110\rangle$ (DS), the Ytterbium site (Y), $\langle110\rangle$-displaced near T (DT), and the $C_{\text{2v}}$ symmetry site (C). The Pb locations for the Pb\textit{V}$_{2}$ and Pb\textit{V}$_3$ centres are tentatively shown at halfway between SP and C, and halfway between S and AB, respectively, i.e. the centres of gravity of the three and four surrounding vacancies. In case of Pb\textit{V}$_3$, two of the vacancies are outside (above and below) of the \{110\} plane, with their projections onto the (110) plane shown in light orange. Note the co-alignment of S, BC and AB sites on the $\langle111\rangle$ axis as well as the co-alignment of S, SP and C on the $\langle 100\rangle$ axis, which obstructs distinguishing those sites using measurements on these directions due to linear dependencies with the S site channelling pattern.}
    \label{fig:s81}
\end{figure}

In this work, electron emission channelling was used to identify the structural formation of the Pb\textit{V} defect and ascertaining its position in the $D_{\text{3d}}$ split-vacancy configuration characterised by the ideal BC site ($u_\text{rms}=0.04$~\AA). The results shown in section~\ref{sec:31} demonstrate that the ideal S site and ideal BC site constitute the dominant majority of impurity defects formed as a result of Pb ion implantation, and that no changes to this site dominance occurs after annealing at 1100~$^\circ$C. To obtain this result, the S+BC model must be compared to alternatives such as S+X, X+BC, and S+BC+X, where X is a high-symmetry lattice site of diamond corresponding to any defect configuration that is not substitutional or split-vacancy. The higher order vacancy complexes Pb\textit{V}$_{\geq2}$ are the most natural choices for X, and their possible locations are indicated in Fig.~\ref{fig:s81}. Although the exact displacement factors are not known, Pb\textit{V}$_2$ is expected between the split-$\langle100\rangle$ (SP) and $C_{\text{2v}}$-symmetric (C) sites and Pb\textit{V}$_3$ is expected between the S and antibond (AB) sites. The complex Pb\textit{V}$_4$, a Pb ion with four adjacent vacancies, resets the symmetric placement of a substitutional defect and cannot be distinguished from S in EC measurements, so its presence can neither be confirmed nor excluded. Moreover, as mentioned in the Supplemental Materials of reference~\cite{uwahl2022ACS}, the S+BC model can only be meaningfully applied to patterns measured on the $\langle211\rangle$, $\langle110\rangle$ and $\langle100\rangle$ crystallographic axes; $1/4$ of all BC site configurations are co-aligned on the $\langle111\rangle$ axis and overlap with the S site, while the remainder of BC-site configurations are not co-aligned and provide a reduced contribution to the emission channelling effects. This linear dependence between S and BC sites on $\langle111\rangle$ is too great of a convolution for the fitting algorithm to distinguish. This same principle is true for all intermediary sites between AB and S relevant to tests for the Pb\textit{V}$_3$ defect, and is also potentially applicable to the Pb\textit{V}$_2$ defect between SP and C in the case of measurements performed on the $\langle100\rangle$ crystallographic axis.

\begin{figure}
    \centering
    \includegraphics[width=1\linewidth]{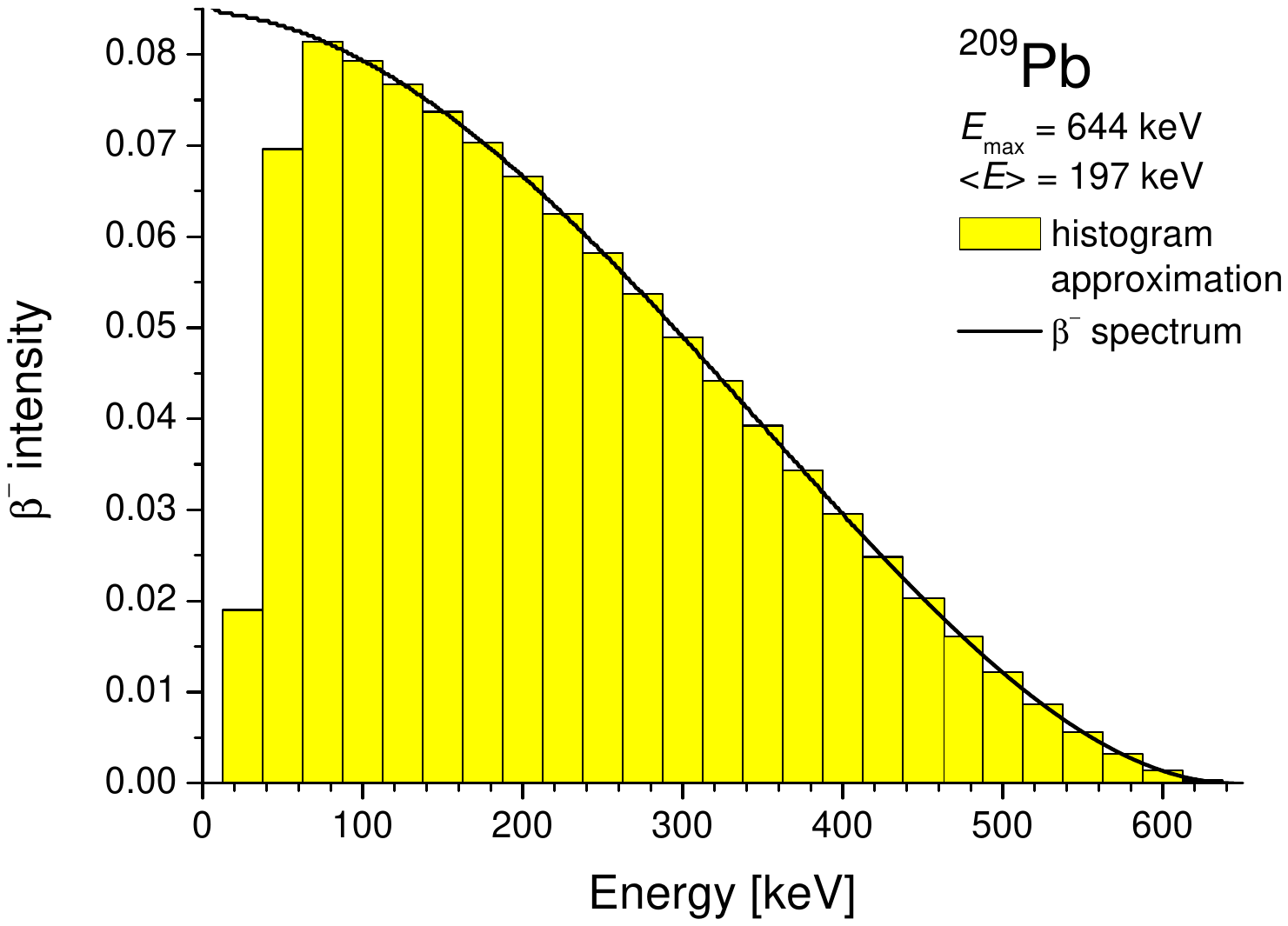}
    \caption{Energy spectrum of the emission electrons produced by $^{209}$Pb$\rightarrow^{209}$Bi decay and its histogram approximation used in the many-beam simulations at discrete energies. The lower intensity of the first two histogram bars is due to the lower level discriminator threshold set on the Si-pad detector read out.}
    \label{fig:s82}
\end{figure}

The theoretical patterns are fitted with the experimental EC patterns using the Levenberg-Marquardt $\chi^2$ minimisation algorithm in proprietary software FDD. These theoretical EC patterns are produced as ``manybeam" simulations, described extensively in the Supplemental Materials of references \cite{wahl2024structural}, \cite{wahl2020PRL} and \cite{uwahl2022ACS}. The energy spectrum of the emission electrons produced by the $\beta^-$ decay of $^{209}$Pb is shown in Fig.~\ref{fig:s82}.

\section{Details on Fluorescence Line Assignment Analysis}
\label{sec:s50}
The composition of the Pb:diamond fluorescent spectrum described in section~\ref{sec:30} and categorised in Table~\ref{table:30} is partitioned into four distinct types of emitters. The E-category lines are interpreted to be the ZPLs of the Pb\textit{V} emitters, specifically the A, B, C transitions of Pb\textit{V}$^-$ and an undetermined transition of the Pb\textit{V}$^0$ candidate. The U-category peaks are attributed to other Pb-related emitters on account of their higher energies compared to the ZPL of Pb\textit{V}$^-$. The f-category peaks are considered as possible single-phonon contributions to the PSB. Although the rPL measurements confirm the Pb-related origin of the broad band in which these peaks occur, their individual contributions could not all be resolved in the rPL spectra. Lastly, the o-category peaks are the fluorescent lines unrelated to lead ion impurities, as is evident from their persistence in rPL. This section serves to elaborate on the methodology by which the results from annealing study PL, rPL and varied laser excitation energy comparisons were analysed to quantify the final result shown in Table~\ref{table:30}. The peak fitting software used for determining the spectral fitting parameters was Fityk 1.3.1. with the MPFIT Levenberg-Marquardt algorithm method~\cite{Fityk}. The iterative peak fitting procedure for evaluating the halving times of the rPL series was implemented using MATLAB version 24.2.0.2863752 (R2024b) and the default MATLAB non-linear least squares fitting method~\cite{MATLAB}.

\subsection{Fitting of the rPL Constant Component Spectrum}
\label{sec:s51}
\begin{figure}
    \centering
    \includegraphics[width=1\linewidth]{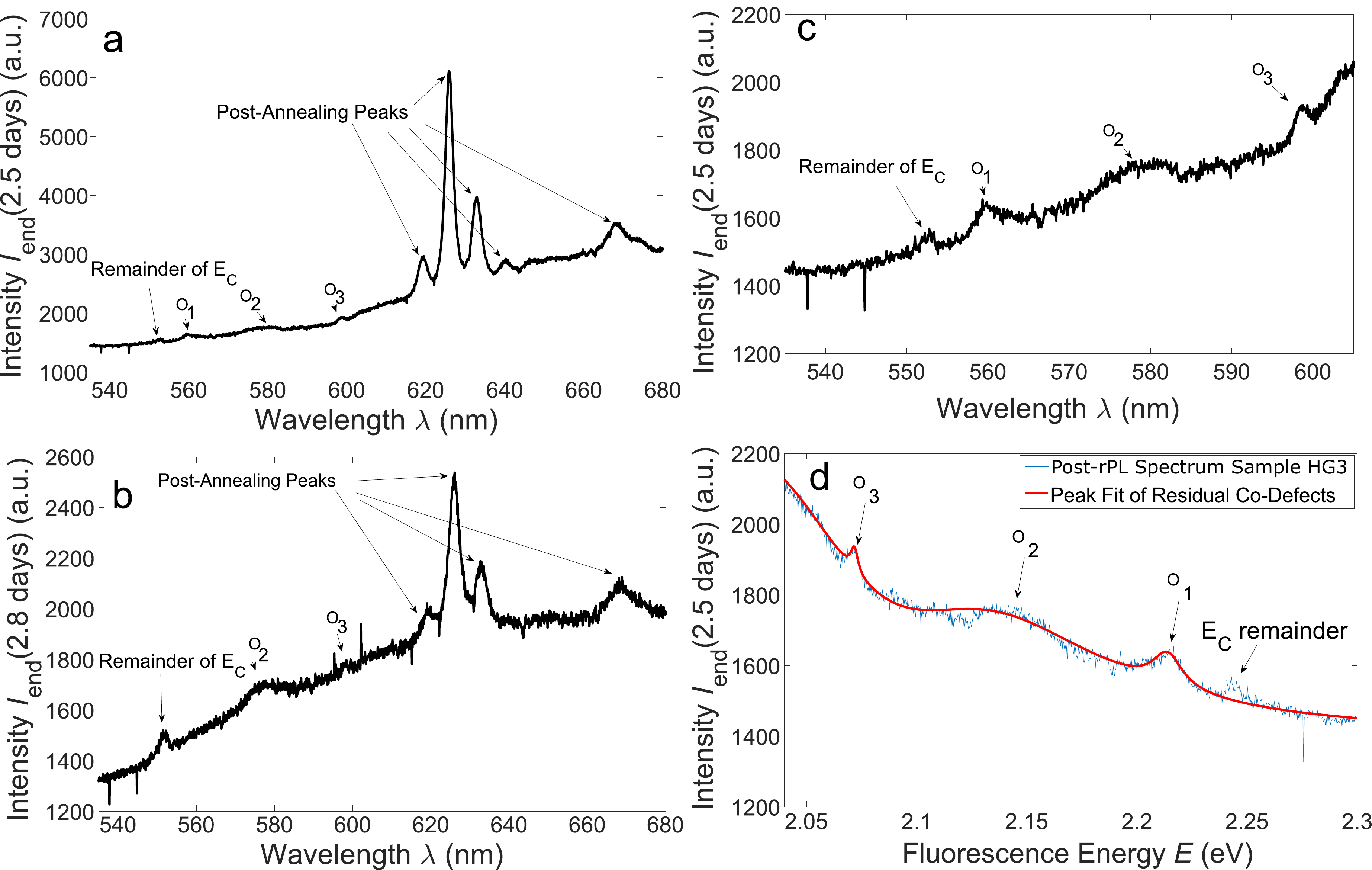}
    \caption{Final rPL spectra of samples (a) HG3 and (b) HG4. The residual co-defect peaks are less pronounced in HG4 than in HG3, possibly reflecting differences in the effective implantation fluence at the measurement locations. (c) Expanded view of the HG3 spectrum in the wavelength region of the o-category peaks. (d) Fit of the o-category peaks in the corresponding energy spectrum.}
    \label{fig:s51_1}
\end{figure}

Starting with the fitting of the lead-unrelated o-category peaks, the foundation for this part of the analysis were the final measurements on samples HG3 and HG4, shown in Fig.~\ref{fig:s51_1}. For the sake of brevity, the five annealing-related peaks between 619 and 668~nm are not considered further, as these peaks were also present outside of the implantation area (both on the rPL samples and on a previously over-annealed sample on which the Pb:diamond signal had been lost entirely). These final measurements were performed approximately 62 and 75~h after $^{209}$Pb implantation for samples HG3 and HG4, respectively, at the same locations as the preceding rPL measurements. At these times, none of the colour centres generated by the radioactive isotope impurities are expected to remain detectable by the limited sensitivity of the PL setup. For this reason, the leftover E$_\text{C}$ peak is most likely from a co-implantation of stable isotope $^{208}$Pb, which is expected to be low, but potentially sufficient in fluence given the mass separation resolution ($M/\Delta M \sim 2400$ at $>$200 isotopic mass) to be noticeable. Evaluating the ratio of the intensity of this remainder to the intensity expected at implantation extrapolated from the starting measurements estimates the percentage of co-implanted stable Pb isotopes at approximately 0.17\%. The remaining peaks have either similar or greater intensities to this Pb\textit{V}$^-$ remainder ZPL, despite being several orders of magnitudes lower at the start of the rPL series.

\begin{figure}
    \centering
    \includegraphics[width=1\linewidth]{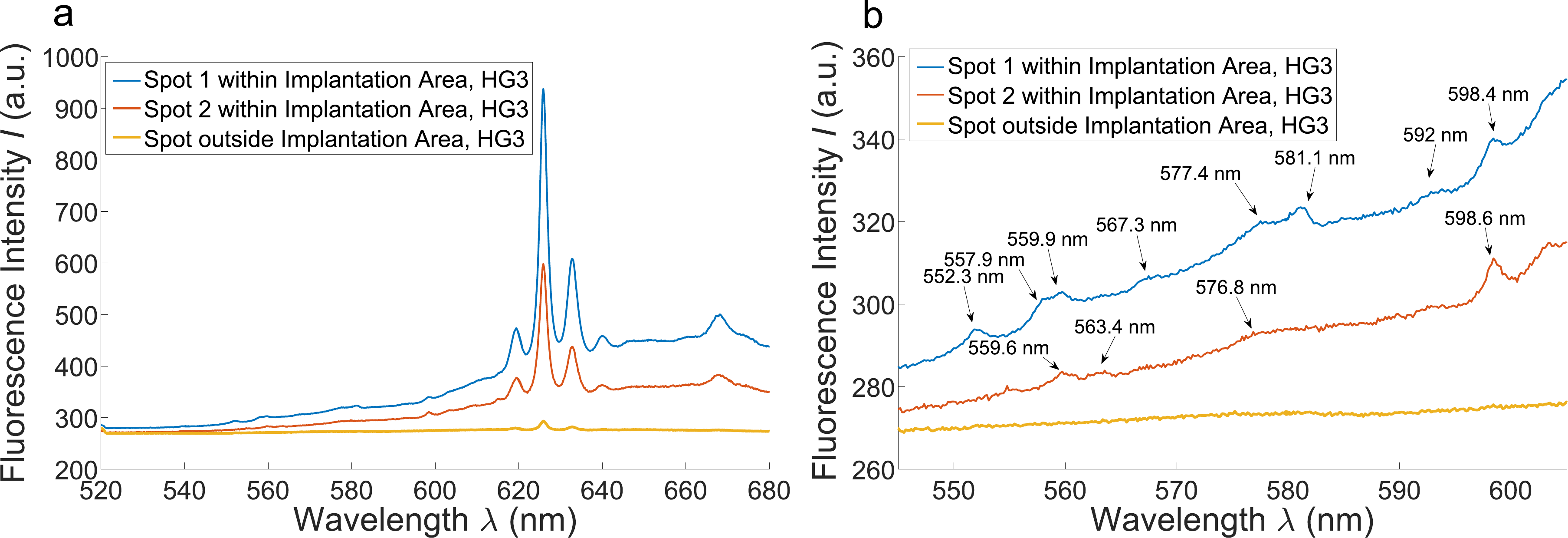}
    \caption{Fluorescence spectra of sample HG3 $\sim$290 days after implantation. (a) Intensity of the five lines between 619 and 668~nm is greater within the implantation area, but is still visible outside of it; this indicates that the ion implantation can have an exacerbating effect on the intensity of these peaks in tandem with the increase of the wide substrate background shift, but is not a necessary part of their creation. (b) The o-category peak region shows inconsistency of the spectrum between two positions in the implanted area. The peak at 552.3~nm~$\approx \text{E}_\text{C}$ is observed on spot 1, but not on spot 2, while the o$_3$ peak at $\sim$599~nm is nearly equal on both locations.}
    \label{fig:s51_2}
\end{figure}

Fitting the lines as Lorentzian peaks is shown in Fig.~\ref{fig:s51_1}d, and produces centroids with energies of 2.21~eV, 2.13~eV and 2.07~eV, though the precision and reproducibility between samples is limited. Subsequent PL measurements on sample HG3 with improved resolution and duration are shown in Fig.~\ref{fig:s51_2}, and indicate some inconsistency in the relative intensities of these peaks to the remaining E$_\text{C}$ line and substrate background. While there is some expectation that the lighter stable isotope $^{208}$Pb would be implanted at a slightly deflected angle from the implantation epicentre of $^{209}$Pb, $xy$ maps of these implantation spots have not shown any clear pattern for the Pb\textit{V}$^-$ remainder peak in the implantation zone; instead, the weak strength of the signal and its fluctuations are random. Therefore, for each sample the o-category peaks were fitted in the last spectrum of the rPL series. The centroid energies obtained from these fits are used as starting values for the Lorentzian fit of the spectrum in Fig.~\ref{fig:30}. The spread in the centroid energies and linewidths obtained for the different spectra was taken as a measure of the corresponding uncertainties quoted in Table~\ref{table:30} for these lines.

\subsection{Fitting of the Pb:Diamond Spectrum}
\label{sec:s52}
With the initial guesses for the o-category peaks set, the next step is to analyse the spectrum of Pb\textit{V}$^-$ fluorescent emission. The most promising starting point for this is the PL measured after $\text{T}_\text{A}=$~900~$^\circ$C annealing step for $\Phi=10^{13}$~ions~cm$^{-2}$ spot 3 on sample HG2. This spectrum is designated $\Lambda_1$, and is particularly suitable for two reasons: it does not yet have a prominent fluorescence contribution from the Pb\textit{V}$^0$ candidate and has the most prominent peak at $\sim$2.24~eV, equivalent to the known Pb\textit{V}$^-$ ZPL at $\sim$552~nm. This peak is complemented by a broader feature at $\sim$2.15~eV, corresponding to the commonly reported wide peak at $\sim$576~nm~\cite{bradac2019quantum}, and additional peaks at $\sim$2.30~eV and $\sim$2.22~eV, previously reported on $\sim$540~nm and $\sim$557~nm~\cite{Tchernij2018,Tchernij2021}. There is also a peak observed at $\sim$2.32~eV, a wider feature observed at $\sim$2.29~eV and a very weak peak observed at $\sim$2.36~eV. The rPL measurements show a decrease in intensity over most of this spectral range, although the lower spectral resolution and the low intensities of some of these peaks preclude an independent determination of their time dependence. However, the use of this set of wavelengths as initial Lorentzian centroid guesses does not complete the fit of this spectrum; in order to account for the PSB, two Gaussian peaks (G$_1$ and G$_2$) are fitted to approximate the multiphonon band, and additional Lorentzian peaks are added with guesses at $\sim$2.12~eV and $\sim$2.17~eV. The centroid values of the fitted o-category peaks are also included to the set of initial guesses based on the analysis in section~\ref{sec:s51}; however, as the annealing-related quintuplet was not observed and the wide band of the altered substrate spectrum could not be distinguished from the PSB, these were not included in the fit.

Finally, the fluorescent spectrum measured on the same spot 3, sample HG2 after the $\text{T}_\text{A}=$~1100~$^\circ$C annealing step is used to fit the entire Pb:diamond spectrum. In order to obtain the clearest signal for the fitting procedure, the measurement for this analysis was obtained with a 0.95~NA objective. This spectrum is designated as $\Lambda_2$ and shows the emergence of a strong sharp Lorentzian peak at 2.157~eV and an additional weaker peak at $\sim$2.09~eV. Furthermore, the two Gaussians G$_1$ and G$_2$ approximating the multiphonon band must be re-fitted as their centroids and widths shift. While this is primarily to accommodate the new contributions from the Pb\textit{V}$^0$ candidate, it is also likely dependent on the difference in contribution by instrument background fluorescence. In the case of the 0.90~NA microscope objective, this instrument background is expected to be greater relative to $\Lambda_1$ spectrum compared to the instrument background relative to the $\Lambda_2$ spectrum using the 0.95~NA objective, owing to the substantially higher collection of fluorescence from the sample. All other peaks fitted to the $\Lambda_2$ spectrum use initial guesses based on the fitting result from the $\Lambda_1$ spectrum, with the final fit showing only small changes to the centroid fit and widths of most peaks. Therefore, the fit of the PL after $\text{T}_\text{A}=$~1100~$^\circ$C annealing shown in Fig.~\ref{fig:30} is an accurate description of the optical transitions as well as an approximation of the PSB for the Pb:diamond fluorescent emission spectrum.

\begin{figure}
    \centering
    \includegraphics[width=1\linewidth]{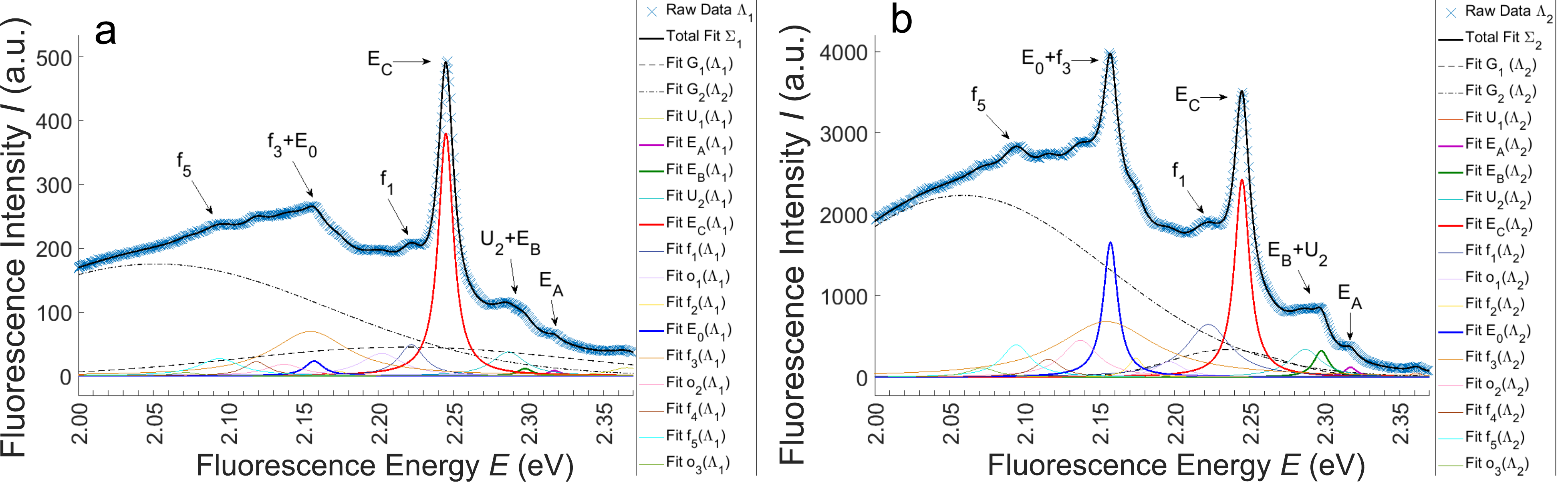}
    \caption{Fitting analysis of PL measured on spot 3 of sample HG2. (a) T$_\text{A}=900$~$^\circ$C annealing step spectrum measured with 0.90~NA objective ($\Lambda_1$) with corresponding total fit $\Sigma_1$ and spectral line components. (b) T$_\text{A}=1100$~$^\circ$C annealing step spectrum measured with 0.95~NA objective ($\Lambda_2$) with corresponding total fit $\Sigma_2$ and spectral line components. The significant increase of E$_0$ relative to E$_\text{C}$ is consistent with a possible charge state conversion of the Pb\textit{V} defect upon annealing at 1100~$^\circ$C. The reduced width of G$_1(\Lambda_2)$ is owed to lower instrument background in $\Lambda_2$.}
    \label{fig:s52_1}
\end{figure}

For the fluence dependence shown in Fig.~\ref{fig:32_2}b, a separate series of PL spectra was measured on sample HG2 after annealing at 1100~$^\circ$C. These spectra were fitted using the centroid energies obtained from the fit $\Sigma_2$ to determine the peak intensities of E$_\text{C}$ and E$_0$. For the sake of completeness, the fit of the $\Lambda_1$ spectrum is repeated with the inclusion of the new peaks of fit $\Sigma_2$ to create fit $\Sigma_1$. However, in spectrum $\Lambda_1$ it is challenging to separate the contributions of the PSB feature f$_3$ from the weak ZPL E$_0$ using least-squares fitting. These have nearly identical centroid values, while the intensity of E$_0$ is much lower than that of f$_3$, and the $\Delta_\text{FWHM}$ value is their main distinguishing parameter. Therefore, in the final presented fit $\Sigma_1$ of spectrum $\Lambda_1$, the centroid values for the fits of these two peaks are fixed to the values obtained from the $\Sigma_2$ fit. The fit $\Sigma_2$ on $\Lambda_2$ and the fit $\Sigma_1$ on $\Lambda_1$ are shown in Fig.~\ref{fig:s52_1}, while their fitted parameters are shown in Table~\ref{table:s5}.

The Debye-Waller factor of Pb\textit{V}$^-$ was estimated from the fit $\Sigma_1$ by dividing the sum of the integrated intensities of E$_\text{A}$, E$_\text{B}$ and E$_\text{C}$ by the total integrated intensity of these lines and the phonon sideband, the latter approximated by f$_1$ to f$_5$ and the two Gaussians G$_1$ and G$_2$. This yields a Debye-Waller factor of approximately 9\%. Even if the entire intensity of f$_1$ were attributed to the D transition of Pb\textit{V}$^-$, this estimate would increase only to approximately 11\%.

\begin{table}
\caption{\label{table:s5} Fitted peak centroids $E$, half widths at half maximum $\Delta_{\text{HWHM}}E$ and amplitudes $I_\lambda$ for the spectra $\Lambda_1$ and $\Lambda_2$ of sample HG2 after annealing at 900 and 1100~$^\circ$C, respectively (Fig.~\ref{fig:s52_1}). \enspace $^{*}$Centroid energies fixed to the corresponding values obtained from the fit of the 1100~$^\circ$C spectrum.}
\begin{ruledtabular}
\begin{tabular}{lccc|ccc}
 & \multicolumn{3}{c|}{900~$^\circ$C ($\Sigma_1$)} & \multicolumn{3}{c}{1100~$^\circ$C ($\Sigma_2$)} \\
\cline{2-7}
Component & $E$ (eV) & $\Delta_{\text{HWHM}}E$ (eV) & $I_\lambda$ (a.u.) & $E$ (eV) & $\Delta_{\text{HWHM}}E$ (eV) & $I_\lambda$ (a.u.) \\
\hline
$\text{E}_\text{A}$ & 2.317 & 0.0051 & 8.19 & 2.317 & 0.0053 & 121 \\
$\text{E}_\text{B}$ & 2.298 & 0.0060 & 11.3 & 2.298 & 0.0061 & 323 \\
$\text{E}_\text{C}$ & 2.245 & 0.0061 & $3.80\times 10^{2}$ & 2.245 & 0.0061 & $2.43\times 10^{3}$ \\
$\text{E}_\text{0}$ & 2.157$^{*}$ & 0.0076 & 23.1 & 2.157 & 0.0058 & $1.66\times 10^{3}$ \\
$\text{G}_1$ & 2.218 & 0.13 & 45.0 & 2.235 & 0.044 & 339 \\
$\text{G}_2$ & 2.052 & 0.14 & 175 & 2.059 & 0.11 & $2.23\times 10^{3}$ \\
$\text{f}_\text{1}$ & 2.222 & 0.010 & 49.1 & 2.223 & 0.018 & 647 \\
$\text{f}_\text{2}$ & 2.174 & 0.0060 & 6.86 & 2.174 & 0.0061 & 231 \\
$\text{f}_\text{3}$ & 2.155$^{*}$ & 0.031 & 69.6 & 2.155 & 0.039 & 681 \\
$\text{f}_\text{4}$ & 2.119 & 0.010 & 22.1 & 2.116 & 0.010 & 221 \\
$\text{f}_\text{5}$ & 2.094 & 0.017 & 27.0 & 2.094 & 0.012 & 398 \\
$\text{U}_1$ & 2.366 & 0.013 & 12.7 & 2.361 & 0.0048 & 52.4 \\
$\text{U}_\text{2}$ & 2.287 & 0.013 & 37.5 & 2.287 & 0.013 & 342 \\
$\text{o}_\text{1}$ & 2.202 & 0.017 & 35.2 & 2.197 & 0.011 & $1.90\times 10^{2}$ \\
$\text{o}_\text{2}$ & 2.137 & 0.015 & 18.2 & 2.137 & 0.015 & 453 \\
$\text{o}_\text{3}$ & 2.072 & 0.010 & 5.21 & 2.071 & 0.012 & 111
\end{tabular}
\end{ruledtabular}
\end{table}

Note also that in spectrum $\Lambda_1$, the peak U$_2$ is significantly more prominent than in spectrum $\Lambda_2$ compared to its neighbouring peak E$_\text{B}$. This observation, coupled with the prominence of a strong (relative to E$_\text{C}$) U$_2$ peak in the PL measurements after the $\text{T}_\text{A}=$~600~$^\circ$C annealing spectrum, is an additional reason for why U$_2$ is not categorised as a fluorescence line being generated by Pb\textit{V} quantum emitters.

\subsection{Estimation of Hypothetical Pb\textit{V}$^0$ Candidate Spectrum}
\label{sec:s53}
\begin{figure}[h]
\centering
    \includegraphics[width=1\linewidth]{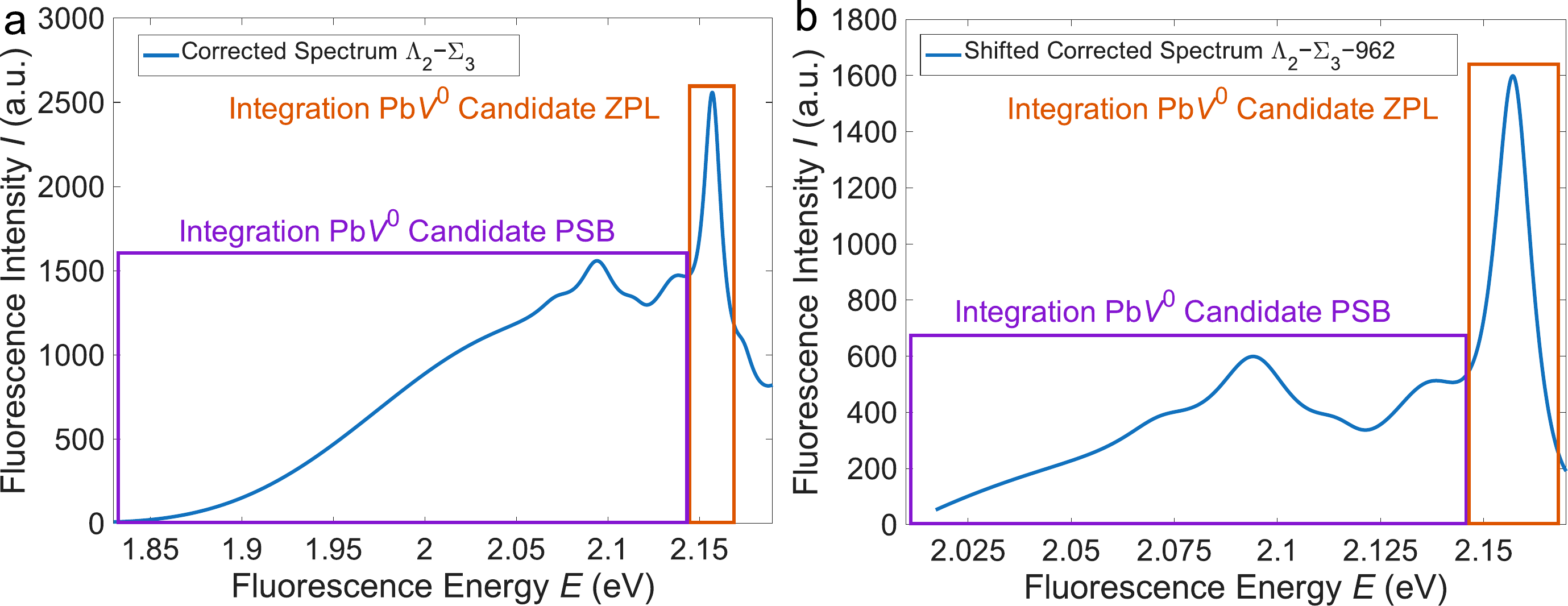}
    \caption{Evaluation of lower (a) and upper (b) estimates of the Pb\textit{V}$^0$ Debye-Waller factor based on the corrected spectrum $\Lambda_2-\Sigma_3$. The choice of intensity attributed to the Pb\textit{V}$^-$ multiphonon band in (b) is adjusted by vertically shifting the intensity.}
    \label{fig:s53_1}
\end{figure}

The distinct spectral line fits for $\Lambda_1$ and $\Lambda_2$ provide the basis for one more key analysis, which is the correction of the Pb:diamond spectrum by the Pb\textit{V}$^-$ spectrum. With the contributions of Pb\textit{V}$^-$ fluorescent emission subtracted, the remaining spectrum can be used as an estimation of the Pb\textit{V}$^0$ candidate spectrum. By scaling the intensities of the spectra to match on the ZPL of Pb\textit{V}$^-$, the contribution of Pb\textit{V}$^-$ to spectrum $\Lambda_2$ can be approximated by spectrum $\Lambda_1$. Multiple approaches were attempted for this analysis, including full spectrum subtraction or presenting exclusively the fits for the emergent lines and fitted Gaussian G$_2$ from spectrum $\Lambda_2$. The issue with the second approach is that while the Lorentzian peaks become exact, the Gaussian contribution to the multiphonon PSB is an approximation in both spectra, and these contributions cannot be reliably deconvoluted through this fitting analysis. As a result, the PSB of the Pb\textit{V}$^0$ candidate's estimated spectrum using this latter approach becomes highly inaccurate. On the other hand, the former approach sees non-trivial artifacts emerge as a result of features that are independent of the Pb\textit{V}$^-$ spectrum, most significantly the o$_2$ peak at $\sim$580~nm; when scaling for the Pb\textit{V}$^-$ ZPL is applied equally to $\Lambda_1$ or $\Sigma_1$, the contribution of this non-Pb related peak is scaled incorrectly and subtraction results in artifacts being created near that wavelength. Additionally, not all of the Lorentzian fitted peaks of single-mode contributions to the PSB denoted as f-category peaks scale equally to the Pb\textit{V}$^-$ ZPL as a function of annealing. Consequentially, a mixed approach was used instead: $\Lambda_1$ is fitted as $\Sigma_1$, fits of the o-category peaks, E$_0$ and f$_5$ are subtracted from this total fit $\Sigma_1$, and the resulting fit is scaled by a factor $F$ to match the Pb\textit{V}$^-$ peaks. This fit $\Sigma_3=F\times(\Sigma_1-[\text{o}_{\text{1-3},\text{E}_0,\text{f}_5}])$ is subtracted from the spectrum $\Lambda_2$ and fit $\Sigma_2$. In particular, the contribution of f$_5$ is not subtracted since it is excluded from $\Sigma_3$. The presence of f$_5$ in Fig.~\ref{fig:32_1}b is thus a consequence of this choice and gives no independent evidence for its assignment to the phonon sideband of the Pb\textit{V}$^0$ candidate. Because it is not the whole spectrum of the $\text{T}_\text{A}=$~900~$^\circ$C step that is subtracted and the PSB features are not exactly accounted for, it can be considered a partial correction of the Pb:diamond spectrum with the Pb\textit{V}$^-$ emission spectrum. The final estimated Pb\textit{V}$^0$ candidate spectrum is shown in Fig.~\ref{fig:32_1}b as both the partially corrected measured spectrum and the difference between fits $\Sigma_2$ and $\Sigma_3$. The estimation of the upper and lower limits of the Pb\textit{V}$^0$ candidate Debye-Waller factor is shown in Fig.~\ref{fig:s53_1}, where the upper limit of $40$\% follows from the adjustment of the spectrum by a flat intensity corresponding to an estimate of the maximal amount of contribution from the Pb\textit{V}$^-$ emission multiphonon band.

\subsection{Iterative Peak Fitting of rPL Spectra and Determination of E$_0$ Halving Time}
\label{sec:s54}
Utilising the fitting parameters found from the analysis in section~\ref{sec:s51} and section~\ref{sec:s52}, it is possible to fit each of the identified peaks in the Pb:diamond spectrum on each of the PL measurements performed during the rPL series of samples HG3 and HG4. The fitted intensities of the most prominent peaks, that is E$_\text{C}$ and E$_\text{0}$, can be plotted as functions of elapsed time and this function can be fitted to an exponential decay model $A\exp\left(-\frac{\ln(2)t}{t_{1/2}}\right)+C$ via a non-linear least-squares method to determine the halving time of each peak in isolation, particularly with the contribution of the PSB feature f$_3$ excluded from the intensity of the Pb\textit{V}$^0$ candidate ZPL E$_0$. In this manner, the bias on determining the halving time of the Pb\textit{V}$^0$ candidate ZPL caused by the Pb\textit{V}$^-$ PSB is significantly reduced. However, as mentioned in the results shown in section~\ref{sec:34}, the transient non-exponential behaviour observed on the rPL series of sample HG3 precludes direct fitting on the entire duration of the series, and a specific time after the initial measurement is selected as the lower limit ($t_\text{min}=153.6$~min) for the time range on which this rPL series is fitted. This cutoff is determined in Fig.~\ref{fig:pb_partial} as the time at which the magnitude of the residual of the exponential decay model inferred on the time-series stabilises at a minimum.

\begin{figure}[h]
    \centering
    \includegraphics[width=1\linewidth]{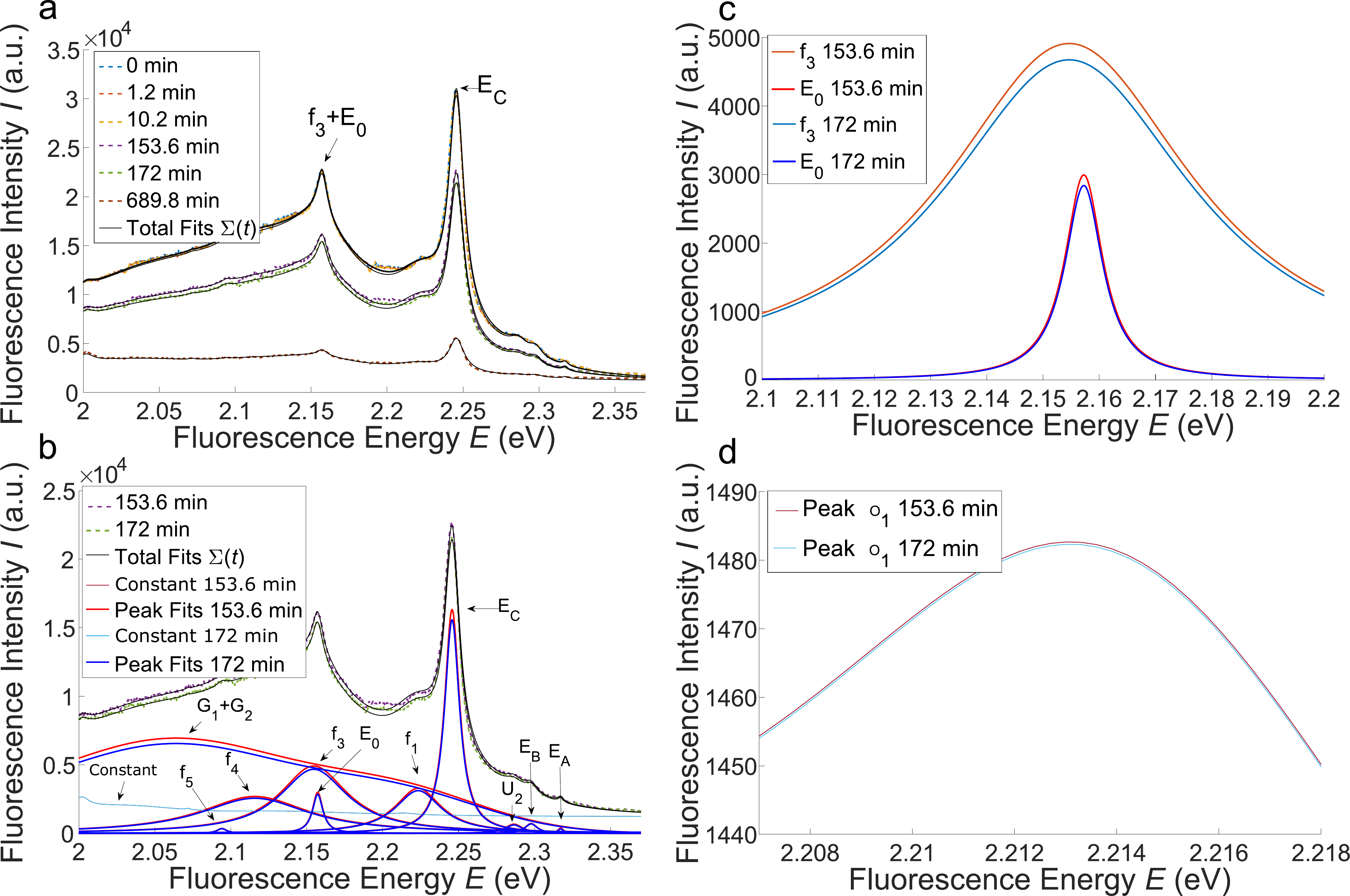}
    \caption{(a) Key spectra in rPL series of sample HG3, demonstrating successful total fits $\Sigma$ at the start of measurement, transient limit cut-off time $t_{\text{min}}=153.6$~min and at the end of the rPL series. (b) Components of fits at time $t_\text{min}$ and the next measurement at $t=172$~min. (c) Inset of the energy region near the Pb\textit{V}$^0$ candidate ZPL showing the fits of f$_3$ and E$_0$.  (d) Inset of the energy region near peak o$_1$ as part of the contributions from the constant component to total fits $\Sigma$, demonstrating how tolerance tol~$=0.0001$ prohibits changes to these contributions and enforces the assumption that the constant components of the spectrum do not change as functions of time.}
    \label{fig:s54_1}
\end{figure}

Because of the large number of spectra measured during rPL, application of this analysis requires iterative peak fitting, where the fit on each next spectrum in the series uses the previous spectrum's fitted parameters as initial guesses. In order to facilitate this, certain assumptions must be made. First of all, it is assumed that the centroid and linewidth values of the categorised peaks and the multiphonon PSB Gaussian peaks do not shift over time. Therefore, once the centroid values of all peaks are identified on the first spectrum in the series, these are fixed for the entire iterative spectral analysis in that series; that is, the only changing variable for any component is the intensity. This presumes that the most accurate energy and linewidth values of the Pb:diamond spectrum are obtained in the first measurement, where the intensity is highest. It is also assumed that because of the short time difference between measurements, the intensity cannot change more than a reasonable factor on any given iteration step, that is the fitted intensity for each component is restrained to its own tolerance range. The parameter fitting bounds for the intensity of component $I_\lambda(t)$ of the Pb:diamond spectrum at a time $t_\text{i}$ are set as $[I_\lambda(t_{\text{i}-1})\times(1-\text{tol}), I_\lambda(t_{\text{i}-1})\times(1+\text{tol})]$, where $\text{tol}=0.08$ and $I_\lambda(t_{\text{i}-1})$ is the intensity fitted on the previous measurement in time. Furthermore, the iteration of the features identified from the constant component shown in Fig.~\ref{fig:s51_1} are subject to significantly more restrictive bounds given by $\text{tol}=0.0001$, under the assumption that the sources responsible for these components must remain constant for the duration of the series. Contrary to the treatment of the Pb:diamond spectrum, it is presumed that the intensity, energy and linewidth values of the o-category peaks are most accurate on the last measurements of this series, where the contributions from lead-related fluorescence are minimal. As shown in Fig.~\ref{fig:s54_1}, these three assumptions ensure that the overall shape of the spectral fit for the decreasing components of the fluorescent emission are maintained throughout the fitting iterations, while simultaneously providing a reasonably accurate quantitative measure for the intensity $I_\lambda(t)$ per peak fitted. Consequentially, performing this iterative procedure for all spectra in an rPL series and determining $I_{\text{E}_\text{0}}$ as a function of time allows an evaluation of the halving time $t_{1/2}$ for the Pb\textit{V}$^0$ candidate independent of the overlapping contributions from the Pb\textit{V}$^-$ spectrum.

It is notable that between the measurements on Fig.~\ref{fig:s54_1}b, the rPL series was interrupted by a brief pause; these fits demonstrate that the selection of tol~$=0.08$ is sufficient to maintain a consistent shape of the spectrum between iteration steps and that the gradual change to the shape of the spectrum is owed to physical differences between the spectral signals' time correlations and not to any erroneous self-inconsistencies in the fitting process. However, the method has strict limitations. The peak f$_2$ could not be fitted as an independent component on the rPL spectra, and the PSB contributions of f$_4$, f$_5$ and $\text{G}_1+\text{G}_2$ are poorly deconvoluted due to the lower spectral resolution during rPL measurements. The extremely imprecise and unexpected result of $t_{1/2} = 4.04^{+0.86}_{-0.86}$~h using this method on sample HG4 as well as the inability to determine the halving times of the E$_\text{A}$ and E$_\text{B}$ peaks shows that the method requires significantly higher intensity of the decaying component relative to the constant component in order to provide meaningful values of $t_\text{1/2}$.

\section{Details on Bayesian Analysis}
\label{sec:s60}
\begin{figure}
	\centering
	\includegraphics[width=0.66\linewidth]{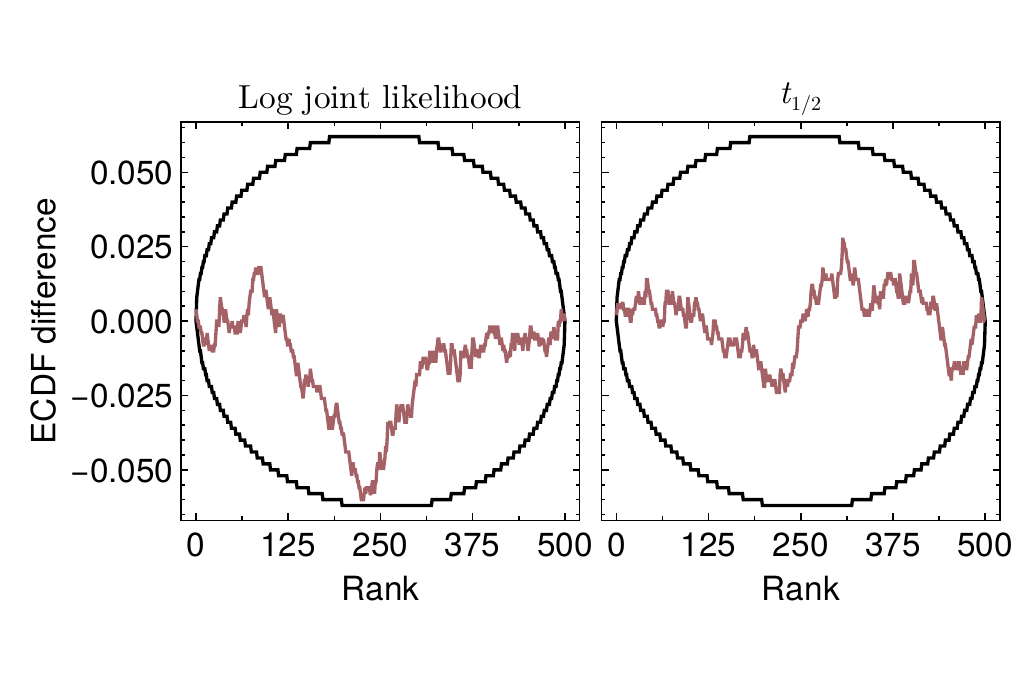}
	\caption{Computational validation of the Bayesian model using simulation-based calibration (SBC). The plots show the deviation of the algorithm's performance from a theoretically perfect result, by the difference between the actual and expected empirical cumulative distribution function (ECDF) of the rank statistic. Two test quantities are represented, the log joint likelihood~\cite{modrak2025} and the half-life, which is the parameter of interest. The black circles correspond to the 89\% credible intervals.}
	\label{fig:rank_pb}
\end{figure}

To verify the inference procedure, simulation-based calibration (SBC) with $500$ prior draws is performed on the data, resulting in the empirical cumulative distributions of the rank statistics shown in Fig.~\ref{fig:rank_pb}. The results match the uniform distribution expected of an unbiased statistical tool, confirming that the inference introduces no systematic errors and successfully recovers the true physical parameters in both constant and decreasing spectral regions.

\begin{figure}
	\includegraphics[width=\linewidth]{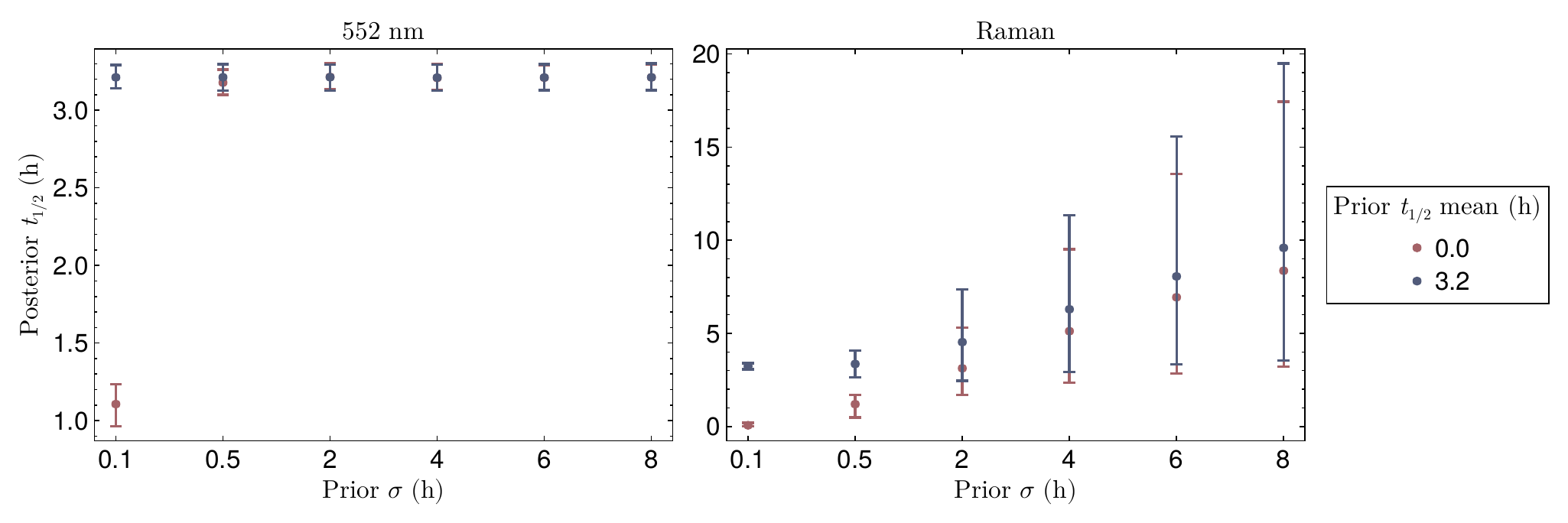}
	\caption{Sensitivity analysis of the estimated halving time ($t_{1/2}$) against changes in the prior distribution. This test evaluates whether the final physical conclusions are biased by the initial information. The posterior median and its accompanying 89~\% credible interval are plotted as a function of the prior's mean and standard deviation for two distinct spectral regions: the 552.4~nm peak and the first order Raman peak at 486.6~nm.}
	\label{fig:prior_sensitivity_pb}
\end{figure}

\begin{figure}
	\begin{minipage}{0.5\linewidth}
		\centering
		{\hspace{0.8cm} \scriptsize 552.4~nm}
        \includegraphics[width=\linewidth]{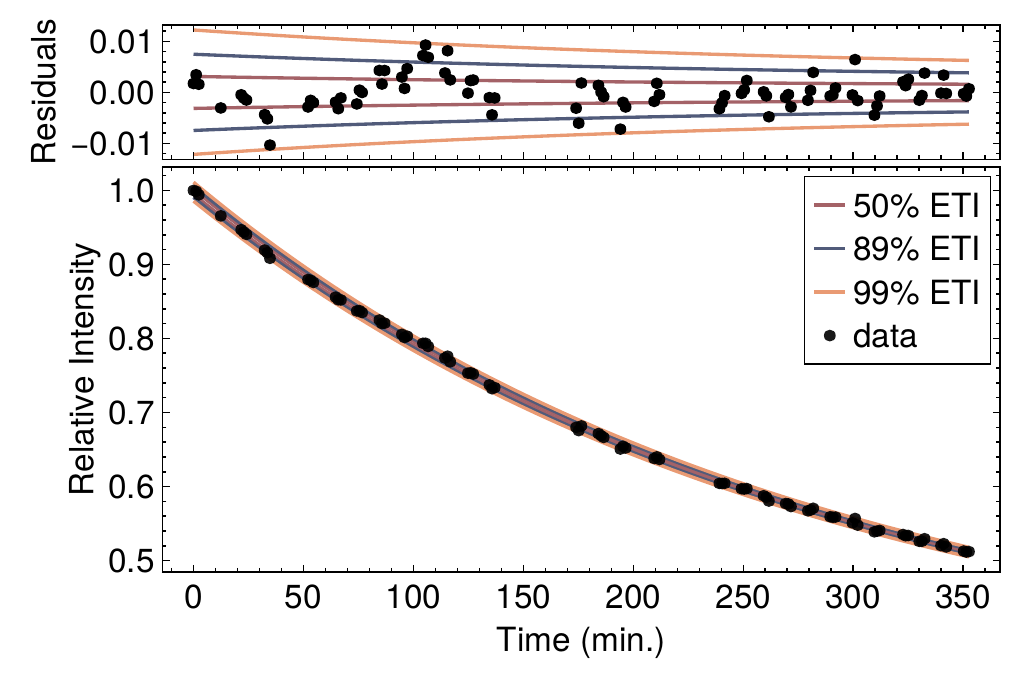}
	\end{minipage}%
	\begin{minipage}{0.5\linewidth}
		\centering
        {\hspace{0.8cm} \scriptsize 574.7~nm}
		\includegraphics[width=\linewidth]{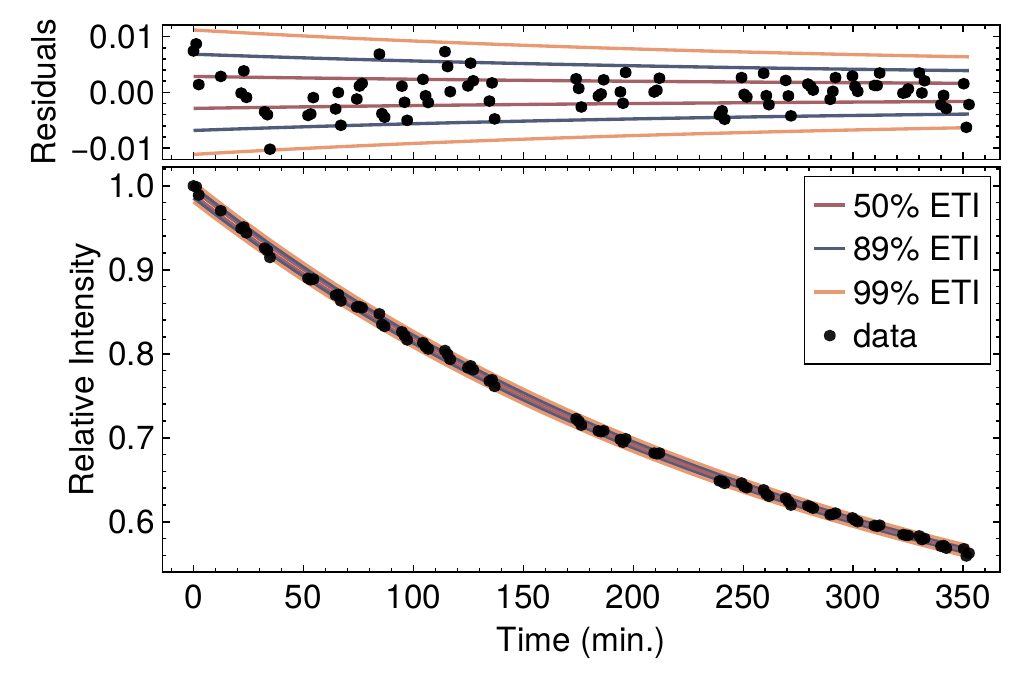}
	\end{minipage}
	\caption{Time dependence of the PL intensity at 552.4 and 574.7~nm in sample HG4, normalised to the intensity of the first measurement at each wavelength. The 50\%, 89\%, and 99\% equal-tailed intervals of the posterior predictive distribution are shown. Owing to the small experimental scatter, the three intervals are barely distinguishable on the scale of the intensity plots. The upper panels show the mean residuals and the corresponding credible intervals.}
	\label{fig:pb_posterior_predictive}
\end{figure}

To test the sensitivity to the $t_{1/2}$ prior, the prior mean $\mu$ and its standard deviation $\sigma$ are varied (Fig.~\ref{fig:prior_sensitivity_pb}).
At the 552.4~nm peak, if an extremely narrow prior ($\sigma = 0.1$~h) is forced, the final calculated halving time shifts slightly toward the prior mean. However, as soon as the prior uncertainty is increased, the final calculated halving time stabilises around the half-life of $^{209}$Pb and stops changing, regardless of how much the the standard deviation of the prior is increased. This further demonstrates that the data of the rPL time-series is highly informative and that the extracted halving time is a robust physical property determined by the experiment itself. At the Raman peak (486.6~nm), because the signal is physically constant, there is no decrease in the intensity. Consequentially, the final confidence interval of the halving time simply scales with the width of the prior. This is the ideal and expected behaviour when no decrease exists. The prior parameters were selected as $\mu=0$~h and $\sigma=6$~h as an accommodation for the greater half-life of $^{209}$Pb, while retaining the functionality of the analytical methodology utilised in the case of the rPL study on Ge\textit{V}$^-$~\cite{biesmans2026}. Fig.~\ref{fig:pb_posterior_predictive} shows the posterior predictive ETIs and the residuals for the intensities of the 552.4~nm and 574.7~nm peaks observed in sample HG4 and that the exponential decay model successfully describes the data for both centres.

\end{document}